\documentclass{article}

\usepackage{microtype}
\usepackage{graphicx}
\usepackage{subcaption}
\usepackage{booktabs}
\usepackage{siunitx}
\usepackage{pgfplots}
\pgfplotsset{compat=1.17}
\usepgfplotslibrary{groupplots}
\usetikzlibrary{plotmarks}
\usepackage{hyperref}

\usepackage[preprint]{icml2027}

\usepackage{amsmath}
\usepackage{amssymb}
\usepackage{mathtools}
\usepackage{amsthm}
\usepackage[capitalize,noabbrev]{cleveref}

\theoremstyle{plain}
\newtheorem{theorem}{Theorem}[section]
\newtheorem{proposition}[theorem]{Proposition}
\newtheorem{lemma}[theorem]{Lemma}
\newtheorem{corollary}[theorem]{Corollary}
\theoremstyle{definition}
\newtheorem{definition}[theorem]{Definition}
\theoremstyle{remark}

\newcommand{\R}{\mathbb{R}}
\newcommand{\C}{\mathbb{C}}
\newcommand{\Q}{\mathbb{Q}}
\newcommand{\T}{\mathsf{T}}                 
\newcommand{\herm}{\ast}                    
\newcommand{\so}{\mathfrak{so}}
\newcommand{\GL}{\mathrm{GL}}
\newcommand{\Og}{\mathrm{O}}
\newcommand{\rank}{\operatorname{rank}}

\newcommand{\tr}{\operatorname{tr}}

\newcommand{\gmin}{g_{\min}}
\newcommand{\npos}{n_{+}}
\newcommand{\nneg}{n_{-}}
\newcommand{\syrk}{\textsc{syrk}}
\newcommand{\gemm}{\textsc{gemm}}

\definecolor{cGram}{HTML}{0276CF}      
\definecolor{cCompact}{HTML}{7FB2DD}   
\definecolor{cKhor}{HTML}{9B85B6}      
\definecolor{cKhorBar}{HTML}{BEB0D2}   
\definecolor{cKhorText}{HTML}{7C6A92}   
\definecolor{cRxtx}{HTML}{5FA08A}     
\definecolor{cLib}{HTML}{6B6B6B}       
\definecolor{cBar}{HTML}{C2C2C2}       
\definecolor{cNoPad}{HTML}{B5403A}     
\definecolor{cGrid}{HTML}{E6E6E6}
\pgfplotsset{
  paper/.style={
    scale only axis, axis lines=left, axis line style={-, black!60, line width=0.4pt},
    tick style={black!60, line width=0.4pt}, major tick length=2.5pt, tick align=outside,
    ticklabel style={font=\scriptsize}, label style={font=\footnotesize},
    title style={font=\footnotesize, yshift=-4pt, text height=1.6ex, text depth=0.5ex},
    yticklabel={\pgfmathprintnumber[assume math mode=true]{\tick}},
    ymajorgrids, grid style={cGrid, line width=0.4pt}, clip=false, xminorticks=false},
  gram/.style={cGram, line width=1.1pt, mark=none},
  khor/.style={cKhor, line width=0.9pt, mark=none},
  lib/.style={cLib, line width=0.9pt, mark=none},
  compact/.style={cCompact, line width=0.9pt, densely dashed, mark=none},
  gramtwo/.style={only marks, mark=*, mark size=1.7pt, cGram, mark options={fill=cGram, line width=0.8pt}},
  gramone/.style={only marks, mark=*, mark size=1.7pt, cGram, mark options={fill=white, line width=0.8pt}},
  khortwo/.style={only marks, mark=square*, mark size=1.5pt, cKhor, mark options={fill=cKhor, line width=0.8pt}},
  rxtx/.style={cRxtx, line width=0.9pt, mark=none},
  rxtxtwo/.style={only marks, mark=diamond*, mark size=2.1pt, cRxtx, mark options={fill=cRxtx, line width=0.8pt}},
  rxtxone/.style={only marks, mark=diamond*, mark size=2.1pt, cRxtx, mark options={fill=white, line width=0.8pt}},
  khorone/.style={only marks, mark=square*, mark size=1.5pt, cKhor, mark options={fill=white, line width=0.8pt}},
}
\pgfplotsset{                              
  gridk/.style={black!45, line width=0.8pt, mark=square*, mark size=1.4pt, mark options={solid, fill=black!45}},
  gridc/.style={cNoPad, line width=0.8pt, densely dashed, mark=*, mark size=1.5pt, mark options={solid, fill=white}},
  gridp/.style={black, line width=0.8pt, mark=*, mark size=1.5pt}}
\tikzset{gridk/.style={/pgfplots/gridk}, gridc/.style={/pgfplots/gridc}, gridp/.style={/pgfplots/gridp}}

\icmltitlerunning{A Faster Algorithm and a Lower Bound for Computing Gram Matrices}

\makeatletter
\@for\affilkey:=vaiv,hanwha,ku\do{%
  \stepcounter{@affiliationcounter}%
  \newcounter{@affil\affilkey}%
  \setcounter{@affil\affilkey}{\value{@affiliationcounter}}}%
\makeatother

\begin{document}

\twocolumn[
  \icmltitle{A Faster Algorithm and a Lower Bound for Computing Gram Matrices}

  \begin{icmlauthorlist}
    \icmlauthor{Kisu Yang}{vaiv,ku}
    \icmlauthor{Yoonna Jang}{hanwha}
  \end{icmlauthorlist}
  \icmlaffiliation{vaiv}{VAIV Company}
  \icmlaffiliation{hanwha}{Hanwha Aerospace}
  \icmlaffiliation{ku}{Korea University}
  \icmlcorrespondingauthor{Kisu Yang}{willow4@korea.ac.kr}

  \icmlkeywords{matrix multiplication, Gram matrix, symmetric rank-k update, bilinear complexity, lower bounds, numerical stability}

  \vskip 0.3in
]

\printAffiliationsAndNotice{}

\begin{abstract}
The Gram matrix $AA^\T$ of a real matrix $A$ is computed in least squares, covariance estimation, and optimizers such as Shampoo and Muon.
We present a faster algorithm, Gram-18: a recursive scheme on $4 \times 4$ block matrices with $18$ general products and $14$ recursive products of the form $XX^\T$.
Gram-18 costs about $0.514$ of a general product, where the best published scheme costs about $0.595$ with Strassen's algorithm for the general products.
A variant of our scheme loses at most three of the $24$ significant bits of single precision relative to the conventional algorithm.
On eight CPU threads and for $n \ge 16\mathrm{k}$, it is about $1.25$ times as fast as OpenBLAS and about $1.13$ times as fast as the best published scheme.
On an H200 GPU, it is about $1.35$ times as fast as cuBLAS at $n = 64\mathrm{k}$ and, in the 16-bit format BF16, up to $1.59$ times as fast as the general product for the shapes of the feed-forward weight matrices of current large language models.
We also prove that every real scheme on $4 \times 4$ blocks needs at least $17$ general products, one fewer than Gram-18.
\end{abstract}

\section{Introduction}
\label{sec:intro}

The Gram matrix $C = AA^\T$ of a real matrix $A$ is one of the
most frequently computed matrix products. It forms the normal equations of a
least-squares problem, the sample covariance of a data matrix, and the kernel
matrix of a kernel method. In machine learning, it also appears inside
optimizers. Shampoo and SOAP accumulate second-moment matrices $GG^\T$ of
gradients \citep{gupta2018shampoo,vyas2025soap}, K-FAC forms covariance
matrices of activations and backpropagated gradients
\citep{martens2015kfac}, and the Newton--Schulz iteration used by Muon multiplies a matrix by its transpose in every step \citep{jordan2024muon}.

Libraries compute $C$ with the symmetric rank-$k$ update (\syrk) of the Basic Linear
Algebra Subprograms (BLAS). Because $C$ is symmetric, only one triangle of it has to be computed, and \syrk\ needs about half the
arithmetic of a general matrix product (\gemm). Recursive block algorithms can do better. They split $A$ into blocks
and obtain the blocks of $C$ from fewer block products than the definition needs, as Strassen's algorithm
\citep{strassen1969} does for general products; some of these products again have the form $XX^\T$ and are computed by the same
algorithm. Two questions arise: how few products suffice, and whether the saving survives in practice, at the matrix
sizes and number formats of machine learning, where the additional additions of a recursive scheme compete with a
highly tuned library routine.

The first question is usually stated in terms of a ratio $\gamma$: the cost of $AA^\T$ divided by the cost of
a general product of the same size, when both are computed by a fast algorithm. The classical divide-and-conquer algorithm gives $\gamma = 2/3$. Over the
complex numbers and over finite fields, \citet{dumas2020fast} obtained
$\gamma = 1/2$; their construction needs a matrix $J$ with $JJ^\T = -I$,
which does not exist over the reals. Over the reals the ratio
was lowered to $26/41 \approx 0.634$ by \citet{rybin2025xxt} and to
$8/13 \approx 0.615$ and $22/37 \approx 0.595$ by
\citet{khoruzhii2025faster}, in each case by a computer search for a scheme
on $4 \times 4$ block matrices. We are not aware of any lower bound for
block sizes larger than two.

\paragraph{Contributions.}
A scheme on $b \times b$ block matrices is described by the number $g$ of
general products and the number $q$ of Gram products that it uses
(\cref{sec:model}). A Gram product has the form $XX^\T$, where $X$ is
a linear combination of blocks of $A$; it is a smaller instance of the same problem and can be computed recursively. This paper makes four contributions.

\begin{itemize}
\item \textbf{A scheme.} We give a scheme for $4 \times 4$ block matrices
  with $g = 18$ and $q = 14$, which we call Gram-18 (\cref{sec:scheme}).
  Its ratio is
  $\gamma = 18/35 \approx 0.514$, which is $16\%$ below $8/13$ and $13.5\%$
  below $22/37$, and close to the value $1/2$ that was previously available
  only over the complex numbers.
\item \textbf{Stability.} Equivalent forms of the scheme differ several-fold
  in rounding error. We give an error factor that predicts the measured
  error and use it to derive a variant that loses at most three bits of
  accuracy relative to the conventional, non-recursive algorithm, at any recursion depth
  we tested (\cref{sec:stability}).
\item \textbf{Measurements.} We implement Gram-18 and two published
  schemes in the same kernels for CPUs and for a GPU and compare them with \syrk\ of optimized libraries
  (\cref{sec:experiments}), in double (FP64) and single (FP32) precision and,
  on the GPU, in the 16-bit formats bfloat16 (BF16) and half precision (FP16). On eight CPU threads and for $n \ge 16\mathrm{k}$ (we write $1\mathrm{k}$ for $1024$) Gram-18 is
  $1.23$--$1.28$ times as fast as \syrk\ and $1.13$ times as fast as the best published scheme; on the GPU at $n = 64\mathrm{k}$ it is
  $1.34$--$1.36$ times as fast as \syrk. On the GPU it is faster than the library from $n = 5\mathrm{k}$ in FP64 and FP32 and from $n = 6\mathrm{k}$ in the 16-bit formats, and for the shapes of the
  feed-forward weight matrices of current large language models it is $1.11$--$1.59$ times as fast as the library.
  Pipelines dominated by a Gram matrix take $8$--$20\%$ less time.
\item \textbf{Lower bounds.} We prove that every real scheme for $4 \times 4$
  blocks uses at least $17$ general products, whatever the number of
  Gram products, and that a scheme for $b \times b$ blocks uses at least
  $b(b-1)$ (\cref{sec:lower}). For $4 \times 4$ blocks the gap between
  the bound and Gram-18 is one product, and we show that closing it would
  require a scheme of a specific kind.
\end{itemize}

The scheme and the lower bounds concern schemes whose only recursive
calls are Gram products, whereas the ratio $22/37$ of \citet{khoruzhii2025faster}
uses a further kind of recursive call (\cref{sec:model,sec:lower}).

\section{Preliminaries and prior work}
\label{sec:model}

\subsection{Schemes}

Fix a block size $b \ge 2$ and write the input as a $b \times b$ block matrix
$A = (A_{ik})_{i,k=1}^{b}$ whose blocks $A_{ik} \in \R^{r \times c}$ are
arbitrary matrices of a common shape. The output is $C = AA^\T$, with blocks
\begin{equation}
  C_{ij} = \sum_{k=1}^{b} A_{ik} A_{jk}^\T , \qquad 1 \le i,j \le b .
  \label{eq:target}
\end{equation}
Since $C_{ji} = C_{ij}^\T$, it suffices to compute $C_{ij}$ for $i \le j$.

A \emph{product} is a matrix $P = X Y^\T$ in which $X$ and $Y$ are real linear
combinations of the $b^2$ blocks,
\[
  X = \sum_{i,k} u_{ik} A_{ik}, \qquad Y = \sum_{i,k} v_{ik} A_{ik},
  \qquad u, v \in \R^{b^2}.
\]
We call $P$ a \emph{Gram product} if $u$ and $v$ are proportional, so that
$P$ is a multiple of $XX^\T$, and a \emph{general product} otherwise.

\begin{definition}
\label{def:scheme}
A \emph{$(g,q)$ scheme} of block size $b$ consists of $g$ general products
and $q$ Gram products $P_1, \dots, P_{g+q}$ together with real coefficients
$\alpha_{ijt}, \beta_{ijt}$ such that
\begin{equation}
  C_{ij} = \sum_{t} \alpha_{ijt}\, P_t + \beta_{ijt}\, P_t^\T
  \qquad (1 \le i \le j \le b)
  \label{eq:scheme}
\end{equation}
holds for all inputs $A$ and all block shapes $r \times c$.
\end{definition}

The blocks do not commute, so a scheme can be applied recursively: a Gram
product $XX^\T$ is an instance of the original problem for the matrix $X$, and
a general product is a rectangular matrix multiplication. Using $P_t^\T$ in
\eqref{eq:scheme} is free, since transposition costs no multiplications.

\paragraph{Matrix form.}
Index $\R^{b^2} = \R^b \otimes \R^b$ by pairs $(i,k)$. The expansion of
$P = XY^\T$ into the words $A_{ik} A_{jl}^\T$ has coefficient matrix $uv^\T$,
and $P^\T$ has coefficient matrix $vu^\T$. The target $C_{ij}$ has coefficient
matrix $E_{ij} \otimes I_b$, where $E_{ij}$ is the matrix unit. When the blocks
have at least two rows, which we always assume, the $b^4$ words are linearly independent as functions
of $A$ (Appendix~\ref{app:lower-proofs}). Hence
\eqref{eq:scheme} is equivalent to the matrix identities
\begin{equation}
  E_{ij} \otimes I_b = \sum_t \alpha_{ijt}\, u_t v_t^\T + \beta_{ijt}\, v_t u_t^\T
  \qquad (i \le j).
  \label{eq:matrixform}
\end{equation}
\subsection{Cost}
\label{sec:cost}

We count the cost of a scheme in two ways.

\paragraph{With conventional products.}
Suppose that the general products are computed by \gemm\ and the Gram products by \syrk. A general product
costs twice the arithmetic of a Gram product of the same size, and a Gram product of a quarter of the dimension
costs $1/64$ of the full one. One level of a $(g,q)$ scheme of block size $4$ therefore costs $(2g + q)/64$ of the
arithmetic of \syrk. For Gram-18 this is $(36 + 14)/64 = 0.78$, and $0.73$ if its Gram products are computed by a second
level of the scheme. This is the setting of our measurements (\cref{sec:experiments}).

\paragraph{With fast products.}
Let $M(n)$ be the number of scalar multiplications used by a fixed algorithm
for general $n \times n$ matrix multiplication, and let $S(n)$ be the number
used for $AA^\T$ with $A \in \R^{n \times n}$ when a $(g,q)$ scheme of block
size $b$ is applied recursively:
\[
  S(n) = q\, S(n/b) + g\, M(n/b).
\]
If $M(n) = n^{\omega}$ and $q < b^{\omega}$, then $S(n)/M(n)$ tends to
\begin{equation}
  \gamma = \frac{g}{b^{\omega} - q} .
  \label{eq:gamma}
\end{equation}
Following the literature we quote $\gamma$ for Strassen's algorithm,
$\omega = \log_2 7$, where $\gamma = g/(49 - q)$ for $b = 4$. For the conventional algorithm, $\omega = 3$, the ratio
is $g/(64 - q)$, and \syrk\ has ratio $1/2$. The exponent of
$AA^\T$ is that of matrix multiplication and is not affected. Schemes of this kind are useful for
the Strassen-like algorithms that are used in practice, but not for the asymptotically fastest ones: the
ratio of Gram-18 is below $1$ only for $\omega > 5/2$ (Appendix~\ref{app:scheme}).

\subsection{Prior work}

\Cref{tab:prior} lists the known ratios.

\paragraph{Block size two.}
The classical divide-and-conquer
algorithm splits $A$ into $2 \times 2$ blocks and uses four Gram and two
general products, which gives $\gamma = 2/3$ \citep{dumas2008dense,arrigoni2021efficiently}.
\citet{dumas2020fast,dumas2023some} reduce this to three Gram and two general
products, $\gamma = 1/2$, over fields that contain a matrix $J$ with $JJ^\T = -I$,
such as $\C$ or finite fields. They note that the construction gives no
improvement over $\R$ or $\Q$.

\paragraph{Block size four over the reals.}
\citet{rybin2025xxt} found a $4 \times 4$ scheme with $26$
general and $8$ Gram products, which they call RXTX, $\gamma = 26/41$. Using flip-graph
search \citep{kauers2023flip}, \citet{khoruzhii2025faster} gave a $(24,10)$ scheme,
$\gamma = 8/13$, in the first version of their preprint, and report
$\gamma = 22/37$ in the second version and in the published paper.

\paragraph{Triangular products.}
The value $22/37$ is obtained with a third kind of product. The $34$ products of the scheme behind it (Fig.~4 of
\citealp{khoruzhii2025faster}, version~2) consist of $22$ general products,
$8$ Gram products, and $4$ general products that enter only the
diagonal blocks $C_{ii}$, so that only their upper triangle is needed. We verified by exact computation that the same
products and coefficients compute the upper block triangle of $AB^\T$ for
\emph{independent} $A$ and $B$. The scheme is therefore a recursive algorithm
for the \emph{triangular product}, the map $(X,Y) \mapsto$ upper triangle of
$XY^\T$, with cost $T(n) = 12\,T(n/4) + 22\,M(n/4)$, which gives
the ratio $22/37$. In the sense of Definition~\ref{def:scheme}, where the only recursive calls are Gram products, it is a $(26,8)$ scheme. Triangular products are also studied by
\citet{rybin2025eca}, \citet{hashimoto2026structured} and \citet{demin2026multirhs}, who reports a ratio
of about $0.588$ with rectangular sub-products as well.

\paragraph{Position of this work.}
Our scheme and our lower bounds are for $(g,q)$ schemes in the sense of Definition~\ref{def:scheme}. Gram-18
has a smaller ratio than every real scheme in
\cref{tab:prior}, including those that use triangular products.

\begin{table*}[t]
  \caption{Schemes for $AA^\T$, in order of publication. ``General'', ``Gram'' and ``Triangular'' are the numbers of products
  of each kind in one step of the scheme; Gram and triangular products are recursive calls. $\gamma$ is the cost of $AA^\T$
  relative to a general product of the same size when general products are computed by Strassen's algorithm ($\omega = \log_2 7$)
  or conventionally ($\omega = 3$, where \syrk\ has $\gamma = 1/2$). v1 and v2 are the two versions of the cited preprint.}
  \label{tab:prior}
  \centering
  \small
  \setlength{\tabcolsep}{3.8pt}
  \begin{tabular}{@{}lcccccr@{\;}lr@{\;}l@{}}
    \toprule
    & & & & \multicolumn{2}{c}{Recursive} & \multicolumn{4}{c}{$\gamma$} \\
    \cmidrule(lr){5-6}\cmidrule(l){7-10}
    Scheme & Field & Blocks & General & Gram & Triangular & \multicolumn{2}{c}{$\omega = \log_2 7$} & \multicolumn{2}{c}{$\omega = 3$} \\
    \midrule
    Classical \citep{dumas2008dense,arrigoni2021efficiently} & any & $2\times 2$ & $2$ & $4$ & -- & $2/3$ & $\approx 0.667$ & $1/2$ & $= 0.500$ \\
    \citet{dumas2020fast} & $\C$, $\mathbb{F}_p$ & $2\times 2$ & $2$ & $3$ & -- & $1/2$ & $= 0.500$ & $2/5$ & $= 0.400$ \\
    RXTX \citep{rybin2025xxt} & $\R$ & $4\times 4$ & $26$ & $8$ & -- & $26/41$ & $\approx 0.634$ & $13/28$ & $\approx 0.464$ \\
    \citet{khoruzhii2025faster}, v1 & $\R$ & $4\times 4$ & $24$ & $10$ & -- & $8/13$ & $\approx 0.615$ & $4/9$ & $\approx 0.444$ \\
    \citet{khoruzhii2025faster}, v2 & $\R$ & $4\times 4$ & $22$ & $8$ & $4$ & $22/37$ & $\approx 0.595$ & $11/26$ & $\approx 0.423$ \\
    \citet{demin2026multirhs} & $\R$ & $4\times 4$ & \multicolumn{3}{c}{see text} & & $\approx 0.588$ & \multicolumn{2}{c}{--} \\
    \midrule
    \textbf{Gram-18} (ours) & $\R$ & $4\times 4$ & $18$ & $14$ & -- & $18/35$ & $\approx \textbf{0.514}$ & $9/25$ & $= \textbf{0.360}$ \\
    \bottomrule
  \end{tabular}
\end{table*}

\section{Gram-18: a scheme with 18 general and 14 Gram products}
\label{sec:scheme}

\begin{theorem}
\label{thm:scheme}
There is an $(18,14)$ scheme of block size $4$ over $\Q$. Its products have
coefficients in $\{0, \pm 1, \pm \tfrac12\}$ and its output coefficients lie
in $\{\pm\tfrac14, \pm 1\}$.
\end{theorem}

We call this scheme Gram-18. It is listed in Appendix~\ref{app:scheme}. The
proof is a finite
verification: one expands the $32$ products into the $256$ words
$A_{ik}A_{jl}^\T$ and checks the ten identities \eqref{eq:matrixform}. We did
this in exact rational arithmetic with two independently written programs;
the scheme and a verification script are part of the supplementary material.

Applied recursively, with Strassen's algorithm for the general products, it has the ratio
$18/35$ of \eqref{eq:gamma}; Corollary~\ref{cor:count} in Appendix~\ref{app:scheme} gives the exact number of multiplications.

\paragraph{What is different.}
The scheme uses $32$ products in total, against $34$ for the schemes of
\citet{rybin2025xxt} and \citet{khoruzhii2025faster}. The second
scheme of the latter (v2 in \cref{tab:prior}) remains valid when the two factors are independent
matrices (\cref{sec:model}); it does not use the fact that both factors are
the same matrix except through the symmetry of the output. In the
$(18,14)$ scheme, Gram products and transposed products $P_t^\T$ enter the
off-diagonal blocks $C_{ij}$, $i<j$. Such an identity can only hold when the
left and right factors are built from the same matrix $A$.

\paragraph{Symmetries and variants.}
The problem is unchanged if $A$ is multiplied by an invertible $4 \times 4$ matrix acting on its block rows
and by an orthogonal one acting on its block columns. The scheme of \cref{thm:scheme} therefore belongs to a family
parametrized by $\GL(4) \times \Og(4)$ and by rescalings of the
products (Appendix~\ref{app:scheme}). What matters in practice is that the schemes of the
family differ in their number of additions and in their rounding error. We
use two of them: a \emph{compact} variant with the fewest additions that we
found, which is the scheme of \cref{thm:scheme}, and an \emph{accurate} variant with a smaller rounding error. Both
are listed in Appendix~\ref{app:scheme} and compared in
\cref{sec:stability}.

\paragraph{Shapes.}
The blocks may be rectangular, so the scheme applies to
$A \in \R^{n \times m}$ whenever $4$ divides $n$ and $m$. Other sizes are
handled by padding or by peeling off at most three rows and columns.

\paragraph{How the scheme was found.}
A scheme with $g$ general products exists exactly when a certain fixed space of matrices is spanned by $g$ matrices of rank two
(\cref{sec:lower}). We searched for such configurations by nonlinear least
squares from random starting points, simplified the numerical solutions
using the symmetries above, and recovered exact rational solutions. \Cref{sec:lower} shows that no real scheme on $4 \times 4$ blocks has fewer than $17$
general products.

\section{Numerical stability}
\label{sec:stability}

Fast bilinear algorithms are less accurate than the conventional algorithm, which computes the product from its definition,
because intermediate quantities are larger than the result and cancel in the
output \citep{bini1980stability,higham2002accuracy}. Schemes with the
same $(g,q)$ differ widely in this respect. We define an error factor,
use it to choose between equivalent forms of Gram-18, and compare the
prediction with measurements.

\subsection{An error factor}
\label{sec:rho}

Write $w_{ijt}$ for the coefficients with which product $t$ enters the block
$C_{ij}$ or, transposed, the block $C_{ji}$.

The standard worst-case analysis \citep{bini1980stability,higham2002accuracy,ballard2016improving}
overestimates the error by several orders of magnitude at the
sizes of interest (Appendix~\ref{app:stability}). A better predictor is obtained by treating the rounding
errors of different products as independent. If the entries of $A$ are
independent with mean zero and equal variance, and each product $XY^\T$ is
computed with an error of Frobenius norm proportional to
$\|X\|_F \|Y\|_F$, then to first order the error of one level of the scheme
is $\rho$ times the error of the conventional algorithm, where
\[
  \rho^2 = \frac{1}{64} \sum_t \Bigl( \sum_{i,j} w_{ijt}^2 \Bigr)
           \|u_t\|_2^2\, \|v_t\|_2^2 .
\]
The normalization makes $\rho = 1$ for the conventional algorithm on
$4 \times 4$ blocks. The factor is invariant under rescaling of products and
under the orthogonal symmetries of \cref{sec:scheme}, but not under
$\GL(4)$. We write $\rho^2 = \rho_g^2 + \rho_q^2$ for the contributions of
general and Gram products. Only the Gram products recurse, so $\rho_q$ governs how the error grows with depth.

\subsection{Two variants of Gram-18}
\label{sec:variants}

We searched the family of \cref{sec:scheme} once for the fewest additions and once for the smallest $\rho$
(\cref{tab:variants}).

\begin{table*}[t]
  \caption{The two variants of Gram-18. Both have the same products up to the symmetries of \cref{sec:scheme} and the same
  ratio $\gamma = 18/35$; they differ in the linear combinations formed before and after the products. Additions are counted
  in blocks, without sharing common subexpressions. $\rho$ is the error factor of \cref{sec:rho}. Bits lost are $\log_2$ of
  the error relative to the conventional algorithm, for Gaussian $A$ in FP32 at $n = 4096$ with $L$ levels of recursion.}
  \label{tab:variants}
  \centering
  \small
  \begin{tabular}{@{}lllccccccc@{}}
    \toprule
    & & & \multicolumn{3}{c}{Additions} & & \multicolumn{3}{c}{Bits lost} \\
    \cmidrule(lr){4-6}\cmidrule(l){8-10}
    Variant & Minimizes & Coefficients & before & after & total & $\rho$ & $L=1$ & $L=2$ & $L=3$ \\
    \midrule
    Compact & additions & $\pm\tfrac14$, $\pm\tfrac12$, $\pm1$ & $128$ & $\phantom{0}92$ & $220$ & $4.27$ & $2.0$ & $2.9$ & $3.3$ \\
    Accurate & $\rho$ & dyadic, $\tfrac1{64}$ to $1$ & $190$ & $204$ & $394$ & $3.08$ & $1.5$ & $2.1$ & $2.2$ \\
    \bottomrule
  \end{tabular}
\end{table*}

The \emph{compact} variant minimizes the number of additions. The
\emph{accurate} variant minimizes
$\rho$ over transformations with dyadic entries (fractions
whose denominator is a power of two), so that multiplying by its coefficients is exact in binary floating-point arithmetic.
It is within $8\%$ of $\rho \approx 2.85$, the best value that we reach without this restriction. It
has $1.8$ times the additions of the compact one and, for zero-mean
inputs, loses about one bit less at three levels of recursion. Both variants
were verified in exact arithmetic. \Cref{sec:experiments} measures what the additional additions
cost in time; it is at most $2.7\%$ for large matrices.

\subsection{Measured error}

We measured the error in FP32 for
$A \in \R^{n \times n}$, $n = 4096$, with $L \le 3$ levels of recursion and conventional general products. The inputs are a standard Gaussian matrix, its entrywise positive part, and
a Gaussian matrix whose rows are scaled by $2^{s}$ with $s$ uniform in
$[0,10]$. We state the
error as the number of bits lost relative to the conventional
algorithm in FP32 on the same input, that is, as $\log_2$ of the
ratio of the two errors; FP32 carries $24$ significant bits. \Cref{tab:variants} gives the
results for Gaussian $A$ and \cref{tab:error} in Appendix~\ref{app:stability} those for all inputs. In absolute terms, the accurate variant has a relative error
between $2.9 \cdot 10^{-7}$ and $1.3 \cdot 10^{-6}$ for all inputs and depths: the
result is correct to about six significant decimal digits, against six to
seven for the conventional algorithm. Three observations follow.

First, for zero-mean inputs the one-level error ratio is close to $\rho$:
we measure $3.9$ and $2.9$ ($2.0$ and $1.5$ bits) for the compact and the accurate variant,
against $\rho = 4.27$ and $3.08$. The accurate variant also removes most of
the growth with depth.

Second, the scheme v2 of \citet{khoruzhii2025faster} loses about
$1.5$ bits at every depth, whereas Gram-18 loses more with each level. It has few
and simple Gram products ($\rho_q = 0.35$), so its error does not grow under
recursion. Gram-18 uses fewer multiplications at the price of up to one
additional bit in the accurate variant (\cref{tab:factors,tab:error} in Appendix~\ref{app:stability}).

Third, $\rho$ is derived for zero-mean inputs. For nonnegative inputs both
variants lose about three bits at two or more levels, and the accurate
variant has almost no advantage.

In FP64 the same ratios apply to a much smaller base error.

\subsection{Consequences for use}

A loss of two to three bits out of $24$ is immaterial when $C$ is consumed at an
accuracy far above the unit roundoff, as in covariance and kernel
matrices or damped second-order statistics in
optimizers. It matters close to the limit of
the format: an undamped Cholesky factorization of $AA^\T$ in FP32 fails when its condition number approaches
the reciprocal of the unit roundoff, about $10^{7}$, and a scheme that loses two bits reaches this limit at a
condition number about four times smaller.

Like Strassen's algorithm \citep{higham2002accuracy}, the schemes satisfy a
normwise but not a componentwise error bound. For badly scaled rows, the rows of $A$
should first be scaled to comparable norms (Appendix~\ref{app:stability}).

\section{Experiments}
\label{sec:experiments}

We measure the time of the product $AA^\T$ on a multicore CPU and on a GPU for Gram-18, for \syrk, and for the
schemes of \citet{rybin2025xxt} (RXTX) and \citet{khoruzhii2025faster}. On the CPU we also time pipelines that contain
the product. On the GPU we time the product alone.

\subsection{Setup}

\paragraph{Kernel.}
One step of a scheme has three phases: it forms the linear
combinations of blocks that enter the products, computes the
products, and assembles $C$ from them. A
general product is one call of \gemm, and a
Gram product is either one call of \syrk\ (of \gemm\ in the 16-bit formats on the GPU, where there is no \syrk) or a
recursive call of the kernel. A kernel that applies the scheme at $L$ levels has $L$ nested calls, and each kernel runs with
the number of levels that is fastest for it at the given size. The general products are conventional, as in the first
count of \cref{sec:cost}. Using Strassen's algorithm for them saves a further $2$--$8\%$ on one thread and
up to $4\%$ on eight, and is slower on $16$ (Appendix~\ref{app:more}).

On the CPU the kernel is a multithreaded C program on top of the BLAS. On the GPU the products
are calls of cuBLAS, the BLAS library of NVIDIA, and the first and third phases are CUDA kernels generated from the
coefficients of the scheme. In the 16-bit formats they compute in FP32 and round once when they store a result.

\paragraph{Schemes.}
Gram-18 is the accurate variant of \cref{sec:variants} unless we say otherwise. The published schemes are RXTX and the
second scheme of \citet{khoruzhii2025faster} (v2 in \cref{tab:prior}, the one of the published paper), both $(26,8)$ schemes in the sense of Definition~\ref{def:scheme}. We implemented
them in the same kernels with the same tuning procedure, and where a general product enters only diagonal
blocks of $C$ we compute only one triangle of it (Appendix~\ref{app:more}).

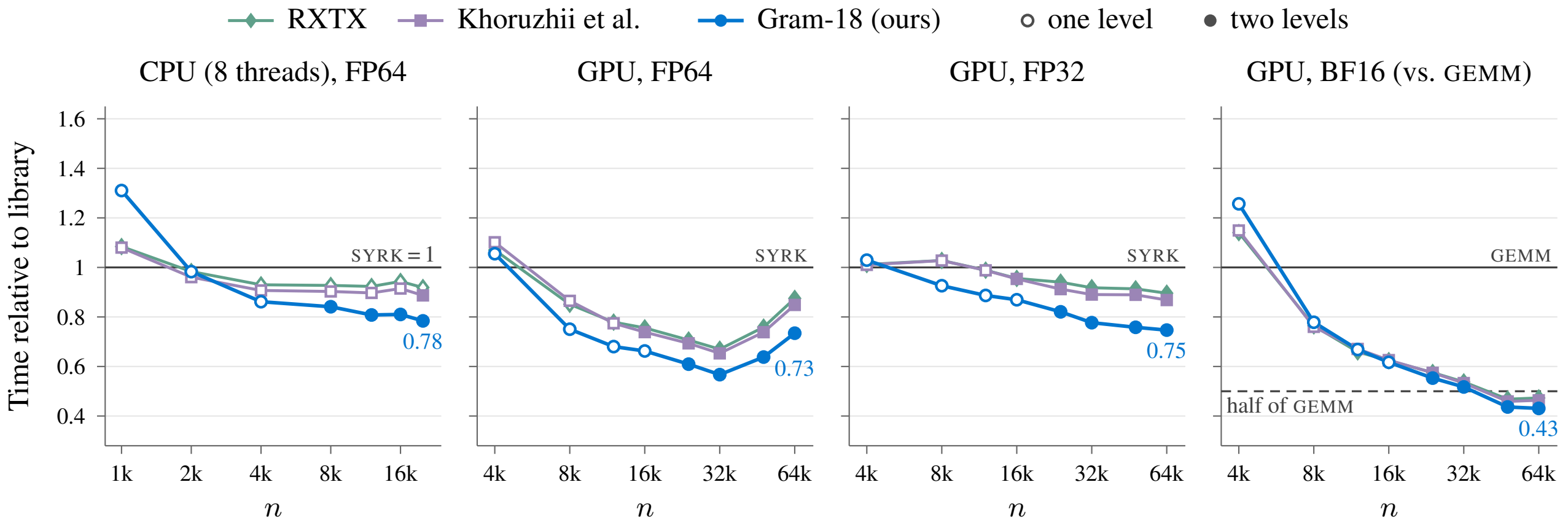
\begin{figure*}[t]
  \centering
\begin{tikzpicture}[x=1pt, y=1pt, baseline, font=\footnotesize]
\draw[cRxtx, line width=0.9pt] (0,0) -- (14,0); \node[cRxtx, mark options={fill=cRxtx, line width=0.8pt}, mark size=2.1pt, inner sep=0] at (7,0) {\pgfuseplotmark{diamond*}}; \node[anchor=base west, inner sep=0] at (18,-2.4) {RXTX};
\draw[cKhor, line width=0.9pt] (52,0) -- (66,0); \node[cKhor, mark options={fill=cKhor, line width=0.8pt}, mark size=1.7pt, inner sep=0] at (59,0) {\pgfuseplotmark{square*}}; \node[anchor=base west, inner sep=0] at (70,-2.4) {Khoruzhii et al.};
\draw[cGram, line width=1.1pt] (144,0) -- (158,0); \node[cGram, mark options={fill=cGram, line width=0.8pt}, mark size=1.7pt, inner sep=0] at (151,0) {\pgfuseplotmark{*}}; \node[anchor=base west, inner sep=0] at (162,-2.4) {Gram-18 (ours)};
\draw[black!70, line width=0.8pt, fill=white] (245,0) circle[radius=1.7]; \node[anchor=base west, inner sep=0] at (251,-2.4) {one level};
\node[black!70, mark options={fill=black!70, line width=0.8pt}, mark size=1.7pt, inner sep=0] at (301,0) {\pgfuseplotmark{*}}; \node[anchor=base west, inner sep=0] at (307,-2.4) {two levels};
\end{tikzpicture}\\[3pt]
\begin{tikzpicture}
\begin{groupplot}[group style={group size=4 by 1, horizontal sep=11pt, yticklabels at=edge left}, paper, width=103pt, height=104pt, ymin=0.28, ymax=1.65, ytick={0.4,0.6,0.8,1,1.2,1.4,1.6}, xlabel={$n$}]
\nextgroupplot[title={CPU (8 threads), FP64}, xmode=log, log basis x=2, xtick={1,2,4,8,16}, xticklabels={1k,2k,4k,8k,16k}, xmin=0.85, xmax=24, ylabel={Time relative to library}]
\draw[black!75, line width=0.6pt] (axis cs:0.85,1) -- (axis cs:24,1);
\node[font=\scriptsize, black!75, anchor=south east, inner sep=1.5pt] at (axis cs:24,1) {\syrk\,=\,1};
\addplot[rxtx] coordinates {(1,1.0843) (2,0.9833) (4,0.9299) (8,0.9273) (12,0.9232) (16,0.9434) (20,0.9187)};
\addplot[rxtxone] coordinates {(1,1.0843) (2,0.9833) (4,0.9299) (8,0.9273) (12,0.9232) (16,0.9434) (20,0.9187)};
\addplot[khor] coordinates {(1,1.0800) (2,0.9607) (4,0.9070) (8,0.9029) (12,0.8970) (16,0.9147) (20,0.8870)};
\addplot[khorone] coordinates {(1,1.0800) (2,0.9607) (4,0.9070) (8,0.9029) (12,0.8970) (16,0.9147)};
\addplot[khortwo] coordinates {(20,0.8870)};
\addplot[gram] coordinates {(1,1.3104) (2,0.9829) (4,0.8615) (8,0.8412) (12,0.8080) (16,0.8101) (20,0.7841)};
\addplot[gramone] coordinates {(1,1.3104) (2,0.9829) (4,0.8615)};
\addplot[gramtwo] coordinates {(8,0.8412) (12,0.8080) (16,0.8101) (20,0.7841)};
\node[font=\scriptsize, cGram, anchor=north, inner sep=3.5pt] at (axis cs:20,0.7841) {0.78};
\nextgroupplot[title={GPU, FP64}, xmode=log, log basis x=2, xtick={4,8,16,32,64}, xticklabels={4k,8k,16k,32k,64k}, xmin=3.4, xmax=76]
\draw[black!75, line width=0.6pt] (axis cs:3.4,1) -- (axis cs:76,1);
\node[font=\scriptsize, black!75, anchor=south east, inner sep=1.5pt] at (axis cs:76,1) {\syrk};
\addplot[rxtx] coordinates {(4,1.0702) (8,0.8511) (12,0.7791) (16,0.7558) (24,0.7068) (32,0.6697) (48,0.7588) (64,0.8747)};
\addplot[rxtxone] coordinates {(4,1.0702) (8,0.8511) (12,0.7791)};
\addplot[rxtxtwo] coordinates {(16,0.7558) (24,0.7068) (32,0.6697) (48,0.7588) (64,0.8747)};
\addplot[khor] coordinates {(4,1.1016) (8,0.8651) (12,0.7744) (16,0.7388) (24,0.6934) (32,0.6530) (48,0.7385) (64,0.8486)};
\addplot[khorone] coordinates {(4,1.1016) (8,0.8651) (12,0.7744)};
\addplot[khortwo] coordinates {(16,0.7388) (24,0.6934) (32,0.6530) (48,0.7385) (64,0.8486)};
\addplot[gram] coordinates {(4,1.0553) (8,0.7505) (12,0.6803) (16,0.6626) (24,0.6094) (32,0.5670) (48,0.6380) (64,0.7344)};
\addplot[gramone] coordinates {(4,1.0553) (8,0.7505) (12,0.6803) (16,0.6626)};
\addplot[gramtwo] coordinates {(24,0.6094) (32,0.5670) (48,0.6380) (64,0.7344)};
\node[font=\scriptsize, cGram, anchor=north, inner sep=8pt] at (axis cs:64,0.7344) {0.73};
\nextgroupplot[title={GPU, FP32}, xmode=log, log basis x=2, xtick={4,8,16,32,64}, xticklabels={4k,8k,16k,32k,64k}, xmin=3.4, xmax=76]
\draw[black!75, line width=0.6pt] (axis cs:3.4,1) -- (axis cs:76,1);
\node[font=\scriptsize, black!75, anchor=south east, inner sep=1.5pt] at (axis cs:76,1) {\syrk};
\addplot[rxtx] coordinates {(4,1.0119) (8,1.0281) (12,0.9888) (16,0.9555) (24,0.9404) (32,0.9179) (48,0.9135) (64,0.8958)};
\addplot[rxtxone] coordinates {(4,1.0119) (8,1.0281) (12,0.9888)};
\addplot[rxtxtwo] coordinates {(16,0.9555) (24,0.9404) (32,0.9179) (48,0.9135) (64,0.8958)};
\addplot[khor] coordinates {(4,1.0102) (8,1.0276) (12,0.9881) (16,0.9536) (24,0.9124) (32,0.8904) (48,0.8894) (64,0.8683)};
\addplot[khorone] coordinates {(4,1.0102) (8,1.0276) (12,0.9881)};
\addplot[khortwo] coordinates {(16,0.9536) (24,0.9124) (32,0.8904) (48,0.8894) (64,0.8683)};
\addplot[gram] coordinates {(4,1.0294) (8,0.9261) (12,0.8868) (16,0.8694) (24,0.8207) (32,0.7769) (48,0.7582) (64,0.7469)};
\addplot[gramone] coordinates {(4,1.0294) (8,0.9261) (12,0.8868) (16,0.8694)};
\addplot[gramtwo] coordinates {(24,0.8207) (32,0.7769) (48,0.7582) (64,0.7469)};
\node[font=\scriptsize, cGram, anchor=north, inner sep=3.5pt] at (axis cs:64,0.7469) {0.75};
\nextgroupplot[title={GPU, BF16 (vs.\ \gemm)}, xmode=log, log basis x=2, xtick={4,8,16,32,64}, xticklabels={4k,8k,16k,32k,64k}, xmin=3.4, xmax=76]
\draw[black!75, line width=0.6pt] (axis cs:3.4,1) -- (axis cs:76,1);
\node[font=\scriptsize, black!75, anchor=south east, inner sep=1.5pt] at (axis cs:76,1) {\gemm};
\draw[black!75, line width=0.6pt, densely dashed] (axis cs:3.4,0.5) -- (axis cs:76,0.5);
\node[font=\scriptsize, black!75, anchor=north west, inner sep=1.5pt] at (axis cs:3.4,0.5) {half of \gemm};
\addplot[rxtx] coordinates {(4,1.1405) (8,0.7641) (12,0.6590) (16,0.6235) (24,0.5756) (32,0.5376) (48,0.4680) (64,0.4730)};
\addplot[rxtxone] coordinates {(4,1.1405) (8,0.7641) (12,0.6590) (16,0.6235)};
\addplot[rxtxtwo] coordinates {(24,0.5756) (32,0.5376) (48,0.4680) (64,0.4730)};
\addplot[khor] coordinates {(4,1.1491) (8,0.7600) (12,0.6708) (16,0.6257) (24,0.5745) (32,0.5330) (48,0.4589) (64,0.4635)};
\addplot[khorone] coordinates {(4,1.1491) (8,0.7600) (12,0.6708) (16,0.6257)};
\addplot[khortwo] coordinates {(24,0.5745) (32,0.5330) (48,0.4589) (64,0.4635)};
\addplot[gram] coordinates {(4,1.2567) (8,0.7785) (12,0.6686) (16,0.6169) (24,0.5531) (32,0.5173) (48,0.4365) (64,0.4308)};
\addplot[gramone] coordinates {(4,1.2567) (8,0.7785) (12,0.6686) (16,0.6169)};
\addplot[gramtwo] coordinates {(24,0.5531) (32,0.5173) (48,0.4365) (64,0.4308)};
\node[font=\scriptsize, cGram, anchor=north, inner sep=3.5pt] at (axis cs:64,0.4308) {0.43};
\end{groupplot}
\end{tikzpicture}
  \caption{Time for $AA^\T$ with $A \in \R^{n \times n}$ relative to the library routine; below $1$ is faster than the
  library ($1\mathrm{k} = 1024$). The library routine is \syrk, except in BF16, where cuBLAS has none and it is \gemm;
  the dashed line is half the time of \gemm, which a symmetric routine would ideally need. Open markers: the scheme is
  fastest with one level; filled markers: with two. The printed numbers are the last values of Gram-18. In FP64 at $n = 64\mathrm{k}$ on the GPU the general
  products are computed in groups of eight to fit into the memory.}
  \label{fig:time}
\end{figure*}

\paragraph{Library routines.}
On the CPU the baseline is \syrk\ of OpenBLAS~0.3.31 with its AVX-512 kernels. On the GPU it is \syrk\ of cuBLAS in
FP64 and FP32. cuBLAS has no \syrk\ for BF16 and FP16, the 16-bit formats that are common in training,
with $8$ and $11$ significant bits; in these formats the baseline is \gemm. We call the baseline of a format the
\emph{library routine}.

\paragraph{Protocol.}
The CPU has two AMD EPYC~9124 processors with $16$ cores each, and all runs
are pinned to one processor. The GPU is one NVIDIA H200 with cuBLAS~13, where every routine returns the full
symmetric matrix. Each time is the median of ten repetitions. All sizes are multiples of $1024$. On the CPU we leave $128$ unused bytes after each row
of every matrix, following \citet{intel2025mkl}; without them \syrk\ would take $28\%$ more time at
$n = 16\mathrm{k}$ on eight threads, which would overstate our speed-up.
Appendix~\ref{app:more} gives the details.

The figures show the time of a scheme relative to the library routine. In the text we mostly state its reciprocal, the
\emph{speed-up}: a scheme that takes $0.8$ of the time of the library routine is $1.25$ times as fast.

\subsection{Time on a CPU}

\Cref{fig:time} shows the times on eight threads in FP64.
The other thread counts and FP32 are in \cref{fig:cpu-all} in Appendix~\ref{app:more}.

\paragraph{Against \syrk.}
In FP64 Gram-18 is faster than \syrk\ from $n = 2\mathrm{k}$ on one and eight
threads and from $n = 4\mathrm{k}$ on $16$; in FP32 on $8$ and $16$ threads, from the next larger size. For $n \ge 16\mathrm{k}$ it
is $1.23$--$1.28$ times as fast as \syrk\ on eight threads
and $1.29$--$1.30$ times on one. The time ratios, $0.78$--$0.81$ and $0.77$--$0.78$, are close to the arithmetic counts of $0.78$ and $0.73$ (\cref{sec:cost}).
On $16$ threads the gain is smaller, $1.14$--$1.17$ times for $n \ge 12\mathrm{k}$, because
the additions are limited by memory bandwidth and
do not scale with the number of threads as the products do.

\paragraph{Against the published schemes.}
For $n \ge 12\mathrm{k}$ on one or eight threads, Gram-18 is
$1.11$--$1.15$ times as fast as the scheme of \citet{khoruzhii2025faster} and $1.14$--$1.19$ times as fast as RXTX. On $16$ threads
it is $1.06$--$1.07$ times as fast as the scheme of \citet{khoruzhii2025faster}. In FP64 up to
$n = 2\mathrm{k}$, and in FP32 up to $n = 4\mathrm{k}$, on $8$ and $16$ threads it has no advantage over the published schemes, which
have fewer additions.

\paragraph{Compact against accurate.}
The accurate variant is at most $2.7\%$ slower than the compact one for $n \ge 8\mathrm{k}$. For large matrices the choice between them
is therefore about accuracy, not speed.

\subsection{Time on a GPU}
\label{sec:gpu}

\paragraph{Against the library routine.}
\Cref{fig:time} shows the times; FP16 behaves like BF16. Gram-18 is faster than the library routine from
$n = 5\mathrm{k}$ in FP64 and FP32 and from $n = 6\mathrm{k}$ in the 16-bit formats
(Appendix~\ref{app:more}). In FP64 it is $1.33$ times as fast as \syrk\ at
$n = 8\mathrm{k}$, $1.76$ times at $32\mathrm{k}$ and $1.36$ times at $64\mathrm{k}$; in FP32 the speed-up
rises from $1.08$ to $1.34$. The FP64
speed-up is not monotone because the speed of \syrk\ varies with
$n$, while that of Gram-18 varies much less (Appendix~\ref{app:more}). In the
16-bit formats Gram-18 is $1.93$--$1.97$ times as fast as \gemm\ at $n = 32\mathrm{k}$ and $2.20$--$2.32$ times at
$64\mathrm{k}$. A symmetric routine would ideally need half the time of \gemm\ (the dashed line in \cref{fig:time}). Gram-18 takes less than
this only from $n = 48\mathrm{k}$, and $0.86$--$0.91$ of it at
$64\mathrm{k}$.

\paragraph{Against the published schemes.}
For $n \ge 8\mathrm{k}$ Gram-18 is $1.12$--$1.16$ times as fast as the scheme of \citet{khoruzhii2025faster} in FP64 and
$1.10$--$1.17$ times in FP32. In the
16-bit formats the three schemes are within $5\%$ of each other from
$n = 8\mathrm{k}$ to $24\mathrm{k}$, and Gram-18 is $1.08$ times as fast as the scheme of \citet{khoruzhii2025faster} at
$64\mathrm{k}$. In these formats the products are more than ten times faster than in FP32, while the additions are limited by memory bandwidth in every
format: the first and third phases take $4$--$6\%$ of the time of Gram-18
in FP32 and $20$--$25\%$ in BF16.

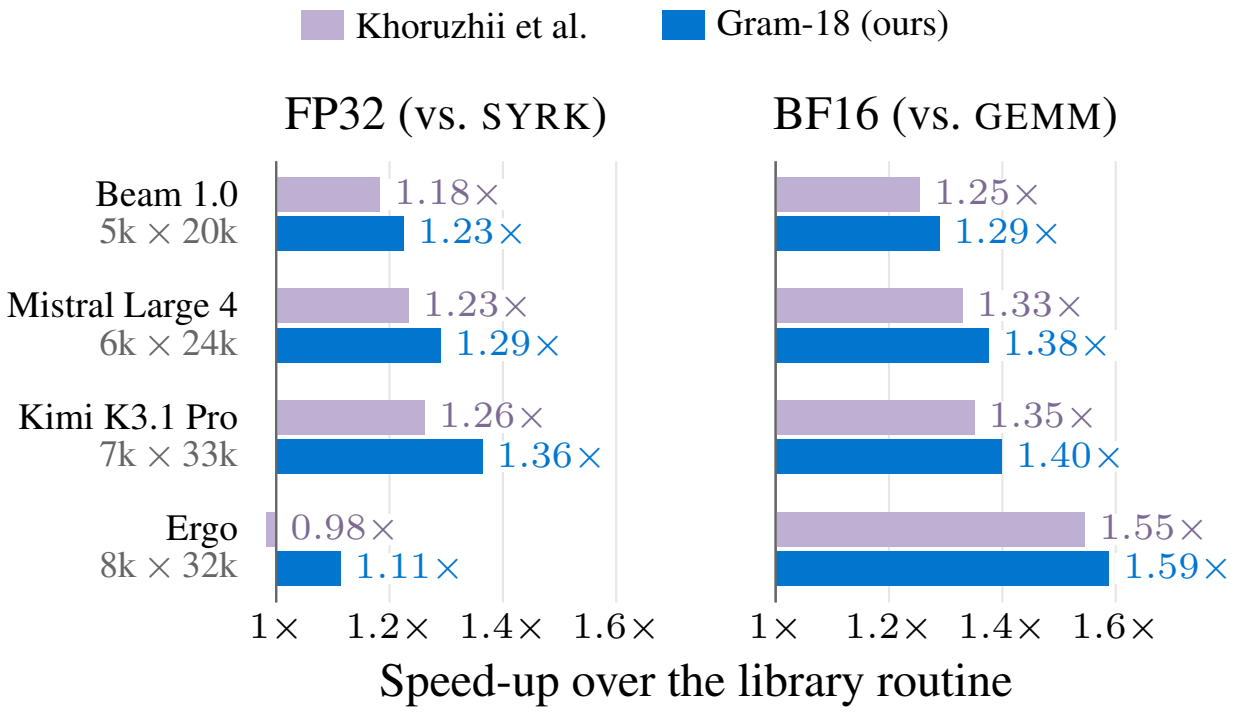
\begin{figure}[t]
  \centering
\begin{tikzpicture}[x=1pt, y=1pt, font=\scriptsize, baseline]
\fill[cKhorBar] (0,-2.8) rectangle (8,2.8); \node[anchor=west, inner sep=2pt] at (8,0) {Khoruzhii et al.};
\fill[cGram] (68,-2.8) rectangle (76,2.8); \node[anchor=west, inner sep=2pt] at (76,0) {Gram-18 (ours)};
\end{tikzpicture}\\[4pt]
\begin{tikzpicture}[x=1pt, y=1pt, font=\scriptsize]
\draw[black!60, line width=0.4pt] (0,3) -- (0,-80); \node[anchor=north, inner sep=2pt] at (0,-80) {$1\times$};
\draw[cGrid, line width=0.4pt] (21.3333,3) -- (21.3333,-80); \node[anchor=north, inner sep=2pt] at (21.3333,-80) {$1.2\times$};
\draw[cGrid, line width=0.4pt] (42.6667,3) -- (42.6667,-80); \node[anchor=north, inner sep=2pt] at (42.6667,-80) {$1.4\times$};
\draw[cGrid, line width=0.4pt] (64,3) -- (64,-80); \node[anchor=north, inner sep=2pt] at (64,-80) {$1.6\times$};
\node[anchor=south, font=\footnotesize] at (32,4) {FP32 (vs.\ \syrk)};
\node[anchor=east, align=right, inner sep=0pt] at (-7,-6.9) {Beam 1.0\\[-1pt]\textcolor{black!60}{5k\,$\times$\,20k}};
\fill[cKhorBar] (0.00,0) rectangle (19.55,-6.4); \node[anchor=west, fill=white, inner xsep=1.5pt, inner ysep=0.2pt, xshift=1pt, text=cKhorText] at (19.55,-3.2) {$1.18\times$};
\fill[cGram] (0.00,-7.4) rectangle (24.04,-13.8); \node[anchor=west, fill=white, inner xsep=1.5pt, inner ysep=0.2pt, xshift=1pt, text=cGram] at (24.04,-10.6) {$1.23\times$};
\node[anchor=east, align=right, inner sep=0pt] at (-7,-27.9) {Mistral Large 4\\[-1pt]\textcolor{black!60}{6k\,$\times$\,24k}};
\fill[cKhorBar] (0.00,-21) rectangle (24.97,-27.4); \node[anchor=west, fill=white, inner xsep=1.5pt, inner ysep=0.2pt, xshift=1pt, text=cKhorText] at (24.97,-24.2) {$1.23\times$};
\fill[cGram] (0.00,-28.4) rectangle (30.99,-34.8); \node[anchor=west, fill=white, inner xsep=1.5pt, inner ysep=0.2pt, xshift=1pt, text=cGram] at (30.99,-31.6) {$1.29\times$};
\node[anchor=east, align=right, inner sep=0pt] at (-7,-48.9) {Kimi K3.1 Pro\\[-1pt]\textcolor{black!60}{7k\,$\times$\,33k}};
\fill[cKhorBar] (0.00,-42) rectangle (27.97,-48.4); \node[anchor=west, fill=white, inner xsep=1.5pt, inner ysep=0.2pt, xshift=1pt, text=cKhorText] at (27.97,-45.2) {$1.26\times$};
\fill[cGram] (0.00,-49.4) rectangle (38.84,-55.8); \node[anchor=west, fill=white, inner xsep=1.5pt, inner ysep=0.2pt, xshift=1pt, text=cGram] at (38.84,-52.6) {$1.36\times$};
\node[anchor=east, align=right, inner sep=0pt] at (-7,-69.9) {Ergo\\[-1pt]\textcolor{black!60}{8k\,$\times$\,32k}};
\fill[cKhorBar] (0.00,-63) rectangle (-1.93,-69.4); \node[anchor=west, fill=white, inner xsep=1.5pt, inner ysep=0.2pt, xshift=1pt, text=cKhorText] at (0.00,-66.2) {$0.98\times$};
\fill[cGram] (0.00,-70.4) rectangle (12.13,-76.8); \node[anchor=west, fill=white, inner xsep=1.5pt, inner ysep=0.2pt, xshift=1pt, text=cGram] at (12.13,-73.6) {$1.11\times$};
\draw[black!60, line width=0.4pt] (94,3) -- (94,-80); \node[anchor=north, inner sep=2pt] at (94,-80) {$1\times$};
\draw[cGrid, line width=0.4pt] (115.333,3) -- (115.333,-80); \node[anchor=north, inner sep=2pt] at (115.333,-80) {$1.2\times$};
\draw[cGrid, line width=0.4pt] (136.667,3) -- (136.667,-80); \node[anchor=north, inner sep=2pt] at (136.667,-80) {$1.4\times$};
\draw[cGrid, line width=0.4pt] (158,3) -- (158,-80); \node[anchor=north, inner sep=2pt] at (158,-80) {$1.6\times$};
\node[anchor=south, font=\footnotesize] at (126,4) {BF16 (vs.\ \gemm)};
\fill[cKhorBar] (94.00,0) rectangle (121.12,-6.4); \node[anchor=west, fill=white, inner xsep=1.5pt, inner ysep=0.2pt, xshift=1pt, text=cKhorText] at (121.12,-3.2) {$1.25\times$};
\fill[cGram] (94.00,-7.4) rectangle (124.81,-13.8); \node[anchor=west, fill=white, inner xsep=1.5pt, inner ysep=0.2pt, xshift=1pt, text=cGram] at (124.81,-10.6) {$1.29\times$};
\fill[cKhorBar] (94.00,-21) rectangle (129.16,-27.4); \node[anchor=west, fill=white, inner xsep=1.5pt, inner ysep=0.2pt, xshift=1pt, text=cKhorText] at (129.16,-24.2) {$1.33\times$};
\fill[cGram] (94.00,-28.4) rectangle (134.06,-34.8); \node[anchor=west, fill=white, inner xsep=1.5pt, inner ysep=0.2pt, xshift=1pt, text=cGram] at (134.06,-31.6) {$1.38\times$};
\fill[cKhorBar] (94.00,-42) rectangle (131.45,-48.4); \node[anchor=west, fill=white, inner xsep=1.5pt, inner ysep=0.2pt, xshift=1pt, text=cKhorText] at (131.45,-45.2) {$1.35\times$};
\fill[cGram] (94.00,-49.4) rectangle (136.54,-55.8); \node[anchor=west, fill=white, inner xsep=1.5pt, inner ysep=0.2pt, xshift=1pt, text=cGram] at (136.54,-52.6) {$1.40\times$};
\fill[cKhorBar] (94.00,-63) rectangle (152.22,-69.4); \node[anchor=west, fill=white, inner xsep=1.5pt, inner ysep=0.2pt, xshift=1pt, text=cKhorText] at (152.22,-66.2) {$1.55\times$};
\fill[cGram] (94.00,-70.4) rectangle (156.77,-76.8); \node[anchor=west, fill=white, inner xsep=1.5pt, inner ysep=0.2pt, xshift=1pt, text=cGram] at (156.77,-73.6) {$1.59\times$};
\draw[black!60, line width=0.4pt] (0,3) -- (0,-80);
\draw[black!60, line width=0.4pt] (94,3) -- (94,-80);
\node[anchor=north, font=\footnotesize] at (79,-88) {Speed-up over the library routine};
\end{tikzpicture}
  \caption{Speed-up on the GPU for $AA^\T$ over the library routine, that is, the time of the library routine divided by
  the time of the scheme (higher is faster), for $A$ of the shapes of the dense feed-forward weight matrices of four language models.}
  \label{fig:weights}
\end{figure}

\paragraph{Shapes of current weight matrices.}
Optimizers that orthogonalize a weight matrix multiply it by its transpose in every step \citep{jordan2024muon}, and the Gram
matrix has the dimension of the shorter side. In large open-weight
language models of 2026 this side is $5\mathrm{k}$ to $8\mathrm{k}$, and the dense feed-forward layers have shapes from
$5\mathrm{k} \times 20\mathrm{k}$ to $8\mathrm{k} \times 32\mathrm{k}$
\citep{reflection2026beam,mistral2026large4,moonshot2026kimi,amazon2026ergo}. For these shapes Gram-18 is
$1.29$--$1.59$ times as fast as \gemm\ in BF16 and $1.11$--$1.36$ times as fast as \syrk\ in FP32
(\cref{fig:weights}), and $1.03$--$1.13$ times as fast as the scheme of \citet{khoruzhii2025faster}. Appendix~\ref{app:more} gives the
square sizes and the other formats. The expert layers of mixture-of-experts models are smaller and do not gain.

\paragraph{Memory.}
The times above are for the \emph{full workspace}: the kernel holds all products of a level at once and needs $6.1$ to
$6.5$ times the memory of $A$, including the result. With the \emph{small workspace} it computes the products five at a
time and needs $1.9$ times. This is $3$--$9\%$ slower in FP32,
$1$--$13\%$ in FP64 and $27$--$65\%$ in the 16-bit formats for $n \ge 8\mathrm{k}$.

\paragraph{Accuracy.}
The error of Gram-18 is within
$0.6$ bits of that of \gemm\ of cuBLAS in FP64 and FP32 at $n = 16\mathrm{k}$. This is less than the loss in \cref{sec:stability}
because the product of cuBLAS is itself less accurate than that of OpenBLAS. In the 16-bit formats it loses $0.9$--$2.0$ bits with one level
and $1.4$--$2.7$ with two (Appendix~\ref{app:more}).

\subsection{Pipelines on a CPU}

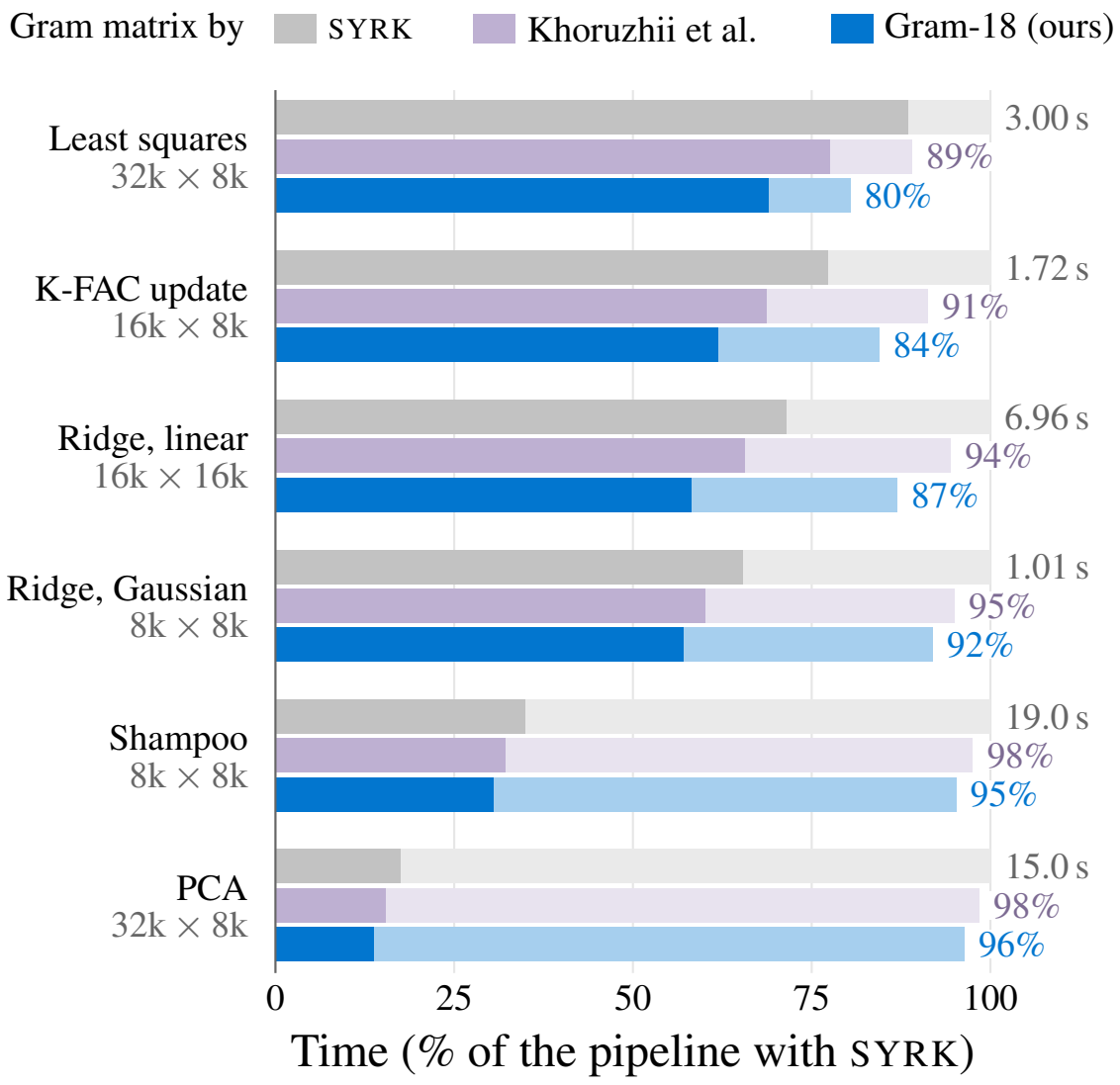
\begin{figure}[t]
  \centering
\begin{tikzpicture}[x=1pt, y=1pt, font=\scriptsize, baseline]
\node[anchor=east] at (-2,0) {Gram matrix by};
\fill[cBar] (0,-2.8) rectangle (8,2.8); \node[anchor=west, inner sep=2pt] at (8,0) {\syrk};
\fill[cKhorBar] (38,-2.8) rectangle (46,2.8); \node[anchor=west, inner sep=2pt] at (46,0) {Khoruzhii et al.};
\fill[cGram] (106,-2.8) rectangle (114,2.8); \node[anchor=west, inner sep=2pt] at (114,0) {Gram-18 (ours)};
\end{tikzpicture}\\[4pt]
\begin{tikzpicture}[x=1pt, y=1pt, font=\scriptsize]
\draw[cGrid, line width=0.4pt] (0,2) -- (0,-166); \node[anchor=north, inner sep=2pt] at (0,-166) {0};
\draw[cGrid, line width=0.4pt] (34,2) -- (34,-166); \node[anchor=north, inner sep=2pt] at (34,-166) {25};
\draw[cGrid, line width=0.4pt] (68,2) -- (68,-166); \node[anchor=north, inner sep=2pt] at (68,-166) {50};
\draw[cGrid, line width=0.4pt] (102,2) -- (102,-166); \node[anchor=north, inner sep=2pt] at (102,-166) {75};
\draw[cGrid, line width=0.4pt] (136,2) -- (136,-166); \node[anchor=north, inner sep=2pt] at (136,-166) {100};
\node[anchor=north, font=\footnotesize] at (68,-174) {Time (\% of the pipeline with \syrk)};
\node[anchor=east, align=right, inner sep=0pt] at (-5,-11.1) {Least squares\\[-1pt]\textcolor{black!60}{32k\,$\times$\,8k}};
\fill[cBar] (0,0) rectangle (120.49,-6.4); \fill[cBar!35] (120.49,0) rectangle (136.00,-6.4); \node[anchor=west, fill=white, inner xsep=1.5pt, inner ysep=0.2pt, xshift=1pt, text=black!60] at (136.00,-3.2) {3.00\,s};
\fill[cKhorBar] (0,-7.4) rectangle (105.56,-13.8); \fill[cKhorBar!35] (105.56,-7.4) rectangle (121.11,-13.8); \node[anchor=west, fill=white, inner xsep=1.5pt, inner ysep=0.2pt, xshift=1pt, text=cKhorText] at (121.11,-10.6) {89\%};
\fill[cGram] (0,-14.8) rectangle (93.82,-21.2); \fill[cGram!35] (93.82,-14.8) rectangle (109.36,-21.2); \node[anchor=west, fill=white, inner xsep=1.5pt, inner ysep=0.2pt, xshift=1pt, text=cGram] at (109.36,-18) {80\%};
\node[anchor=east, align=right, inner sep=0pt] at (-5,-39.6) {K-FAC update\\[-1pt]\textcolor{black!60}{16k\,$\times$\,8k}};
\fill[cBar] (0,-28.5) rectangle (105.13,-34.9); \fill[cBar!35] (105.13,-28.5) rectangle (136.00,-34.9); \node[anchor=west, fill=white, inner xsep=1.5pt, inner ysep=0.2pt, xshift=1pt, text=black!60] at (136.00,-31.7) {1.72\,s};
\fill[cKhorBar] (0,-35.9) rectangle (93.63,-42.3); \fill[cKhorBar!35] (93.63,-35.9) rectangle (124.15,-42.3); \node[anchor=west, fill=white, inner xsep=1.5pt, inner ysep=0.2pt, xshift=1pt, text=cKhorText] at (124.15,-39.1) {91\%};
\fill[cGram] (0,-43.3) rectangle (84.28,-49.7); \fill[cGram!35] (84.28,-43.3) rectangle (114.82,-49.7); \node[anchor=west, fill=white, inner xsep=1.5pt, inner ysep=0.2pt, xshift=1pt, text=cGram] at (114.82,-46.5) {84\%};
\node[anchor=east, align=right, inner sep=0pt] at (-5,-68.1) {Ridge, linear\\[-1pt]\textcolor{black!60}{16k\,$\times$\,16k}};
\fill[cBar] (0,-57) rectangle (97.32,-63.4); \fill[cBar!35] (97.32,-57) rectangle (136.00,-63.4); \node[anchor=west, fill=white, inner xsep=1.5pt, inner ysep=0.2pt, xshift=1pt, text=black!60] at (136.00,-60.2) {6.96\,s};
\fill[cKhorBar] (0,-64.4) rectangle (89.38,-70.8); \fill[cKhorBar!35] (89.38,-64.4) rectangle (128.47,-70.8); \node[anchor=west, fill=white, inner xsep=1.5pt, inner ysep=0.2pt, xshift=1pt, text=cKhorText] at (128.47,-67.6) {94\%};
\fill[cGram] (0,-71.8) rectangle (79.25,-78.2); \fill[cGram!35] (79.25,-71.8) rectangle (118.30,-78.2); \node[anchor=west, fill=white, inner xsep=1.5pt, inner ysep=0.2pt, xshift=1pt, text=cGram] at (118.30,-75) {87\%};
\node[anchor=east, align=right, inner sep=0pt] at (-5,-96.6) {Ridge, Gaussian\\[-1pt]\textcolor{black!60}{8k\,$\times$\,8k}};
\fill[cBar] (0,-85.5) rectangle (89.12,-91.9); \fill[cBar!35] (89.12,-85.5) rectangle (136.00,-91.9); \node[anchor=west, fill=white, inner xsep=1.5pt, inner ysep=0.2pt, xshift=1pt, text=black!60] at (136.00,-88.7) {1.01\,s};
\fill[cKhorBar] (0,-92.9) rectangle (81.95,-99.3); \fill[cKhorBar!35] (81.95,-92.9) rectangle (129.21,-99.3); \node[anchor=west, fill=white, inner xsep=1.5pt, inner ysep=0.2pt, xshift=1pt, text=cKhorText] at (129.21,-96.1) {95\%};
\fill[cGram] (0,-100.3) rectangle (77.73,-106.7); \fill[cGram!35] (77.73,-100.3) rectangle (125.07,-106.7); \node[anchor=west, fill=white, inner xsep=1.5pt, inner ysep=0.2pt, xshift=1pt, text=cGram] at (125.07,-103.5) {92\%};
\node[anchor=east, align=right, inner sep=0pt] at (-5,-125.1) {Shampoo\\[-1pt]\textcolor{black!60}{8k\,$\times$\,8k}};
\fill[cBar] (0,-114) rectangle (47.58,-120.4); \fill[cBar!35] (47.58,-114) rectangle (136.00,-120.4); \node[anchor=west, fill=white, inner xsep=1.5pt, inner ysep=0.2pt, xshift=1pt, text=black!60] at (136.00,-117.2) {19.0\,s};
\fill[cKhorBar] (0,-121.4) rectangle (43.86,-127.8); \fill[cKhorBar!35] (43.86,-121.4) rectangle (132.68,-127.8); \node[anchor=west, fill=white, inner xsep=1.5pt, inner ysep=0.2pt, xshift=1pt, text=cKhorText] at (132.68,-124.6) {98\%};
\fill[cGram] (0,-128.8) rectangle (41.47,-135.2); \fill[cGram!35] (41.47,-128.8) rectangle (129.50,-135.2); \node[anchor=west, fill=white, inner xsep=1.5pt, inner ysep=0.2pt, xshift=1pt, text=cGram] at (129.50,-132) {95\%};
\node[anchor=east, align=right, inner sep=0pt] at (-5,-153.6) {PCA\\[-1pt]\textcolor{black!60}{32k\,$\times$\,8k}};
\fill[cBar] (0,-142.5) rectangle (23.93,-148.9); \fill[cBar!35] (23.93,-142.5) rectangle (136.00,-148.9); \node[anchor=west, fill=white, inner xsep=1.5pt, inner ysep=0.2pt, xshift=1pt, text=black!60] at (136.00,-145.7) {15.0\,s};
\fill[cKhorBar] (0,-149.9) rectangle (21.04,-156.3); \fill[cKhorBar!35] (21.04,-149.9) rectangle (133.91,-156.3); \node[anchor=west, fill=white, inner xsep=1.5pt, inner ysep=0.2pt, xshift=1pt, text=cKhorText] at (133.91,-153.1) {98\%};
\fill[cGram] (0,-157.3) rectangle (18.70,-163.7); \fill[cGram!35] (18.70,-157.3) rectangle (131.04,-163.7); \node[anchor=west, fill=white, inner xsep=1.5pt, inner ysep=0.2pt, xshift=1pt, text=cGram] at (131.04,-160.5) {96\%};
\draw[black!60, line width=0.4pt] (0,2) -- (0,-166);
\end{tikzpicture}
  \caption{
  Time of pipelines that contain a Gram matrix, relative to the pipeline with \syrk\ (CPU, FP32, $8$ threads). Only the routine for the Gram matrix differs between the three bars. Dark: time spent in the Gram matrix; light: everything else. The labels give the time with \syrk\ in seconds and the other times in percent of it; each pipeline is labeled with the shape of $A$.
  Only the dark part shrinks, so the saving grows with its share.
  }
  \label{fig:pipelines}
\end{figure}

A Gram matrix is rarely the end result. We therefore timed
computations in which it is one stage, replacing only the routine that
computes it (\cref{fig:pipelines}): least squares by the normal equations, an update of a Kronecker factor of K-FAC
\citep{martens2015kfac} with a damped solve, kernel ridge regression with a linear and with a Gaussian kernel,
the statistics $GG^\T$ of Shampoo \citep{gupta2018shampoo} with their
eigendecomposition, and principal component analysis (PCA) through the covariance matrix. Each time is the median of five repetitions (Appendix~\ref{app:more}).

Where the Gram matrix dominates, the whole pipeline takes $8$--$20\%$ less
time with Gram-18 than with \syrk, and $3$--$10\%$ less than with
the scheme of \citet{khoruzhii2025faster}. Where an eigendecomposition
dominates, it takes $4$--$5\%$ less at the sizes of \cref{fig:pipelines}. In FP32 every error that we recorded with Gram-18
is at most $3$ times the error with \syrk, except in one synthetic least-squares problem, where it is $7$ times
(Appendix~\ref{app:more}).

\section{Lower bounds on the number of general products}
\label{sec:lower}

Can a scheme on $4 \times 4$ blocks use fewer general products than Gram-18? Let $\gmin(b)$ be the least number of general products in a real scheme of
block size $b$, with no restriction on the number of Gram products.

\begin{theorem}
\label{thm:seventeen}
Every real scheme of block size $4$ uses at least $17$ general products:
$\gmin(4) \ge 17$.
\end{theorem}

\begin{theorem}
\label{thm:clifford}
For every $b \ge 2$, $\gmin(b) \ge b(b-1)$.
\end{theorem}

Gram-18 is therefore within one general product of the optimum for block size $4$, however many Gram products a scheme may use.
\Cref{tab:lower} lists the bounds for small $b$; those that do not follow from the two theorems are proved in
Appendix~\ref{app:lower}. The trivial scheme uses $b^2(b-1)/2$ general products, so the bounds are far from tight for large $b$.

\begin{table}[t]
  \caption{Lower bounds on the number $\gmin(b)$ of general products in a
  real scheme of block size $b$. The classical scheme attains the bound for $b = 2$, and Gram-18 has $18$ general
  products for $b = 4$.}
  \label{tab:lower}
  \centering
  \small
  \begin{tabular}{@{}lccccccccc@{}}
    \toprule
    $b$ & 2 & 3 & 4 & 5 & 6 & 7 & 8 & 9 & 10 \\
    \midrule
    $\gmin(b) \ge$ & 2 & 8 & 17 & 23 & 33 & 42 & 57 & 72 & 90 \\
    \bottomrule
  \end{tabular}
\end{table}

\paragraph{Idea of the proofs.}
The complete proofs are in Appendix~\ref{app:lower-proofs}. For $u, v \in \R^{b^2}$ write $u \wedge v = uv^\T - vu^\T$, a real
skew-symmetric matrix of rank $2$ or $0$, and let $K_{ij} = E_{ij} - E_{ji}$,
$i < j$, be the standard basis of the space $\so(b)$ of real skew-symmetric
$b \times b$ matrices. Subtracting from \eqref{eq:matrixform} its transpose removes the Gram products, for which $u_t \wedge v_t = 0$, and
leaves an identity between the general products alone,
\begin{equation}
  \sum_{i<j} K_{ij} \otimes \bigl( K_{ij} \otimes I_b \bigr)
  = \sum_{t=1}^{g} C_t \otimes (u_t \wedge v_t) ,
  \label{eq:skew-identity}
\end{equation}
where $C_t \in \so(b)$ records how the general product $t$ enters the off-diagonal blocks of the result. The matrices
$u_t \wedge v_t$ must therefore span a space that contains $\so(b) \otimes I_b$, and this condition is also sufficient for a scheme
with $g$ general products. Each $K_{ij} \otimes I_b$ has rank $2b$ and each $u_t \wedge v_t$ has rank two, and we compare the two sides
through signs of eigenvalues. Let $Z$ be a
real-linear map from $\so(b)$ to the skew-Hermitian $m \times m$ matrices, and apply it to the first factor
of \eqref{eq:skew-identity}. The left-hand side becomes $G_Z \otimes I_b$ with the Hermitian matrix $G_Z = \sum_{i<j} Z(K_{ij}) \otimes K_{ij}$.
On the right, the term $t$ becomes a Hermitian matrix with exactly $\rank Z(C_t)$ positive and as many negative eigenvalues.
The numbers of positive and of negative eigenvalues are subadditive on sums of Hermitian matrices, so
\begin{equation}
  \sum_{t=1}^{g} \rank Z(C_t) \;\ge\; b \cdot n(G_Z) ,
  \label{eq:signature}
\end{equation}
where $n(G_Z)$ is the larger of the two numbers for $G_Z$.

For $b = 4$ and $Z$ the identity, $n(G_Z) = 9$, so $\sum_t \rank C_t \ge 36$. A real skew $4 \times 4$ matrix has rank $0$, $2$ or
$4$. If every $C_t$ has rank at most $2$, then $g \ge 18$. If some $C_t$ has rank $4$, a change of basis brings it to
$K_{12} + K_{34}$, and the projection $\pi$ of $\so(4)$ onto one of its two simple ideals maps it to zero. For this map
$\rank \pi(C) \le 2$ and $n(G_\pi) = 8$, so the other $g - 1$ terms satisfy $2(g-1) \ge 32$, and $g \ge 17$. A scheme with $17$ general
products must therefore contain a product whose matrix $C_t$ has rank $4$. In all $(18,14)$ schemes that we found every
$C_t$ has rank $2$, so they are optimal within their class. \Cref{thm:clifford} follows from \eqref{eq:signature} with a map $Z$ built
from Clifford matrices.

\paragraph{Scope of the bounds.}
\label{sec:lower-scope}
The bounds rest on signs of eigenvalues and do not hold over $\C$, where fewer
general products can suffice. They concern exact schemes: numerically, $17$ terms can be approached for $b = 4$ with
coefficients that grow without limit. We found no exact solution in about
$1900$ runs of a search that finds $18$-term solutions in $12$--$25\%$ of its
runs, which suggests, but does not prove, that $\gmin(4) = 18$. The theorems bound
$g$ for every $q$, but not $q$ for a given $g$, and so they give no
lower bound on $\gamma$. If triangular products (\cref{sec:model}) are admitted as a third kind of
recursive call, the bound of $17$ for $b = 4$ holds for the number of general products \emph{plus} the number of
triangular products that enter off-diagonal blocks.
Appendix~\ref{app:lower-scope} gives the details.

\section{Discussion}
\label{sec:discussion}

\paragraph{When to use Gram-18.}
The accurate variant should be the default: on the CPU it costs at most $2.7\%$ more time than the compact one for
$n \ge 8\mathrm{k}$ and loses up to about one bit less. Its loss of at most three bits is immaterial where $C$ is used far
above the accuracy of the format, and matters for an undamped factorization of an ill-conditioned $C$
(\cref{sec:stability}). On the GPU the full workspace is the faster choice. The small one keeps most of the gain in
FP64 and FP32, but not in the 16-bit formats.

\paragraph{Limitations.}
The GPU measurements are on one device and cover the product alone; we did not time a pipeline or an optimizer on the GPU. The scheme does not pay off for small matrices: below $n = 2\mathrm{k}$ to $8\mathrm{k}$ on the CPU and $n = 5\mathrm{k}$ to $6\mathrm{k}$ on the GPU,
depending on the format and the number of threads, it is slower than the library. It also needs workspace. On the GPU, this is $0.8$\,GB for a matrix of $8\mathrm{k} \times 8\mathrm{k}$ in BF16 and $6.6$\,GB for $16\mathrm{k} \times 16\mathrm{k}$ in FP32, the result included, or a third of this with the small workspace.
On the CPU, it is $1.4$\,GB for $8\mathrm{k} \times 8\mathrm{k}$ in FP32 with one level and $2.7$\,GB with two.

\paragraph{Open problems.}
For general $b$ the lower
and upper bounds on $\gmin(b)$ differ by a factor
of order $b$, and $\gmin(4)$ is $17$ or $18$. We have no lower bound on $\gamma$ itself, and it is open whether schemes that combine general, triangular
and Gram products can beat $18/35$.

\section*{AI Disclosure Statement}

Claude Fable 5.2 (Anthropic) was used to write and run the numerical search, develop the lower-bound arguments of \cref{sec:lower} and Appendix~\ref{app:lower}, implement the kernel and the experiments, survey the literature, and draft the manuscript. The authors formulated the problem, directed the research, and selected the results presented here.

Every scheme reported here is verified in exact rational arithmetic by a short program in the supplementary material that does not depend on the search code. The matrices used in the proofs of \cref{thm:seventeen,thm:clifford} were recomputed exactly by separate programs, and the proofs were audited in separate AI sessions. The authors reviewed all statements, proofs and measurements and take full responsibility for the content of the paper.

\section*{Impact Statement}

This paper presents work whose goal is to advance the field of Machine
Learning. There are many potential societal consequences of our work, none
which we feel must be specifically highlighted here.

\bibliography{refs}
\bibliographystyle{icml2027}

\newpage
\appendix
\onecolumn
\makeatletter 
\setlength{\@fptop}{0pt}
\setlength{\@fpsep}{24pt}
\setlength{\@fpbot}{0pt plus 1fil}
\makeatother
\section{The two variants of Gram-18}
\label{app:scheme}

This appendix lists both variants of Gram-18 (\cref{sec:variants}). The
input is a $4 \times 4$ block matrix $A = (A_{ik})$. General products are
$P_t = L M^\T$ for $t = 1, \dots, 18$, Gram products are $S_t = X X^\T$ for
$t = 1, \dots, 14$, and the outputs are the blocks $C_{ij}$ with $i \le j$;
the remaining blocks are $C_{ji} = C_{ij}^\T$. The listings are generated
from the files that the verification script checks in exact arithmetic.

\paragraph{Number of multiplications.}
\begin{corollary}
\label{cor:count}
Let $n = 4^k$ and let general products be computed by Strassen's algorithm.
Applying the scheme of \cref{thm:scheme} recursively computes $AA^\T$ for
$A \in \R^{n \times n}$ with
\[
  S(n) = \tfrac{18}{35}\, 49^{k} + \tfrac{17}{35}\, 14^{k}
\]
scalar multiplications. In particular $S(n)/M(n) \to 18/35$.
\end{corollary}

\begin{proof}
$S(4^k) = 14\,S(4^{k-1}) + 18 \cdot 49^{k-1}$ and $S(1) = 1$.
\end{proof}

The ratio $S(n)/M(n)$ approaches its limit from above:
for the $(18,14)$ scheme it is $0.554$ at $n = 16$ and $0.526$ at $n = 64$.

\paragraph{Dependence on the multiplication algorithm.}
With a general algorithm of exponent $\omega$, the $(18,14)$ scheme has
ratio $18/(4^{\omega} - 14)$, which is below $1$ only for $\omega > 5/2$. For the
exponents of the asymptotically fastest known algorithms, no $4 \times 4$
scheme of this kind is better than calling the general algorithm once. The
schemes are relevant for Strassen-type algorithms ($\omega \approx
2.807$), which are the fast algorithms used in practice, and for the
conventional algorithm ($\omega = 3$), where the ratio is $18/50$ against $1/2$
for \syrk. On the whole range $\omega > 5/2$ the $(18,14)$ scheme has a smaller
ratio than the $(24,10)$ and $(26,8)$ schemes.

\paragraph{The family of schemes.}
For $h_1 \in \GL(4,\R)$ and $h_2 \in \Og(4)$, replacing $A$ by
$(h_1 \otimes I)\,A\,(h_2 \otimes I)$ replaces $AA^\T$ by
$(h_1 \otimes I)\,AA^\T (h_1^\T \otimes I)$, where each $I$ is an identity matrix of the size of a block. Substituting into a scheme and
solving for the original output blocks gives another scheme with the same
$(g,q)$. Numerical evidence indicates that the set of $(18,14)$ schemes is
larger than a single orbit: we verified exact schemes at several rational
points of a four-parameter family that is not generated by these symmetries. We do not use this fact.

\subsection{Compact variant}

\paragraph{General products.}

{\small\raggedright
\par\noindent\hangindent=2.6em\hangafter=1\makebox[2.6em][l]{$P_{1}$}$L = A_{11} - A_{12} - A_{21} + A_{22}$;\quad $M = -A_{21} + A_{24} + A_{41} - A_{44}$.
\par\noindent\hangindent=2.6em\hangafter=1\makebox[2.6em][l]{$P_{2}$}$L = A_{12} + A_{13} + \tfrac{1}{2}A_{21} - \tfrac{1}{2}A_{22} - \tfrac{1}{2}A_{23} + \tfrac{1}{2}A_{24}$;\quad $M = -\tfrac{1}{2}A_{21} - \tfrac{1}{2}A_{22} - \tfrac{1}{2}A_{23} - \tfrac{1}{2}A_{24} + A_{41} + A_{44}$.
\par\noindent\hangindent=2.6em\hangafter=1\makebox[2.6em][l]{$P_{3}$}$L = A_{41} + A_{44}$;\quad $M = A_{13} + A_{14}$.
\par\noindent\hangindent=2.6em\hangafter=1\makebox[2.6em][l]{$P_{4}$}$L = A_{11} - A_{24} + A_{31} + A_{44}$;\quad $M = A_{11} - A_{21} - A_{34} - A_{44}$.
\par\noindent\hangindent=2.6em\hangafter=1\makebox[2.6em][l]{$P_{5}$}$L = A_{12} + A_{13} - A_{22} - A_{23}$;\quad $M = -A_{23} - A_{24} + A_{43} + A_{44}$.
\par\noindent\hangindent=2.6em\hangafter=1\makebox[2.6em][l]{$P_{6}$}$L = A_{41}$;\quad $M = A_{11} + A_{12} - A_{13} - A_{14}$.
\par\noindent\hangindent=2.6em\hangafter=1\makebox[2.6em][l]{$P_{7}$}$L = A_{41} - A_{42}$;\quad $M = A_{12} - A_{13}$.
\par\noindent\hangindent=2.6em\hangafter=1\makebox[2.6em][l]{$P_{8}$}$L = -A_{24} + A_{44}$;\quad $M = A_{11} - A_{12} - A_{13} + A_{14} - A_{21} + A_{22} + A_{23} - A_{24}$.
\par\noindent\hangindent=2.6em\hangafter=1\makebox[2.6em][l]{$P_{9}$}$L = A_{41} - A_{42} - A_{43} + A_{44}$;\quad $M = A_{13}$.
\par\noindent\hangindent=2.6em\hangafter=1\makebox[2.6em][l]{$P_{10}$}$L = A_{34} + A_{41} + A_{44}$;\quad $M = A_{11} - A_{14} + A_{31}$.
\par\noindent\hangindent=2.6em\hangafter=1\makebox[2.6em][l]{$P_{11}$}$L = -\tfrac{1}{2}A_{21} - \tfrac{1}{2}A_{22} + \tfrac{1}{2}A_{23} + \tfrac{1}{2}A_{24} + A_{41} - A_{44}$;\quad $M = A_{12} - A_{13} + \tfrac{1}{2}A_{21} - \tfrac{1}{2}A_{22} + \tfrac{1}{2}A_{23} - \tfrac{1}{2}A_{24}$.
\par\noindent\hangindent=2.6em\hangafter=1\makebox[2.6em][l]{$P_{12}$}$L = A_{12} - A_{13} + A_{32} - A_{33}$;\quad $M = A_{33} + A_{43}$.
\par\noindent\hangindent=2.6em\hangafter=1\makebox[2.6em][l]{$P_{13}$}$L = A_{31} + A_{34} + A_{41} + A_{44}$;\quad $M = A_{11} + A_{31}$.
\par\noindent\hangindent=2.6em\hangafter=1\makebox[2.6em][l]{$P_{14}$}$L = A_{12} - A_{13} + A_{32}$;\quad $M = A_{33} + A_{42} + A_{43}$.
\par\noindent\hangindent=2.6em\hangafter=1\makebox[2.6em][l]{$P_{15}$}$L = A_{11} - A_{14} + A_{31} - A_{34}$;\quad $M = A_{34} + A_{44}$.
\par\noindent\hangindent=2.6em\hangafter=1\makebox[2.6em][l]{$P_{16}$}$L = A_{12} - A_{23} + A_{32} + A_{43}$;\quad $M = A_{12} - A_{22} - A_{33} - A_{43}$.
\par\noindent\hangindent=2.6em\hangafter=1\makebox[2.6em][l]{$P_{17}$}$L = A_{12} + A_{32}$;\quad $M = A_{32} + A_{33} + A_{42} + A_{43}$.
\par\noindent\hangindent=2.6em\hangafter=1\makebox[2.6em][l]{$P_{18}$}$L = A_{12} - A_{22}$;\quad $M = -A_{21} - A_{22} + A_{23} + A_{24} + A_{41} + A_{42} - A_{43} - A_{44}$.

\par}

\paragraph{Gram products.}

{\small\raggedright
\par\noindent\hangindent=2.6em\hangafter=1\makebox[2.6em][l]{$S_{1}$}$X = A_{13} - A_{23} + A_{33} + A_{43}$.
\par\noindent\hangindent=2.6em\hangafter=1\makebox[2.6em][l]{$S_{2}$}$X = -A_{21} + A_{22} - A_{23} + A_{24}$.
\par\noindent\hangindent=2.6em\hangafter=1\makebox[2.6em][l]{$S_{3}$}$X = A_{12} - A_{22} + A_{32} + A_{42}$.
\par\noindent\hangindent=2.6em\hangafter=1\makebox[2.6em][l]{$S_{4}$}$X = A_{31}$.
\par\noindent\hangindent=2.6em\hangafter=1\makebox[2.6em][l]{$S_{5}$}$X = A_{13} - \tfrac{1}{2}A_{21} - \tfrac{1}{2}A_{22} - \tfrac{1}{2}A_{23} + \tfrac{1}{2}A_{24} - A_{44}$.
\par\noindent\hangindent=2.6em\hangafter=1\makebox[2.6em][l]{$S_{6}$}$X = -A_{21} - A_{22} - A_{23} - A_{24}$.
\par\noindent\hangindent=2.6em\hangafter=1\makebox[2.6em][l]{$S_{7}$}$X = A_{12} - \tfrac{1}{2}A_{21} - \tfrac{1}{2}A_{22} - \tfrac{1}{2}A_{23} + \tfrac{1}{2}A_{24} + A_{41}$.
\par\noindent\hangindent=2.6em\hangafter=1\makebox[2.6em][l]{$S_{8}$}$X = A_{33}$.
\par\noindent\hangindent=2.6em\hangafter=1\makebox[2.6em][l]{$S_{9}$}$X = A_{11} - A_{21} + A_{31} + A_{41}$.
\par\noindent\hangindent=2.6em\hangafter=1\makebox[2.6em][l]{$S_{10}$}$X = A_{14} - A_{24} + A_{34} + A_{44}$.
\par\noindent\hangindent=2.6em\hangafter=1\makebox[2.6em][l]{$S_{11}$}$X = A_{34}$.
\par\noindent\hangindent=2.6em\hangafter=1\makebox[2.6em][l]{$S_{12}$}$X = -A_{21} - A_{22} + A_{23} + A_{24}$.
\par\noindent\hangindent=2.6em\hangafter=1\makebox[2.6em][l]{$S_{13}$}$X = A_{32}$.
\par\noindent\hangindent=2.6em\hangafter=1\makebox[2.6em][l]{$S_{14}$}$X = -A_{21} + A_{22} + A_{23} - A_{24}$.

\par}

\paragraph{Outputs.}

{\small\raggedright
\par\noindent\hangindent=2.6em\hangafter=1\makebox[2.6em][l]{$C_{11}$}$= -P_{2} - P_{2}^{\T} + P_{3} + P_{3}^{\T} + P_{4} + P_{4}^{\T} - P_{8} - P_{8}^{\T} + P_{10} + P_{10}^{\T} + S_{4} + S_{5} - \tfrac{1}{4}S_{6} + S_{7} - S_{9} + S_{10} - S_{11} + \tfrac{1}{4}S_{14}$.
\par\noindent\hangindent=2.6em\hangafter=1\makebox[2.6em][l]{$C_{12}$}$= -P_{1} - P_{2} + P_{3}^{\T} + P_{6}^{\T} - P_{8}^{\T} - P_{11}^{\T} + \tfrac{1}{4}S_{2} + \tfrac{1}{4}S_{14}$.
\par\noindent\hangindent=2.6em\hangafter=1\makebox[2.6em][l]{$C_{13}$}$= -P_{3}^{\T} + P_{9}^{\T} - P_{10}^{\T} + P_{13}^{\T} - P_{14} + P_{17} - S_{4} - S_{13}$.
\par\noindent\hangindent=2.6em\hangafter=1\makebox[2.6em][l]{$C_{14}$}$= P_{3}^{\T} + P_{6}^{\T} - P_{7}^{\T} - P_{9}^{\T}$.
\par\noindent\hangindent=2.6em\hangafter=1\makebox[2.6em][l]{$C_{22}$}$= \tfrac{1}{4}S_{2} + \tfrac{1}{4}S_{6} + \tfrac{1}{4}S_{12} + \tfrac{1}{4}S_{14}$.
\par\noindent\hangindent=2.6em\hangafter=1\makebox[2.6em][l]{$C_{23}$}$= P_{1}^{\T} - P_{2} + P_{4} + P_{5} - P_{6} + P_{9}^{\T} + P_{10} + P_{11} - P_{12}^{\T} + P_{13}^{\T} - P_{14} - P_{15}^{\T} - P_{16}^{\T} + P_{17} - S_{1} - \tfrac{1}{4}S_{2} + S_{5} - \tfrac{1}{4}S_{6} + S_{7} - S_{9} - S_{11} - S_{13}$.
\par\noindent\hangindent=2.6em\hangafter=1\makebox[2.6em][l]{$C_{24}$}$= P_{2} - P_{5} - P_{7}^{\T} - P_{9}^{\T} + P_{11}^{\T} - P_{18} + \tfrac{1}{4}S_{6} + \tfrac{1}{4}S_{12}$.
\par\noindent\hangindent=2.6em\hangafter=1\makebox[2.6em][l]{$C_{33}$}$= S_{4} + S_{8} + S_{11} + S_{13}$.
\par\noindent\hangindent=2.6em\hangafter=1\makebox[2.6em][l]{$C_{34}$}$= -P_{6}^{\T} + P_{7}^{\T} + P_{10}^{\T} - P_{12} + P_{14} - P_{15} - S_{8} - S_{11}$.
\par\noindent\hangindent=2.6em\hangafter=1\makebox[2.6em][l]{$C_{44}$}$= -P_{7} - P_{7}^{\T} + P_{11} + P_{11}^{\T} - P_{14} - P_{14}^{\T} - P_{16} - P_{16}^{\T} - P_{18} - P_{18}^{\T} - S_{1} - \tfrac{1}{4}S_{2} + S_{3} + S_{5} + S_{7} + S_{8} + \tfrac{1}{4}S_{12} - S_{13}$.

\par}

\subsection{Accurate variant}

\paragraph{General products.}

{\small\raggedright
\par\noindent\hangindent=2.6em\hangafter=1\makebox[2.6em][l]{$P_{1}$}$L = A_{31} - A_{32} + \tfrac{1}{2}A_{41} - \tfrac{1}{2}A_{42}$;\quad $M = A_{21} + A_{24} + \tfrac{1}{2}A_{41} + \tfrac{1}{2}A_{44}$.
\par\noindent\hangindent=2.6em\hangafter=1\makebox[2.6em][l]{$P_{2}$}$L = A_{32} + A_{33} - \tfrac{1}{2}A_{41} - \tfrac{1}{2}A_{44}$;\quad $M = A_{21} + A_{24} + \tfrac{1}{2}A_{42} + \tfrac{1}{2}A_{43}$.
\par\noindent\hangindent=2.6em\hangafter=1\makebox[2.6em][l]{$P_{3}$}$L = A_{21} - A_{24} - \tfrac{1}{2}A_{41} + \tfrac{1}{2}A_{44}$;\quad $M = A_{33} + A_{34} - \tfrac{1}{2}A_{43} - \tfrac{1}{2}A_{44}$.
\par\noindent\hangindent=2.6em\hangafter=1\makebox[2.6em][l]{$P_{4}$}$L = A_{11} - \tfrac{1}{2}A_{21} - A_{24} + \tfrac{1}{2}A_{31} - \tfrac{1}{4}A_{41} - \tfrac{1}{2}A_{44}$;\quad $M = A_{14} + \tfrac{1}{2}A_{24} + A_{31} - \tfrac{1}{2}A_{34} + \tfrac{1}{2}A_{41} - \tfrac{1}{4}A_{44}$.
\par\noindent\hangindent=2.6em\hangafter=1\makebox[2.6em][l]{$P_{5}$}$L = A_{32} - A_{33} + \tfrac{1}{2}A_{42} - \tfrac{1}{2}A_{43}$;\quad $M = A_{23} + A_{24} + \tfrac{1}{2}A_{43} + \tfrac{1}{2}A_{44}$.
\par\noindent\hangindent=2.6em\hangafter=1\makebox[2.6em][l]{$P_{6}$}$L = A_{21} - \tfrac{1}{2}A_{41}$;\quad $M = A_{31} + A_{32} + A_{33} + A_{34} - \tfrac{1}{2}A_{41} - \tfrac{1}{2}A_{42} - \tfrac{1}{2}A_{43} - \tfrac{1}{2}A_{44}$.
\par\noindent\hangindent=2.6em\hangafter=1\makebox[2.6em][l]{$P_{7}$}$L = A_{21} - A_{22} - \tfrac{1}{2}A_{41} + \tfrac{1}{2}A_{42}$;\quad $M = A_{32} + A_{33} - \tfrac{1}{2}A_{42} - \tfrac{1}{2}A_{43}$.
\par\noindent\hangindent=2.6em\hangafter=1\makebox[2.6em][l]{$P_{8}$}$L = A_{24} + \tfrac{1}{2}A_{44}$;\quad $M = A_{31} - A_{32} + A_{33} - A_{34} + \tfrac{1}{2}A_{41} - \tfrac{1}{2}A_{42} + \tfrac{1}{2}A_{43} - \tfrac{1}{2}A_{44}$.
\par\noindent\hangindent=2.6em\hangafter=1\makebox[2.6em][l]{$P_{9}$}$L = A_{21} - A_{22} + A_{23} - A_{24} - \tfrac{1}{2}A_{41} + \tfrac{1}{2}A_{42} - \tfrac{1}{2}A_{43} + \tfrac{1}{2}A_{44}$;\quad $M = A_{33} - \tfrac{1}{2}A_{43}$.
\par\noindent\hangindent=2.6em\hangafter=1\makebox[2.6em][l]{$P_{10}$}$L = A_{14} - A_{21} + \tfrac{1}{2}A_{24} - \tfrac{1}{2}A_{34} + \tfrac{1}{2}A_{41} - \tfrac{1}{4}A_{44}$;\quad $M = A_{11} - \tfrac{1}{2}A_{21} + \tfrac{1}{2}A_{31} + A_{34} - \tfrac{1}{4}A_{41} - \tfrac{1}{2}A_{44}$.
\par\noindent\hangindent=2.6em\hangafter=1\makebox[2.6em][l]{$P_{11}$}$L = A_{21} - A_{24} + \tfrac{1}{2}A_{42} - \tfrac{1}{2}A_{43}$;\quad $M = A_{32} - A_{33} - \tfrac{1}{2}A_{41} + \tfrac{1}{2}A_{44}$.
\par\noindent\hangindent=2.6em\hangafter=1\makebox[2.6em][l]{$P_{12}$}$L = A_{12} + A_{13} - \tfrac{1}{2}A_{22} - \tfrac{1}{2}A_{23} + \tfrac{1}{2}A_{32} + \tfrac{1}{2}A_{33} - \tfrac{1}{4}A_{42} - \tfrac{1}{4}A_{43}$;\quad $M = A_{13} + \tfrac{1}{2}A_{23} - \tfrac{1}{2}A_{33} - \tfrac{1}{4}A_{43}$.
\par\noindent\hangindent=2.6em\hangafter=1\makebox[2.6em][l]{$P_{13}$}$L = A_{11} - A_{14} + \tfrac{1}{2}A_{21} - \tfrac{1}{2}A_{24} - \tfrac{1}{2}A_{31} + \tfrac{1}{2}A_{34} - \tfrac{1}{4}A_{41} + \tfrac{1}{4}A_{44}$;\quad $M = A_{11} - \tfrac{1}{2}A_{21} + \tfrac{1}{2}A_{31} - \tfrac{1}{4}A_{41}$.
\par\noindent\hangindent=2.6em\hangafter=1\makebox[2.6em][l]{$P_{14}$}$L = A_{12} - \tfrac{1}{2}A_{22} + \tfrac{1}{2}A_{32} + A_{33} - \tfrac{1}{4}A_{42} - \tfrac{1}{2}A_{43}$;\quad $M = A_{13} - A_{22} + \tfrac{1}{2}A_{23} - \tfrac{1}{2}A_{33} + \tfrac{1}{2}A_{42} - \tfrac{1}{4}A_{43}$.
\par\noindent\hangindent=2.6em\hangafter=1\makebox[2.6em][l]{$P_{15}$}$L = A_{11} + A_{14} - \tfrac{1}{2}A_{21} - \tfrac{1}{2}A_{24} + \tfrac{1}{2}A_{31} + \tfrac{1}{2}A_{34} - \tfrac{1}{4}A_{41} - \tfrac{1}{4}A_{44}$;\quad $M = A_{14} + \tfrac{1}{2}A_{24} - \tfrac{1}{2}A_{34} - \tfrac{1}{4}A_{44}$.
\par\noindent\hangindent=2.6em\hangafter=1\makebox[2.6em][l]{$P_{16}$}$L = A_{12} - \tfrac{1}{2}A_{22} - A_{23} + \tfrac{1}{2}A_{32} - \tfrac{1}{4}A_{42} - \tfrac{1}{2}A_{43}$;\quad $M = A_{13} + \tfrac{1}{2}A_{23} + A_{32} - \tfrac{1}{2}A_{33} + \tfrac{1}{2}A_{42} - \tfrac{1}{4}A_{43}$.
\par\noindent\hangindent=2.6em\hangafter=1\makebox[2.6em][l]{$P_{17}$}$L = A_{12} - \tfrac{1}{2}A_{22} + \tfrac{1}{2}A_{32} - \tfrac{1}{4}A_{42}$;\quad $M = A_{12} - A_{13} + \tfrac{1}{2}A_{22} - \tfrac{1}{2}A_{23} - \tfrac{1}{2}A_{32} + \tfrac{1}{2}A_{33} - \tfrac{1}{4}A_{42} + \tfrac{1}{4}A_{43}$.
\par\noindent\hangindent=2.6em\hangafter=1\makebox[2.6em][l]{$P_{18}$}$L = A_{32} + \tfrac{1}{2}A_{42}$;\quad $M = A_{21} + A_{22} + A_{23} + A_{24} + \tfrac{1}{2}A_{41} + \tfrac{1}{2}A_{42} + \tfrac{1}{2}A_{43} + \tfrac{1}{2}A_{44}$.

\par}

\paragraph{Gram products.}

{\small\raggedright
\par\noindent\hangindent=2.6em\hangafter=1\makebox[2.6em][l]{$S_{1}$}$X = A_{13} + \tfrac{1}{2}A_{23} + \tfrac{1}{2}A_{33} + \tfrac{1}{4}A_{43}$.
\par\noindent\hangindent=2.6em\hangafter=1\makebox[2.6em][l]{$S_{2}$}$X = A_{41} - A_{42} - A_{43} + A_{44}$.
\par\noindent\hangindent=2.6em\hangafter=1\makebox[2.6em][l]{$S_{3}$}$X = A_{12} + \tfrac{1}{2}A_{22} + \tfrac{1}{2}A_{32} + \tfrac{1}{4}A_{42}$.
\par\noindent\hangindent=2.6em\hangafter=1\makebox[2.6em][l]{$S_{4}$}$X = A_{11} - \tfrac{1}{2}A_{21} - \tfrac{1}{2}A_{31} + \tfrac{1}{4}A_{41}$.
\par\noindent\hangindent=2.6em\hangafter=1\makebox[2.6em][l]{$S_{5}$}$X = -A_{24} + A_{33} - \tfrac{1}{2}A_{41} - \tfrac{1}{2}A_{42}$.
\par\noindent\hangindent=2.6em\hangafter=1\makebox[2.6em][l]{$S_{6}$}$X = A_{41} + A_{42} - A_{43} - A_{44}$.
\par\noindent\hangindent=2.6em\hangafter=1\makebox[2.6em][l]{$S_{7}$}$X = A_{21} + A_{32} - \tfrac{1}{2}A_{43} + \tfrac{1}{2}A_{44}$.
\par\noindent\hangindent=2.6em\hangafter=1\makebox[2.6em][l]{$S_{8}$}$X = A_{13} - \tfrac{1}{2}A_{23} - \tfrac{1}{2}A_{33} + \tfrac{1}{4}A_{43}$.
\par\noindent\hangindent=2.6em\hangafter=1\makebox[2.6em][l]{$S_{9}$}$X = A_{11} + \tfrac{1}{2}A_{21} + \tfrac{1}{2}A_{31} + \tfrac{1}{4}A_{41}$.
\par\noindent\hangindent=2.6em\hangafter=1\makebox[2.6em][l]{$S_{10}$}$X = A_{14} + \tfrac{1}{2}A_{24} + \tfrac{1}{2}A_{34} + \tfrac{1}{4}A_{44}$.
\par\noindent\hangindent=2.6em\hangafter=1\makebox[2.6em][l]{$S_{11}$}$X = A_{14} - \tfrac{1}{2}A_{24} - \tfrac{1}{2}A_{34} + \tfrac{1}{4}A_{44}$.
\par\noindent\hangindent=2.6em\hangafter=1\makebox[2.6em][l]{$S_{12}$}$X = A_{41} + A_{42} + A_{43} + A_{44}$.
\par\noindent\hangindent=2.6em\hangafter=1\makebox[2.6em][l]{$S_{13}$}$X = A_{12} - \tfrac{1}{2}A_{22} - \tfrac{1}{2}A_{32} + \tfrac{1}{4}A_{42}$.
\par\noindent\hangindent=2.6em\hangafter=1\makebox[2.6em][l]{$S_{14}$}$X = A_{41} - A_{42} + A_{43} - A_{44}$.

\par}

\paragraph{Outputs.}

{\small\raggedright
\par\noindent\hangindent=2.6em\hangafter=1\makebox[2.6em][l]{$C_{11}$}$= -\tfrac{1}{8}P_{1} - \tfrac{1}{8}P_{1}^{\T} + \tfrac{1}{8}P_{3} + \tfrac{1}{8}P_{3}^{\T} + \tfrac{1}{8}P_{5} + \tfrac{1}{8}P_{5}^{\T} - \tfrac{1}{8}P_{6} - \tfrac{1}{8}P_{6}^{\T} + \tfrac{1}{8}P_{7} + \tfrac{1}{8}P_{7}^{\T} + \tfrac{1}{8}P_{8} + \tfrac{1}{8}P_{8}^{\T} - \tfrac{1}{8}P_{9} - \tfrac{1}{8}P_{9}^{\T} + \tfrac{1}{4}P_{12} + \tfrac{1}{4}P_{12}^{\T} + \tfrac{1}{4}P_{13} + \tfrac{1}{4}P_{13}^{\T} + \tfrac{1}{4}P_{15} + \tfrac{1}{4}P_{15}^{\T} + \tfrac{1}{4}P_{17} + \tfrac{1}{4}P_{17}^{\T} - \tfrac{1}{8}P_{18} - \tfrac{1}{8}P_{18}^{\T} + \tfrac{1}{4}S_{1} + \tfrac{1}{64}S_{2} + \tfrac{1}{4}S_{3} + \tfrac{1}{4}S_{4} + \tfrac{1}{64}S_{6} + \tfrac{1}{4}S_{8} + \tfrac{1}{4}S_{9} + \tfrac{1}{4}S_{10} + \tfrac{1}{4}S_{11} + \tfrac{1}{64}S_{12} + \tfrac{1}{4}S_{13} + \tfrac{1}{64}S_{14}$.
\par\noindent\hangindent=2.6em\hangafter=1\makebox[2.6em][l]{$C_{12}$}$= -\tfrac{1}{4}P_{1} + \tfrac{1}{4}P_{2}^{\T} - \tfrac{1}{4}P_{3}^{\T} - \tfrac{1}{2}P_{4}^{\T} - \tfrac{1}{4}P_{5} + \tfrac{1}{4}P_{5}^{\T} - \tfrac{1}{4}P_{6}^{\T} - \tfrac{1}{4}P_{7} + \tfrac{1}{4}P_{7}^{\T} - \tfrac{1}{4}P_{8}^{\T} + \tfrac{1}{4}P_{9} + \tfrac{1}{4}P_{9}^{\T} - \tfrac{1}{2}P_{10}^{\T} + \tfrac{1}{4}P_{11} + \tfrac{1}{2}P_{12} - \tfrac{1}{2}P_{13} - \tfrac{1}{2}P_{14} + \tfrac{1}{2}P_{15} - \tfrac{1}{2}P_{16}^{\T} - \tfrac{1}{2}P_{17}^{\T} - \tfrac{1}{4}P_{18} - \tfrac{1}{4}P_{18}^{\T} - \tfrac{1}{32}S_{2} + \tfrac{1}{2}S_{3} + \tfrac{1}{32}S_{6} - \tfrac{1}{2}S_{8} + \tfrac{1}{2}S_{9} - \tfrac{1}{2}S_{11} + \tfrac{1}{32}S_{12} - \tfrac{1}{32}S_{14}$.
\par\noindent\hangindent=2.6em\hangafter=1\makebox[2.6em][l]{$C_{13}$}$= -\tfrac{1}{4}P_{1} + \tfrac{1}{4}P_{1}^{\T} - \tfrac{1}{4}P_{2} + \tfrac{1}{4}P_{3} - \tfrac{1}{4}P_{3}^{\T} + \tfrac{1}{2}P_{4} + \tfrac{1}{4}P_{5}^{\T} + \tfrac{1}{4}P_{6} + \tfrac{1}{4}P_{6}^{\T} - \tfrac{1}{4}P_{7} + \tfrac{1}{4}P_{8} + \tfrac{1}{4}P_{8}^{\T} - \tfrac{1}{4}P_{9} + \tfrac{1}{2}P_{10} - \tfrac{1}{4}P_{11}^{\T} - \tfrac{1}{2}P_{12} + \tfrac{1}{2}P_{13} + \tfrac{1}{2}P_{14}^{\T} - \tfrac{1}{2}P_{15} + \tfrac{1}{2}P_{16} + \tfrac{1}{2}P_{17}^{\T} + \tfrac{1}{4}P_{18}^{\T} + \tfrac{1}{2}S_{1} + \tfrac{1}{32}S_{2} - \tfrac{1}{2}S_{4} - \tfrac{1}{32}S_{6} + \tfrac{1}{2}S_{10} - \tfrac{1}{32}S_{12} - \tfrac{1}{2}S_{13} + \tfrac{1}{32}S_{14}$.
\par\noindent\hangindent=2.6em\hangafter=1\makebox[2.6em][l]{$C_{14}$}$= -\tfrac{1}{2}P_{1} - \tfrac{1}{2}P_{2} - \tfrac{1}{2}P_{2}^{\T} + \tfrac{1}{2}P_{3}^{\T} - P_{4}^{\T} + \tfrac{1}{2}P_{5}^{\T} + \tfrac{1}{2}P_{6}^{\T} + \tfrac{1}{2}P_{7} - \tfrac{1}{2}P_{8}^{\T} + \tfrac{1}{2}P_{9} + P_{10}^{\T} + \tfrac{1}{2}P_{11} + \tfrac{1}{2}P_{11}^{\T} - P_{12} - P_{13} - P_{14}^{\T} - P_{15} + P_{16} - P_{17}^{\T} + \tfrac{1}{2}P_{18}^{\T} + S_{1} + \tfrac{3}{16}S_{2} - S_{5} + \tfrac{3}{16}S_{6} - S_{7} + S_{9} + S_{11} - \tfrac{1}{16}S_{12} + S_{13} - \tfrac{1}{16}S_{14}$.
\par\noindent\hangindent=2.6em\hangafter=1\makebox[2.6em][l]{$C_{22}$}$= \tfrac{1}{2}P_{2} + \tfrac{1}{2}P_{2}^{\T} - \tfrac{1}{2}P_{5} - \tfrac{1}{2}P_{5}^{\T} - \tfrac{1}{2}P_{7} - \tfrac{1}{2}P_{7}^{\T} - \tfrac{1}{2}P_{9} - \tfrac{1}{2}P_{9}^{\T} - \tfrac{1}{2}P_{11} - \tfrac{1}{2}P_{11}^{\T} + P_{14} + P_{14}^{\T} - P_{16} - P_{16}^{\T} - \tfrac{1}{2}P_{18} - \tfrac{1}{2}P_{18}^{\T} - S_{1} - \tfrac{3}{16}S_{2} + S_{3} + S_{5} - \tfrac{3}{16}S_{6} + S_{7} + S_{8} + \tfrac{1}{16}S_{12} - S_{13} + \tfrac{1}{16}S_{14}$.
\par\noindent\hangindent=2.6em\hangafter=1\makebox[2.6em][l]{$C_{23}$}$= \tfrac{1}{2}P_{1}^{\T} - \tfrac{1}{2}P_{3} - \tfrac{1}{2}P_{5}^{\T} + \tfrac{1}{2}P_{6} - \tfrac{1}{2}P_{7} - \tfrac{1}{2}P_{8} + \tfrac{1}{2}P_{9} + \tfrac{1}{2}P_{18}^{\T} - \tfrac{1}{16}S_{2} - \tfrac{1}{16}S_{6} - \tfrac{1}{16}S_{12} - \tfrac{1}{16}S_{14}$.
\par\noindent\hangindent=2.6em\hangafter=1\makebox[2.6em][l]{$C_{24}$}$= -P_{2}^{\T} - P_{5}^{\T} + P_{7} - P_{9} - P_{11} + P_{18}^{\T} + \tfrac{1}{8}S_{2} - \tfrac{1}{8}S_{6} - \tfrac{1}{8}S_{12} + \tfrac{1}{8}S_{14}$.
\par\noindent\hangindent=2.6em\hangafter=1\makebox[2.6em][l]{$C_{33}$}$= \tfrac{1}{2}P_{1} + \tfrac{1}{2}P_{1}^{\T} + \tfrac{1}{2}P_{2} + \tfrac{1}{2}P_{2}^{\T} - \tfrac{1}{2}P_{3} - \tfrac{1}{2}P_{3}^{\T} + P_{4} + P_{4}^{\T} - \tfrac{1}{2}P_{6} - \tfrac{1}{2}P_{6}^{\T} + \tfrac{1}{2}P_{8} + \tfrac{1}{2}P_{8}^{\T} - P_{10} - P_{10}^{\T} - \tfrac{1}{2}P_{11} - \tfrac{1}{2}P_{11}^{\T} - \tfrac{3}{16}S_{2} + S_{4} + S_{5} - \tfrac{3}{16}S_{6} + S_{7} - S_{9} + S_{10} - S_{11} + \tfrac{1}{16}S_{12} + \tfrac{1}{16}S_{14}$.
\par\noindent\hangindent=2.6em\hangafter=1\makebox[2.6em][l]{$C_{34}$}$= P_{1} + P_{2} + P_{3}^{\T} - P_{6}^{\T} - P_{8}^{\T} + P_{11}^{\T} - \tfrac{1}{8}S_{2} + \tfrac{1}{8}S_{6} + \tfrac{1}{8}S_{12} - \tfrac{1}{8}S_{14}$.
\par\noindent\hangindent=2.6em\hangafter=1\makebox[2.6em][l]{$C_{44}$}$= \tfrac{1}{4}S_{2} + \tfrac{1}{4}S_{6} + \tfrac{1}{4}S_{12} + \tfrac{1}{4}S_{14}$.

\par}

\section{Lower bounds: proofs and further results}
\label{app:lower}

This appendix contains the proofs of \cref{thm:seventeen,thm:clifford}, proves the entries of \cref{tab:lower} that do not follow from
\cref{thm:seventeen,thm:clifford}, and discusses the scope of the bounds. We use the notation of \cref{sec:lower}.

\subsection{Proofs of \cref{thm:seventeen,thm:clifford}}
\label{app:lower-proofs}

\paragraph{Independence of the words.}
If the blocks have at least two rows, the $b^4$ words $A_{ik} A_{jl}^\T$ are linearly independent as functions
of $A$: the $(1,2)$ entry of $A_{ik} A_{jl}^\T$ is the inner product of the
first row of $A_{ik}$ with the second row of $A_{jl}$, and these $b^4$
bilinear forms involve pairwise disjoint sets of monomials. For blocks with a single row, $A_{ik}A_{jl}^\T$ is a scalar and equals
$A_{jl}A_{ik}^\T$, and the equivalence of \eqref{eq:scheme} and \eqref{eq:matrixform} fails.

\begin{lemma}
\label{lem:reduction}
Suppose a scheme has general products with vectors $(u_t, v_t)$,
$t = 1, \dots, g$. Then there are matrices $C_1, \dots, C_g \in \so(b)$ such
that \eqref{eq:skew-identity} holds.
\end{lemma}

\begin{proof}
Subtract from \eqref{eq:matrixform} its transpose. For $i < j$ this gives
$K_{ij} \otimes I_b = \sum_t (\alpha_{ijt} - \beta_{ijt})\,(u_t \wedge v_t)$.
A Gram product has $u_t \wedge v_t = 0$ and drops out. Let $C_t$ be the skew
matrix with entries $(C_t)_{ij} = \alpha_{ijt} - \beta_{ijt}$ for $i < j$, so
that $C_t = \sum_{i<j} (C_t)_{ij} K_{ij}$.
\end{proof}

\paragraph{Converse of Lemma~\ref{lem:reduction}.}
By \eqref{eq:skew-identity} the matrices $u_t \wedge v_t$ span a space containing $\so(b) \otimes I_b$. Conversely, if
$K_{ij} \otimes I_b = \sum_t c_{ijt}\,(u_t \wedge v_t)$ for all $i<j$, then
$E_{ij} \otimes I_b - \sum_t c_{ijt}\, u_t v_t^\T$ is a symmetric matrix, and
every symmetric matrix is a combination of matrices $ww^\T$, that is, of Gram
products; the diagonal blocks have symmetric coefficient matrices
$E_{ii} \otimes I_b$ and need Gram products only. So vectors $(u_t, v_t)$, $t = 1, \dots, g$, for which the matrices
$u_t \wedge v_t$ span a space containing $\so(b) \otimes I_b$ give a scheme with $g$ general products.

\paragraph{The signature inequality.}
For a Hermitian matrix $H$ let $\npos(H)$ and $\nneg(H)$ be the numbers of
positive and negative eigenvalues, and $n(H) = \max(\npos(H), \nneg(H))$.
Let $Z$ be a real-linear map from $\so(b)$ to the skew-Hermitian $m \times m$
matrices, and put
\[
  G_Z = \sum_{i<j} Z(K_{ij}) \otimes K_{ij} ,
\]
a Hermitian matrix of order $bm$.

\begin{lemma}
\label{lem:signature}
For every scheme, with $C_t$ as in Lemma~\ref{lem:reduction}, and every such $Z$,
\[
  \sum_{t=1}^{g} \rank Z(C_t) \;\ge\; b \cdot n(G_Z) ,
\]
which is \eqref{eq:signature}.
\end{lemma}

\begin{proof}
Apply $Z$ to the first tensor factor of \eqref{eq:skew-identity}:
\[
  G_Z \otimes I_b = \sum_{t} Z(C_t) \otimes (u_t \wedge v_t) .
\]
The left-hand side has $b\,\npos(G_Z)$ positive and $b\,\nneg(G_Z)$ negative
eigenvalues. On the right, $Z(C_t)$ is skew-Hermitian of rank $r_t$, with
nonzero eigenvalues $\mathrm{i}\lambda_1, \dots, \mathrm{i}\lambda_{r_t}$,
$\lambda_k \in \R \setminus \{0\}$, and $u_t \wedge v_t$ is real skew of rank
at most two, with nonzero eigenvalues $\pm \mathrm{i}\mu$. Both matrices are
normal, so the nonzero eigenvalues of their Kronecker product are the products
$\mp \lambda_k \mu$. Each term therefore has exactly $r_t$ positive and $r_t$
negative eigenvalues, or is zero. Since $\npos$ and $\nneg$ are subadditive
on sums of Hermitian matrices, $b\,\npos(G_Z) \le \sum_t r_t$ and likewise for
$\nneg$.
\end{proof}

With $R = \max_{C} \rank Z(C)$ the lemma gives $g \ge b\, n(G_Z)/R$. Each term enters the lemma with its own rank, so a
map $Z$ with $Z(C_1) = 0$ gives the stronger bound $g - 1 \ge b\,n(G_Z)/R$. The proof of \cref{thm:seventeen} uses this.
The next lemma lets us move a given $C_t$ into a normal form.

\begin{lemma}
\label{lem:congruence}
For $h \in \GL(b,\R)$ define $Z^h(C) = Z(h^\T C h)$. Then
$G_{Z^h} = (I_m \otimes h)\, G_Z\, (I_m \otimes h^\T)$, and in particular
$n(G_{Z^h}) = n(G_Z)$.
\end{lemma}

\begin{proof}[Proof of Lemma~\ref{lem:congruence}]
The $K_{ij}$ are orthonormal for the inner product
$\langle X, Y\rangle = \tfrac12 \tr(X^\T Y)$ on $\so(b)$, and the map
$\varphi(C) = h^\T C h$ has adjoint $\varphi^{*}(C) = h C h^\T$. For any
linear map $\varphi$ and orthonormal basis $(K_k)$ we have
$\sum_k \varphi(K_k) \otimes K_k = \sum_k K_k \otimes \varphi^{*}(K_k)$.
Hence $G_{Z^h} = \sum_k Z(K_k) \otimes h K_k h^\T$, which is the stated
congruence, and congruent matrices have the same numbers of positive and
negative eigenvalues (Sylvester's law of inertia).
\end{proof}

\paragraph{Block size four.}
The proof uses two maps $Z$. The first is the identity, $Z(C) = C$, with
$m = 4$. Here $G = \sum_{i<j} K_{ij} \otimes K_{ij}$ acts on
$\R^4 \otimes \R^4$, identified with $4 \times 4$ matrices $X$, by
$X \mapsto (\tr X)\, I - X^\T$. Its eigenvalues are $3$ on multiples of the
identity, $1$ on skew matrices and $-1$ on traceless symmetric matrices, so
$\npos = 1 + 6 = 7$, $\nneg = 9$ and $n(G) = 9$.

The second map is the projection of $\so(4)$ onto one of its two simple
ideals. Write $C \in \so(4)$ with entries $c_{ij}$ and let
\[
  \pi(C) = \begin{pmatrix}
    0 & -z_3 & z_2 \\ z_3 & 0 & -z_1 \\ -z_2 & z_1 & 0
  \end{pmatrix},
  \quad
  z = \begin{pmatrix} c_{12} - c_{34} \\ c_{13} + c_{24} \\ c_{14} - c_{23} \end{pmatrix}.
\]
Then $\pi(C)$ is a $3 \times 3$ real skew matrix, so $\rank \pi(C) \le 2$, and
$\pi(K_{12} + K_{34}) = 0$.

\begin{lemma}
\label{lem:pi}
$G_\pi$ has eigenvalues $-1$ with multiplicity $8$ and $2$ with multiplicity
$4$. Hence $n(G_\pi) = 8$.
\end{lemma}

\begin{proof}[Proof of Lemma~\ref{lem:pi}]
The matrix $G_\pi$ is a $12 \times 12$ integer matrix, and the claim can be
checked by direct computation: $(G_\pi + I)(G_\pi - 2I) = 0$ and
$\tr G_\pi = 0$. A conceptual reason is that $\pi$ is a homomorphism of Lie
algebras, so $G_\pi$ commutes with the action of $\so(4)$ on
$\R^3 \otimes \R^4$, which splits into irreducible summands of dimensions $8$
and $4$.
\end{proof}

\begin{proof}[Proof of \cref{thm:seventeen}]
Consider a scheme with $g$ general products and the matrices
$C_1, \dots, C_g \in \so(4)$ of Lemma~\ref{lem:reduction}. A real skew
$4 \times 4$ matrix has rank $0$, $2$ or $4$.

\emph{Case 1: every $C_t$ has rank at most $2$.} Lemma~\ref{lem:signature} with
$Z(C) = C$ gives $2g \ge \sum_t \rank C_t \ge 4 \cdot 9 = 36$, so $g \ge 18$.

\emph{Case 2: some $C_t$, say $C_1$, has rank $4$.} A nondegenerate real skew
form has a Darboux basis: there is $h \in \GL(4,\R)$ with
$h^\T C_1 h = K_{12} + K_{34}$. Take $Z = \pi^h$. Then $Z(C_1) = 0$ and
$\rank Z(C_t) \le 2$ for all $t$, while $n(G_Z) = 8$ by
Lemmas~\ref{lem:congruence} and~\ref{lem:pi}. Lemma~\ref{lem:signature} gives
$2(g-1) \ge 4 \cdot 8 = 32$, so $g \ge 17$.
\end{proof}

The proof yields more than the bound.

\begin{corollary}
\label{cor:rank2}
In every real scheme of block size $4$, $\sum_t \rank C_t \ge 36$. A scheme
in which every $C_t$ has rank at most $2$ uses at least $18$ general products,
and a scheme with $17$ general products must contain a general product whose
matrix $C_t$ has rank $4$.
\end{corollary}

\begin{proof}[Proof of \cref{thm:clifford}]
Let $\gamma_1, \dots, \gamma_b$ be Hermitian $m \times m$ matrices with
$\gamma_i \gamma_j + \gamma_j \gamma_i = 2\delta_{ij} I$; such matrices exist
for $m = 2^{\lfloor b/2 \rfloor}$. Define $Z(K_{ij}) = \tfrac12 \gamma_i
\gamma_j$ for $i<j$, which is skew-Hermitian. Then
\[
  G_Z = \tfrac12 \sum_{i \ne j} \gamma_i \gamma_j \otimes E_{ij}
      = \tfrac12 \bigl( \psi \psi^{\herm} - I \bigr),
\]
where $\psi = \sum_i \gamma_i \otimes e_i$ is a $bm \times m$ matrix with $\psi^{\herm}\psi = \sum_i
\gamma_i^2 = b\, I_m$. So $\psi\psi^{\herm}$ has eigenvalue $b$ with
multiplicity $m$ and eigenvalue $0$ with multiplicity $(b-1)m$, and $G_Z$ has
$(b-1)m$ negative eigenvalues. Since $\rank Z(C) \le m$ for every $C$,
Lemma~\ref{lem:signature} gives $g\,m \ge b\,(b-1)\,m$.
\end{proof}

\subsection{Exterior powers}

Let $V = \R^b$ and $1 \le k \le b-1$. For $C \in \so(b)$ let $\Lambda^k(C)$
be the induced derivation of $\Lambda^k V$,
\[
  \Lambda^k(C)(x_1 \wedge \dots \wedge x_k)
  = \sum_{l=1}^{k} x_1 \wedge \dots \wedge C x_l \wedge \dots \wedge x_k .
\]
In the standard basis of $\Lambda^k V$ this is a real skew matrix of order
$\binom{b}{k}$, and $Z = \Lambda^k$ is a linear map as in
Lemma~\ref{lem:signature}.

\begin{proposition}
\label{prop:wedge}
For $Z = \Lambda^k$, the matrix $G_Z$ has eigenvalues $k$, $b-k$ and $-1$
with multiplicities $\binom{b}{k+1}$, $\binom{b}{k-1}$ and
\[
  n_k = b\binom{b}{k} - \binom{b}{k+1} - \binom{b}{k-1} .
\]
\end{proposition}

\begin{proof}
Let $\varepsilon_i$ be exterior multiplication by $e_i$ and $\iota_i$ its
transpose, contraction with $e_i$. They satisfy
$\iota_i \varepsilon_j + \varepsilon_j \iota_i = \delta_{ij}$, and
$\sum_i \varepsilon_i \iota_i$ acts on $\Lambda^p V$ as multiplication by
$p$. Since $\Lambda^k(E_{ij}) = \varepsilon_i \iota_j$,
\[
  G_Z = \sum_{i<j} (\varepsilon_i\iota_j - \varepsilon_j\iota_i) \otimes K_{ij}
      = \sum_{i,j} (\varepsilon_i\iota_j - \varepsilon_j\iota_i) \otimes E_{ij} .
\]
Define $J \colon \Lambda^{k-1}V \to \Lambda^k V \otimes V$ by
$J\eta = \sum_i \varepsilon_i \eta \otimes e_i$ and
$W \colon \Lambda^k V \otimes V \to \Lambda^{k+1} V$ by
$W(\xi \otimes e_l) = \varepsilon_l \xi$. A direct computation on
$\xi \otimes e_l$ gives
\[
  \sum_{i,j} \varepsilon_i \iota_j \otimes E_{ij} = J J^\T,
  \qquad
  \sum_{i,j} \varepsilon_j \iota_i \otimes E_{ij} = I - W^\T W ,
\]
so $G_Z = JJ^\T + W^\T W - I$. Moreover
$J^\T J = \sum_i \iota_i\varepsilon_i = (b-k+1)\, I$ on $\Lambda^{k-1}V$,
$W W^\T = \sum_i \varepsilon_i \iota_i = (k+1)\, I$ on $\Lambda^{k+1}V$, and
$WJ = \sum_i \varepsilon_i \varepsilon_i = 0$. Hence $JJ^\T$ and $W^\T W$ are
multiples of orthogonal projections onto mutually orthogonal subspaces of
dimensions $\binom{b}{k-1}$ and $\binom{b}{k+1}$, with eigenvalues $b-k+1$
and $k+1$.
\end{proof}

Let $R_k = \max_{C} \rank \Lambda^k(C)$. If $C$ has eigenvalues
$\pm \mathrm{i} x_1, \dots, \pm \mathrm{i} x_{\lfloor b/2 \rfloor}$ (and $0$
if $b$ is odd), the eigenvalues of $\Lambda^k(C)$ are the sums over
$k$-element subsets of these $b$ numbers. For generic $x$ such a sum vanishes
only if the subset is a union of pairs $\{\mathrm{i}x_l, -\mathrm{i}x_l\}$,
together with the eigenvalue $0$ when $k$ and $b$ are odd. So
$R_k = \binom{b}{k} - z(b,k)$, where $z(b,k) = \binom{\lfloor b/2 \rfloor}{k/2}$
for even $k$, $z(b,k) = \binom{\lfloor b/2\rfloor}{(k-1)/2}$ for odd $k$ and
odd $b$, and $z(b,k) = 0$ for odd $k$ and even $b$.

Lemma~\ref{lem:signature} with $n(G_Z) \ge n_k$ gives $\gmin(b) \ge b\,n_k / R_k$.
For $k=1$ and $b=3$ this is $\gmin(3) \ge \lceil 15/2 \rceil = 8$.

\subsection{Annihilating one term}

Every nonzero $C \in \so(b)$ of rank $2\kappa$ is congruent to
$N_\kappa = K_{12} + K_{34} + \dots + K_{2\kappa-1,2\kappa}$: there is
$h \in \GL(b,\R)$ with $h^\T C h = N_\kappa$. Let
$R_k' = \max_{1 \le \kappa \le \lfloor b/2\rfloor} \rank \Lambda^k(N_\kappa)$.

\begin{proposition}
\label{prop:twist}
For all $b \ge 2$ and $1 \le k \le b-1$,
\[
  \gmin(b) \;\ge\; 1 + \left\lceil \frac{b\,n_k - R_k'}{R_k} \right\rceil .
\]
\end{proposition}

\begin{proof}
Take a scheme with matrices $C_1, \dots, C_g$. If $C_1 = 0$, then
Lemma~\ref{lem:signature} gives $(g-1) R_k \ge b\,n_k$. Otherwise choose $h$ with
$h^\T C_1 h = N_\kappa$ and apply Lemma~\ref{lem:signature} to $Z = (\Lambda^k)^h$.
By Lemma~\ref{lem:congruence}, $n(G_Z) \ge n_k$, and
$\sum_t \rank Z(C_t) \le R_k' + (g-1) R_k$.
\end{proof}

The matrix $\Lambda^k(N_\kappa)$ has the eigenvalues described above with
$x_1 = \dots = x_\kappa = 1$ and the remaining $x_l = 0$, so its rank is the
number of $k$-subsets with nonzero sum and is smaller than $R_k$ when many
sums coincide. \Cref{tab:twist} lists the cases in which
Proposition~\ref{prop:twist} improves on \cref{thm:clifford}. For $b = 7, 9, 10$ we
found no improvement over $b(b-1)$, and for $b = 4$ the proposition gives
only $16$; the proof of \cref{thm:seventeen} needs the two different maps
used there.

\begin{table}[h]
  \caption{Lower bounds on $\gmin(b)$ from exterior powers: without
  annihilating a term, and with it (Proposition~\ref{prop:twist}).}
  \label{tab:twist}
  \centering
  \small
  \begin{tabular}{@{}ccccccc@{}}
    \toprule
    & & & & & \multicolumn{2}{c}{Bound on $\gmin(b)$} \\
    \cmidrule(l){6-7}
    $b$ & $k$ & $n_k$ & $R_k$ & $R_k'$ & $\lceil b\,n_k/R_k\rceil$ & Prop.~\ref{prop:twist} \\
    \midrule
    5 & 2 & 35 & 8 & 6 & 22 & 23 \\
    6 & 2 & 64 & 12 & 10 & 32 & 33 \\
    8 & 4 & 448 & 64 & 52 & 56 & 57 \\
    \bottomrule
  \end{tabular}
\end{table}

\subsection{Scope of the bounds}
\label{app:lower-scope}

\paragraph{The real field.}
The bounds rest on signs of eigenvalues and do not hold over $\C$. The
$2 \times 2$ scheme of \citet{dumas2020fast} has two general products, which
matches $\gmin(2) \ge 2$, but for larger $b$ complex schemes can use fewer
general products than \cref{tab:lower} allows for real ones: numerical
optimization finds complex solutions of the span problem with $7$ terms for
$b = 3$ and $16$ terms for $b=4$. We have not turned these into exact
schemes.

\paragraph{Exact schemes.}
\Cref{thm:seventeen} concerns exact schemes. The bound $g \ge b\,n(G_Z)/R$
for a fixed $Z$ passes to limits of schemes, and gives $16$ for $b=4$. The
argument for $17$ chooses $Z$ depending on the scheme and does not pass to
limits. Numerically, the span problem for $b = 4$ with $17$ terms has
approximate solutions whose residual decreases as the coefficients grow, and
we found no exact solution in about $1900$ runs of a search that finds
$18$-term solutions in $12$--$25\%$ of its runs. This is the behavior of a
border scheme, a family of approximate schemes whose error tends to zero
while the coefficients diverge. It suggests, but does not prove, that
$\gmin(4) = 18$.

\paragraph{The number of products, not the ratio.}
The theorems bound $g$ for every $q$. They do not bound $q$ from below for a
given $g$, and so they do not give a lower bound on $\gamma$.

\paragraph{Triangular products.}
The bounds are stated for schemes whose only recursive calls are Gram products (Definition~\ref{def:scheme}). If triangular products
(\cref{sec:model}) are admitted as a third kind of recursive call, a
triangular product can serve an off-diagonal block: its upper triangle is
used for the upper triangle of $C_{ij}$ and, transposed, for the strictly
lower triangle. The proof of Lemma~\ref{lem:signature} then shows that the number
of general products \emph{plus} the number of triangular products that enter
off-diagonal blocks is at least $17$ for $b=4$. Whether a scheme mixing the
three kinds of products can have a smaller ratio than $18/35$ is open.

\section{Further details on numerical stability}
\label{app:stability}

\paragraph{Worst-case factor.}
In the standard forward analysis of a recursive bilinear algorithm
\citep{bini1980stability,higham2002accuracy,ballard2016improving}, the
bound on the entrywise error grows at each level of recursion by the factor
\[
  E = \max_{i,j} \sum_{t} |w_{ijt}|\, \|u_t\|_1 \|v_t\|_1 ,
\]
which equals $12$ for Strassen's algorithm. We split the sum into the
general and the Gram products, $E = E_g + E_q$ with the maximum taken
separately. When general products are computed conventionally, only the
Gram products recurse, and the error bound grows by $E_q$ per level, to be
compared with $16$ for the conventional algorithm on blocks of a quarter of
the size. \Cref{tab:factors} lists these factors together with $\rho$ of \cref{sec:stability}.

\begin{table}[h]
  \caption{Error factors of the schemes, computed exactly from the coefficients and rounded. The scheme of \citet{khoruzhii2025faster} is taken as a $(26,8)$ scheme in the sense of Definition~\ref{def:scheme}, with its four triangular products counted as general products.}
  \label{tab:factors}
  \centering
  \small
  \begin{tabular}{@{}lccccc@{}}
    \toprule
    Scheme & $E_g$ & $E_q$ & $\rho$ & $\rho_g$ & $\rho_q$ \\
    \midrule
    \citet{khoruzhii2025faster} & $\phantom{0}44$ & $\phantom{0}4$ & $2.97$ & $2.95$ & $0.35$ \\
    \midrule
    Gram-18, compact & $154$ & $74$ & $4.27$ & $3.81$ & $1.94$ \\
    Gram-18, accurate & $151$ & $46$ & $3.08$ & $2.77$ & $1.33$ \\
    \bottomrule
  \end{tabular}
\end{table}

\paragraph{Scaling of the rows.}
\Cref{tab:error} reports the
normwise error, which is insensitive to row scaling. The error in an entry
$C_{ij}$ relative to $\|a_i\|\,\|a_j\|$, where $a_i$ is the $i$th row of
$A$, can be large for badly scaled rows, because the schemes add rows of
different magnitude before multiplying. Scaling the rows of $A$ by powers of
two to comparable norms before the product, and undoing the scaling
afterwards, avoids this at a cost of $O(nm)$ operations
\citep{ballard2016improving}.

\paragraph{Measured error for all inputs.}
\Cref{tab:error} gives the measurements discussed in \cref{sec:stability}. In FP64
the relative error of the schemes is a few times $10^{-15}$.

\begin{table}[h]
  \caption{Bits lost in FP32 at $n = 4096$ relative to the conventional algorithm, for three kinds of input and $L$ levels of recursion: $\log_2(\mathrm{err}/\mathrm{err}_{\mathrm{conv}})$, where $\mathrm{err} = \|\widehat C - C\|_F / \|C\|_F$ with $C$ computed in FP64 and $\mathrm{err}_{\mathrm{conv}}$ is the error of the conventional algorithm.}
  \label{tab:error}
  \centering
  \small
  \setlength{\tabcolsep}{4.5pt}
  \begin{tabular}{@{}llccc@{}}
    \toprule
    & & \multicolumn{3}{c}{Bits lost} \\
    \cmidrule(l){3-5}
    Input ($\mathrm{err}_{\mathrm{conv}}$) & Scheme & $L=1$ & $L=2$ & $L=3$ \\
    \midrule
    Gaussian & \citeauthor{khoruzhii2025faster} & $1.4$ & $1.5$ & $1.5$ \\
    ($2.8\cdot 10^{-7}$) & Gram-18, compact & $2.0$ & $2.9$ & $3.3$ \\
    & Gram-18, accurate & $1.5$ & $2.1$ & $2.2$ \\
    \midrule
    Nonnegative & \citeauthor{khoruzhii2025faster} & $1.7$ & $1.7$ & $1.7$ \\
    ($7.7\cdot 10^{-8}$) & Gram-18, compact & $2.1$ & $3.0$ & $3.0$ \\
    & Gram-18, accurate & $1.9$ & $2.8$ & $2.8$ \\
    \midrule
    Scaled rows & \citeauthor{khoruzhii2025faster} & $1.3$ & $1.3$ & $1.3$ \\
    ($1.7\cdot 10^{-7}$) & Gram-18, compact & $1.9$ & $2.8$ & $3.1$ \\
    & Gram-18, accurate & $1.4$ & $2.0$ & $2.0$ \\
    \bottomrule
  \end{tabular}
\end{table}

\section{Additional measurements}
\label{app:more}

\paragraph{Implementation of the published schemes.}
Four of the general products of
\citet{khoruzhii2025faster} and two of those of RXTX enter only diagonal
blocks of $C$, so that one triangle of each suffices. We use this for both schemes: these products are computed as
a staircase of eight \gemm\ calls on the CPU, which was the fastest of the
options we tried, and on the GPU by the recursion of \citet{khoruzhii2025faster} or as
general products, whichever is faster.

\paragraph{Protocol.}
On the CPU the runs are pinned to the cores and the memory of one processor, and the routines are
interleaved in the same process. The interquartile range of the ten repetitions is at most
$2.3\%$ of the median for the kernels and $7.4\%$ for \syrk, and at most $1\%$ for both when $n \ge 12\mathrm{k}$.
On the GPU the ten repetitions are consecutive calls of a
routine, taken after the routine has run untimed for at least three calls
and two seconds; the time of a cuBLAS call depends on the calls that
precede it, by about $20\%$ for the general product in the 16-bit formats.
The interquartile range is at most $5\%$ of the median for every configuration that enters a reported number.

In FP64 the GPU runs at its power limit of $600$\,W, so that the speed depends on the data. If the input is
generated in FP32 and converted to FP64, the last $29$ bits of every entry are zero, and \syrk\ is
$15$--$19\%$ faster for $n = 4\mathrm{k}$ to $16\mathrm{k}$. All our FP64 inputs are generated in FP64.

\begin{figure*}[ht!]
  \centering
\begin{tikzpicture}[x=1pt, y=1pt, baseline, font=\footnotesize]
\draw[cRxtx, line width=0.9pt] (0,0) -- (14,0); \node[cRxtx, mark options={fill=cRxtx, line width=0.8pt}, mark size=2.1pt, inner sep=0] at (7,0) {\pgfuseplotmark{diamond*}}; \node[anchor=base west, inner sep=0] at (18,-2.4) {RXTX};
\draw[cKhor, line width=0.9pt] (52,0) -- (66,0); \node[cKhor, mark options={fill=cKhor, line width=0.8pt}, mark size=1.7pt, inner sep=0] at (59,0) {\pgfuseplotmark{square*}}; \node[anchor=base west, inner sep=0] at (70,-2.4) {Khoruzhii et al.};
\draw[cCompact, line width=0.9pt, densely dashed] (144,0) -- (158,0); \node[anchor=base west, inner sep=0] at (162,-2.4) {Gram-18, compact};
\draw[cGram, line width=1.1pt] (248,0) -- (262,0); \node[cGram, mark options={fill=cGram, line width=0.8pt}, mark size=1.7pt, inner sep=0] at (255,0) {\pgfuseplotmark{*}}; \node[anchor=base west, inner sep=0] at (266,-2.4) {Gram-18};
\draw[black!70, line width=0.8pt, fill=white] (321,0) circle[radius=1.7]; \node[anchor=base west, inner sep=0] at (327,-2.4) {one level};
\node[black!70, mark options={fill=black!70, line width=0.8pt}, mark size=1.7pt, inner sep=0] at (377,0) {\pgfuseplotmark{*}}; \node[anchor=base west, inner sep=0] at (383,-2.4) {two levels};
\end{tikzpicture}\\[3pt]
\begin{tikzpicture}
\begin{groupplot}[group style={group size=3 by 2, horizontal sep=12pt, vertical sep=14pt, yticklabels at=edge left, xticklabels at=edge bottom}, paper, width=136pt, height=92pt, ymin=0.7, ymax=2.05, ytick={0.8,1,1.2,1.4,1.6,1.8,2}, xmode=log, log basis x=2, xtick={1,2,4,8,16}, xticklabels={1k,2k,4k,8k,16k}, xmin=0.85, xmax=32]
\nextgroupplot[title={1 thread}, ylabel={Time / \syrk, FP64}]
\draw[black!75, line width=0.6pt] (axis cs:0.85,1) -- (axis cs:32,1);
\node[font=\scriptsize, black!75, anchor=south east, inner sep=1.5pt] at (axis cs:32,1) {\syrk};
\addplot[compact] coordinates {(1,1.1247) (2,0.9256) (4,0.8547) (8,0.8014) (12,0.7807) (16,0.7668) (20,0.7605)};
\addplot[rxtx] coordinates {(1,1.2511) (2,1.0489) (4,0.9809) (8,0.9476) (12,0.9353) (16,0.9216) (20,0.9158)};
\addplot[rxtxone] coordinates {(1,1.2511) (2,1.0489) (4,0.9809) (8,0.9476)};
\addplot[rxtxtwo] coordinates {(12,0.9353) (16,0.9216) (20,0.9158)};
\addplot[khor] coordinates {(1,1.2364) (2,1.0267) (4,0.9556) (8,0.9192) (12,0.9001) (16,0.8861) (20,0.8798)};
\addplot[khorone] coordinates {(1,1.2364) (2,1.0267) (4,0.9556)};
\addplot[khortwo] coordinates {(8,0.9192) (12,0.9001) (16,0.8861) (20,0.8798)};
\addplot[gram] coordinates {(1,1.1810) (2,0.9718) (4,0.8706) (8,0.8219) (12,0.7905) (16,0.7754) (20,0.7670)};
\addplot[gramone] coordinates {(1,1.1810) (2,0.9718) (4,0.8706)};
\addplot[gramtwo] coordinates {(8,0.8219) (12,0.7905) (16,0.7754) (20,0.7670)};
\node[font=\scriptsize, cGram, anchor=west, inner sep=3.5pt] at (axis cs:20,0.7670) {0.77};
\nextgroupplot[title={8 threads}]
\draw[black!75, line width=0.6pt] (axis cs:0.85,1) -- (axis cs:32,1);
\node[font=\scriptsize, black!75, anchor=south east, inner sep=1.5pt] at (axis cs:32,1) {\syrk};
\addplot[compact] coordinates {(1,1.1741) (2,0.9322) (4,0.8390) (8,0.8193) (12,0.7930) (16,0.7984) (20,0.7746)};
\addplot[rxtx] coordinates {(1,1.0843) (2,0.9833) (4,0.9299) (8,0.9273) (12,0.9232) (16,0.9434) (20,0.9187)};
\addplot[rxtxone] coordinates {(1,1.0843) (2,0.9833) (4,0.9299) (8,0.9273) (12,0.9232) (16,0.9434) (20,0.9187)};
\addplot[khor] coordinates {(1,1.0800) (2,0.9607) (4,0.9070) (8,0.9029) (12,0.8970) (16,0.9147) (20,0.8870)};
\addplot[khorone] coordinates {(1,1.0800) (2,0.9607) (4,0.9070) (8,0.9029) (12,0.8970) (16,0.9147)};
\addplot[khortwo] coordinates {(20,0.8870)};
\addplot[gram] coordinates {(1,1.3104) (2,0.9829) (4,0.8615) (8,0.8412) (12,0.8080) (16,0.8101) (20,0.7841)};
\addplot[gramone] coordinates {(1,1.3104) (2,0.9829) (4,0.8615)};
\addplot[gramtwo] coordinates {(8,0.8412) (12,0.8080) (16,0.8101) (20,0.7841)};
\node[font=\scriptsize, cGram, anchor=west, inner sep=3.5pt] at (axis cs:20,0.7841) {0.78};
\nextgroupplot[title={16 threads}]
\draw[black!75, line width=0.6pt] (axis cs:0.85,1) -- (axis cs:32,1);
\node[font=\scriptsize, black!75, anchor=south east, inner sep=1.5pt] at (axis cs:32,1) {\syrk};
\addplot[compact] coordinates {(1,1.4231) (2,1.0589) (4,0.9492) (8,0.8764) (12,0.8661) (16,0.8649) (20,0.8515)};
\addplot[rxtx] coordinates {(1,1.3310) (2,1.0946) (4,1.0297) (8,0.9471) (12,0.9493) (16,0.9583) (20,0.9451)};
\addplot[rxtxone] coordinates {(1,1.3310) (2,1.0946) (4,1.0297) (8,0.9471) (12,0.9493) (16,0.9583) (20,0.9451)};
\addplot[khor] coordinates {(1,1.3709) (2,1.0727) (4,0.9996) (8,0.9347) (12,0.9261) (16,0.9322) (20,0.9181)};
\addplot[khorone] coordinates {(1,1.3709) (2,1.0727) (4,0.9996) (8,0.9347) (12,0.9261) (16,0.9322) (20,0.9181)};
\addplot[gram] coordinates {(1,1.7014) (2,1.1445) (4,0.9788) (8,0.8886) (12,0.8757) (16,0.8688) (20,0.8544)};
\addplot[gramone] coordinates {(1,1.7014) (2,1.1445) (4,0.9788) (8,0.8886) (12,0.8757) (16,0.8688) (20,0.8544)};
\node[font=\scriptsize, cGram, anchor=west, inner sep=3.5pt] at (axis cs:20,0.8544) {0.85};
\nextgroupplot[xlabel={$n$}, ylabel={Time / \syrk, FP32}]
\draw[black!75, line width=0.6pt] (axis cs:0.85,1) -- (axis cs:32,1);
\node[font=\scriptsize, black!75, anchor=south east, inner sep=1.5pt] at (axis cs:32,1) {\syrk};
\addplot[compact] coordinates {(1,1.1691) (2,0.9527) (4,0.8618) (8,0.8098) (12,0.7837) (16,0.7746) (20,0.7644)};
\addplot[rxtx] coordinates {(1,1.2811) (2,1.0797) (4,0.9883) (8,0.9493) (12,0.9379) (16,0.9302) (20,0.9199)};
\addplot[rxtxone] coordinates {(1,1.2811) (2,1.0797) (4,0.9883) (8,0.9493)};
\addplot[rxtxtwo] coordinates {(12,0.9379) (16,0.9302) (20,0.9199)};
\addplot[khor] coordinates {(1,1.2850) (2,1.0661) (4,0.9666) (8,0.9256) (12,0.9053) (16,0.8960) (20,0.8847)};
\addplot[khorone] coordinates {(1,1.2850) (2,1.0661) (4,0.9666) (8,0.9256)};
\addplot[khortwo] coordinates {(12,0.9053) (16,0.8960) (20,0.8847)};
\addplot[gram] coordinates {(1,1.2663) (2,0.9798) (4,0.8835) (8,0.8267) (12,0.7964) (16,0.7848) (20,0.7712)};
\addplot[gramone] coordinates {(1,1.2663) (2,0.9798) (4,0.8835)};
\addplot[gramtwo] coordinates {(8,0.8267) (12,0.7964) (16,0.7848) (20,0.7712)};
\node[font=\scriptsize, cGram, anchor=west, inner sep=3.5pt] at (axis cs:20,0.7712) {0.77};
\nextgroupplot[xlabel={$n$}]
\draw[black!75, line width=0.6pt] (axis cs:0.85,1) -- (axis cs:32,1);
\node[font=\scriptsize, black!75, anchor=south east, inner sep=1.5pt] at (axis cs:32,1) {\syrk};
\addplot[compact] coordinates {(1,1.3181) (2,1.0316) (4,0.9095) (8,0.8311) (12,0.7959) (16,0.7877) (20,0.7678)};
\addplot[rxtx] coordinates {(1,1.0112) (2,0.9896) (4,0.9358) (8,0.9237) (12,0.9251) (16,0.9243) (20,0.9123)};
\addplot[rxtxone] coordinates {(1,1.0112) (2,0.9896) (4,0.9358) (8,0.9237) (12,0.9251) (16,0.9243) (20,0.9123)};
\addplot[khor] coordinates {(1,1.0122) (2,0.9714) (4,0.9129) (8,0.9000) (12,0.8995) (16,0.8993) (20,0.8812)};
\addplot[khorone] coordinates {(1,1.0122) (2,0.9714) (4,0.9129) (8,0.9000) (12,0.8995) (16,0.8993)};
\addplot[khortwo] coordinates {(20,0.8812)};
\addplot[gram] coordinates {(1,1.4574) (2,1.0950) (4,0.9353) (8,0.8531) (12,0.8084) (16,0.7992) (20,0.7773)};
\addplot[gramone] coordinates {(1,1.4574) (2,1.0950) (4,0.9353)};
\addplot[gramtwo] coordinates {(8,0.8531) (12,0.8084) (16,0.7992) (20,0.7773)};
\node[font=\scriptsize, cGram, anchor=west, inner sep=3.5pt] at (axis cs:20,0.7773) {0.78};
\nextgroupplot[xlabel={$n$}]
\draw[black!75, line width=0.6pt] (axis cs:0.85,1) -- (axis cs:32,1);
\node[font=\scriptsize, black!75, anchor=south east, inner sep=1.5pt] at (axis cs:32,1) {\syrk};
\addplot[compact] coordinates {(1,1.6234) (2,1.2134) (4,1.0146) (8,0.8836) (12,0.8652) (16,0.8702) (20,0.8552)};
\addplot[rxtx] coordinates {(1,1.4235) (2,1.1881) (4,1.0477) (8,0.9522) (12,0.9471) (16,0.9591) (20,0.9492)};
\addplot[rxtxone] coordinates {(1,1.4235) (2,1.1881) (4,1.0477) (8,0.9522) (12,0.9471) (16,0.9591) (20,0.9492)};
\addplot[khor] coordinates {(1,1.4880) (2,1.1998) (4,1.0389) (8,0.9381) (12,0.9277) (16,0.9302) (20,0.9173)};
\addplot[khorone] coordinates {(1,1.4880) (2,1.1998) (4,1.0389) (8,0.9381) (12,0.9277) (16,0.9302) (20,0.9173)};
\addplot[gram] coordinates {(1,2.0196) (2,1.3116) (4,1.0633) (8,0.8954) (12,0.8742) (16,0.8756) (20,0.8600)};
\addplot[gramone] coordinates {(1,2.0196) (2,1.3116) (4,1.0633) (8,0.8954) (12,0.8742) (16,0.8756) (20,0.8600)};
\node[font=\scriptsize, cGram, anchor=west, inner sep=3.5pt] at (axis cs:20,0.8600) {0.86};
\end{groupplot}
\end{tikzpicture}
  \caption{Time for $AA^\T$ with $A \in \R^{n \times n}$ on the CPU relative to \syrk, for all thread counts and both precisions. Markers are as in \cref{fig:time}; the compact variant is drawn without markers, and the printed numbers are the last values of Gram-18.}
  \label{fig:cpu-all}
\end{figure*}
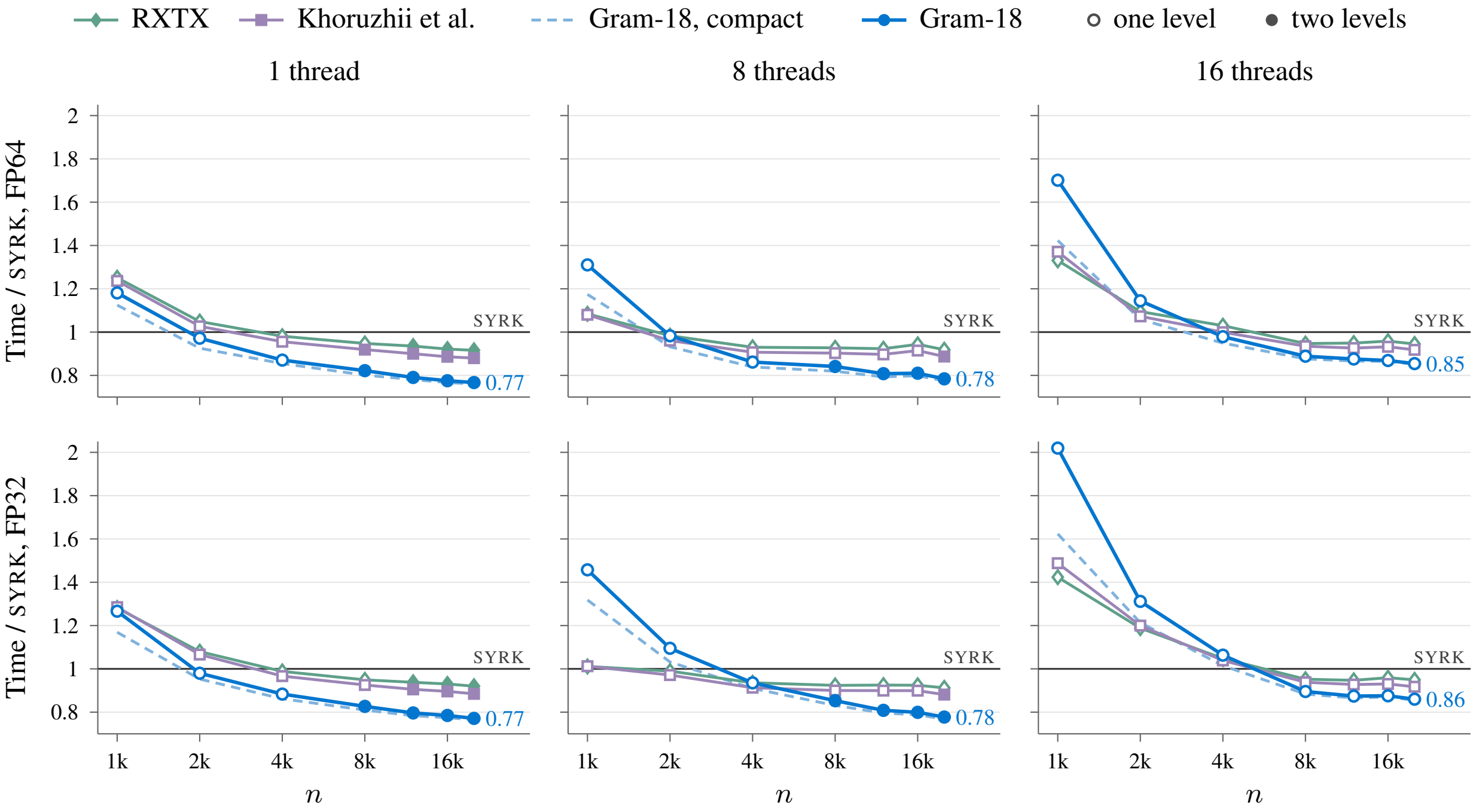

\paragraph{All thread counts and both precisions on the CPU.}
\Cref{fig:cpu-all} extends the first panel of \cref{fig:time} to $1$, $8$ and
$16$ threads, to FP32 and to the compact variant, and
\cref{tab:library} gives the absolute times of the library routines. In FP32 the curves have the same shape as in FP64, and on $8$ and $16$ threads Gram-18
overtakes \syrk\ at the next larger size.

\begin{table*}[ht!]
  \caption{Time of the library routines for $AA^\T$ with $A \in \R^{n \times n}$, the baselines of \cref{fig:time,fig:cpu-all,fig:gpu-workspace}: \syrk\ of OpenBLAS on the CPU, \syrk\ of cuBLAS on the GPU in FP64 and FP32, and \gemm\ of cuBLAS in BF16 and FP16.}
  \label{tab:library}
  \centering
  \small
  \sisetup{group-digits=none}
  \setlength{\tabcolsep}{4pt}
  \begin{tabular}[t]{@{}rS[table-format=3.3]S[table-format=2.3]S[table-format=1.3]S[table-format=2.3]S[table-format=1.3]S[table-format=1.3]@{}}
    \toprule
    & \multicolumn{6}{c}{CPU, seconds} \\
    \cmidrule(l){2-7}
    & \multicolumn{3}{c}{FP64, threads} & \multicolumn{3}{c}{FP32, threads} \\
    \cmidrule(lr){2-4}\cmidrule(l){5-7}
    $n$ & {1} & {8} & {16} & {1} & {8} & {16} \\
    \midrule
    1k & 0.020 & 0.005 & 0.003 & 0.011 & 0.003 & 0.002 \\
    2k & 0.157 & 0.027 & 0.016 & 0.082 & 0.015 & 0.008 \\
    4k & 1.223 & 0.183 & 0.098 & 0.636 & 0.096 & 0.051 \\
    8k & 9.678 & 1.316 & 0.708 & 4.986 & 0.677 & 0.367 \\
    12k & 32.503 & 4.276 & 2.227 & 16.530 & 2.191 & 1.156 \\
    16k & 76.993 & 9.785 & 5.110 & 39.079 & 5.074 & 2.624 \\
    20k & 149.352 & 19.317 & 9.900 & 76.678 & 9.923 & 5.072 \\
    \bottomrule
  \end{tabular}
  \hspace{2em}
  \begin{tabular}[t]{@{}r*{2}{S[table-format=4.2]}*{2}{S[table-format=3.2]}@{}}
    \toprule
    & \multicolumn{4}{c}{GPU, milliseconds} \\
    \cmidrule(l){2-5}
    & \multicolumn{2}{c}{\syrk} & \multicolumn{2}{c}{\gemm} \\
    \cmidrule(lr){2-3}\cmidrule(l){4-5}
    $n$ & {FP64} & {FP32} & {BF16} & {FP16} \\
    \midrule
    4k & 1.74 & 2.06 & 0.24 & 0.24 \\
    8k & 14.44 & 12.36 & 1.84 & 1.95 \\
    12k & 51.18 & 40.63 & 6.03 & 6.49 \\
    16k & 122.71 & 96.81 & 14.53 & 15.62 \\
    24k & 427.91 & 323.69 & 48.62 & 50.79 \\
    32k & 1036.46 & 768.45 & 116.43 & 121.81 \\
    48k & 3063.43 & 2596.58 & 417.30 & 412.60 \\
    64k & 6464.68 & 6247.14 & 982.35 & 981.54 \\
    \bottomrule
  \end{tabular}
\end{table*}

On $16$ threads one level is
fastest at every size. The first and third phases account for about $8\%$ of the
running time of the accurate variant at $n = 16\mathrm{k}$ on eight threads. At $n = 1024$ the kernel is slower than \syrk.
The scheme of \citet{khoruzhii2025faster} is faster than RXTX at every size from $n = 4\mathrm{k}$ on.
For $n \ge 12\mathrm{k}$ on one or eight threads, the compact variant takes $0.86$--$0.88$ of the time of the scheme of \citet{khoruzhii2025faster}.
The accurate variant has $1.8$ times the additions of the compact variant and is up to
$24\%$ slower at $n = 1024$.

\paragraph{Memory on the CPU.}
The kernel needs workspace for the linear combinations and the products:
$5.2$ times the size of $A$ for one level of the accurate variant and $9.8$
times for two levels ($4.8$ and $9.1$ for the compact variant). \syrk\
needs none. A kernel that consumes the products as they are produced needs
less, at some cost in time; the GPU kernel has this option.

\begin{figure*}[ht!]
  \centering
\begin{tikzpicture}[x=1pt, y=1pt, baseline, font=\footnotesize]
\draw[gridk, mark indices={2}] plot coordinates {(0,0) (8,0) (16,0)}; \node[anchor=base west, inner sep=0] at (20,-2.4) {multiples of 1000};
\draw[gridp, mark indices={2}] plot coordinates {(102,0) (110,0) (118,0)}; \node[anchor=base west, inner sep=0] at (122,-2.4) {multiples of 1024};
\draw[gridc, mark indices={2}] plot coordinates {(204,0) (212,0) (220,0)}; \node[anchor=base west, inner sep=0] at (224,-2.4) {multiples of 1024, no padding};
\end{tikzpicture}\\[3pt]
\begin{tikzpicture}
\begin{groupplot}[group style={group size=4 by 1, horizontal sep=23pt}, paper, width=88pt, height=88pt, xmin=1, xmax=21, xtick={4,8,12,16,20}, xticklabels={4k,8k,12k,16k,20k}, xlabel={$n$}]
\nextgroupplot[title={CPU, FP64}, ymin=280, ymax=470, ytick={300,350,400,450}, ylabel={$n^3/\mathrm{time}$ ($10^{9}/\mathrm{s}$)}]
\addplot[gridk] coordinates {(1.95312,303.2098) (3.90625,373.3998) (5.85938,401.4810) (7.8125,420.1206) (9.76562,426.8873) (11.7188,437.3510) (13.6719,439.4717) (15.625,445.2113) (17.5781,445.3492) (19.5312,448.6621)};
\addplot[gridp] coordinates {(2,318.6384) (4,377.7627) (6,409.1475) (8,415.3526) (10,427.6179) (12,438.0838) (14,442.2087) (16,449.0386) (18,447.0645) (20,449.3195)};
\addplot[gridc] coordinates {(2,307.9250) (4,365.2952) (6,402.4825) (8,389.6229) (10,421.5367) (12,424.3870) (14,434.2944) (16,350.1726) (18,440.4246) (20,434.0077)};
\nextgroupplot[title={CPU, FP32}, ymin=500, ymax=920, ytick={500,600,700,800,900}]
\addplot[gridk] coordinates {(1.95312,561.6889) (3.90625,703.9507) (5.85938,776.5993) (7.8125,829.8398) (9.76562,842.5456) (11.7188,860.6266) (13.6719,867.3292) (15.625,866.0386) (17.5781,868.1777) (19.5312,874.3297)};
\addplot[gridp] coordinates {(2,589.5873) (4,718.9523) (6,790.1497) (8,822.2076) (10,828.5669) (12,852.1748) (14,855.4183) (16,870.9403) (18,868.9369) (20,869.5190)};
\addplot[gridc] coordinates {(2,544.1495) (4,692.4458) (6,765.5341) (8,763.2054) (10,807.1300) (12,819.8108) (14,828.9465) (16,773.3854) (18,839.2705) (20,839.4050)};
\nextgroupplot[title={GPU, FP64}, ymin=25, ymax=50, ytick={30,40,50}, ylabel={$n^3/\mathrm{time}$ ($10^{12}/\mathrm{s}$)}, xshift=14pt]
\addplot[gridk] coordinates {(1.95312,37.7269) (2.92969,38.5812) (3.90625,40.0243) (4.88281,38.7349) (5.85938,39.2389) (6.83594,37.4591) (7.8125,38.4132) (8.78906,36.7789) (9.76562,35.9524) (10.7422,35.1612) (11.7188,36.0936) (12.6953,34.6641) (13.6719,35.2777) (14.6484,34.1593) (15.625,35.5921) (16.6016,34.3240) (17.5781,34.6580) (18.5547,34.2742) (19.5312,34.9667)};
\addplot[gridp] coordinates {(2,39.8557) (3,41.7749) (4,40.9895) (5,39.9290) (6,39.5934) (7,38.9232) (8,38.6024) (9,39.0041) (10,37.0054) (11,36.2521) (12,36.4288) (13,36.1623) (14,35.7913) (15,35.7986) (16,35.6903) (17,35.3547) (18,35.1988) (19,35.1604) (20,34.9930)};
\nextgroupplot[title={GPU, FP32}, ymin=25, ymax=50, ytick={30,40,50}]
\addplot[gridk] coordinates {(1.95312,29.9303) (2.92969,33.7833) (3.90625,32.4284) (4.88281,35.5761) (5.85938,35.2310) (6.83594,35.9543) (7.8125,34.0256) (8.78906,45.2572) (9.76562,45.9841) (10.7422,45.1663) (11.7188,45.9958) (12.6953,46.6833) (13.6719,45.7309) (14.6484,46.0190) (15.625,46.0292) (16.6016,46.6151) (17.5781,46.3861) (18.5547,46.1719) (19.5312,45.7542)};
\addplot[gridp] coordinates {(2,28.9694) (3,32.6427) (4,33.1063) (5,33.8269) (6,34.1126) (7,34.0907) (8,44.4772) (9,45.9159) (10,44.2303) (11,45.8384) (12,45.4341) (13,45.9222) (14,46.1733) (15,45.8884) (16,45.3328) (17,45.6597) (18,45.9791) (19,45.7746) (20,45.9156)};
\end{groupplot}
\end{tikzpicture}
  \caption{Speed of \syrk\ at multiples of $1000$ and of $1024$, as $n^3$ divided by the time (higher is faster). CPU: OpenBLAS on eight threads, with and without padding of the rows. GPU: cuBLAS, where no padding is needed. Without padding the multiples of $1024$ are slower on the CPU; with padding the two kinds of sizes are equally fast. On all axes $1\mathrm{k} = 1024$, and the vertical axes do not start at zero.}
  \label{fig:syrk-sizes}
\end{figure*}
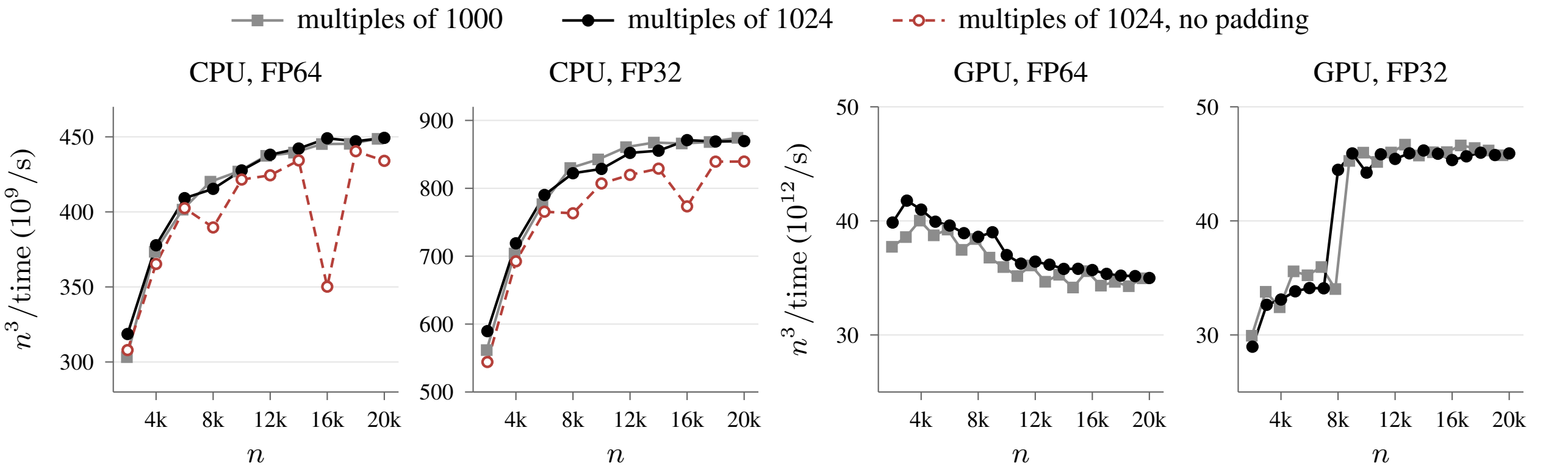

\paragraph{Choice of the sizes.}
All sizes are multiples of $1024$, so that the blocks at both levels have
dimensions divisible by $8$, as cuBLAS needs for full speed in the 16-bit
formats. On the CPU the \syrk\ of OpenBLAS is slower when consecutive rows
are a large power of two apart in memory, and for this reason every matrix, including the
workspace of the kernels, is padded.
\Cref{fig:syrk-sizes} shows why the matrices on the CPU are padded. If the rows
are stored without gaps, the \syrk\ of OpenBLAS on eight threads is slower at multiples of $1024$ than
at multiples of $1000$ from $n = 8\mathrm{k}$ on, and in FP64 its speed at $n = 16\mathrm{k}$ is $21\%$ below that at $n = 16000$. With
$128$ unused bytes after each row the difference disappears. The padding does
not change the speed of Gram-18, which stays within $2\%$, so it removes an advantage that our
kernels would otherwise have. We chose $128$ bytes because it gave the shortest time of
\syrk\ among $64$, $128$, $256$, $512$ and $1024$ bytes, averaged over four sizes,
both precisions and $8$ and $16$ threads; the five values differ by less than $1\%$. On the GPU
multiples of $1000$ and of $1024$ give similar speeds. There the \syrk\ of
cuBLAS in FP32 becomes about $30\%$ faster between $n = 7\mathrm{k}$ and $9000$, for both kinds of
sizes, and this is why Gram-18 gains less in FP32 than in FP64 just above this size.

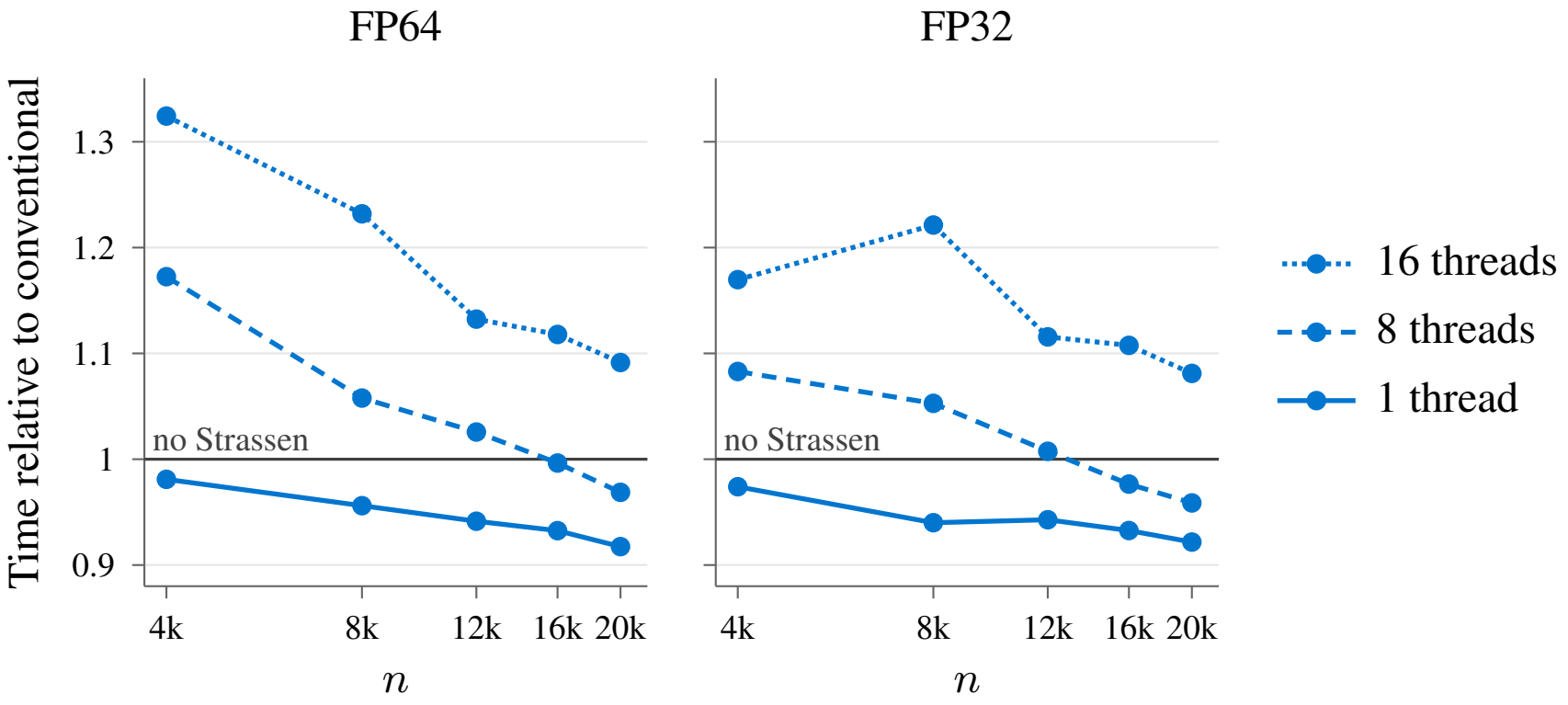
\begin{figure*}[ht!]
  \centering
\begin{tikzpicture}
\begin{groupplot}[group style={group size=2 by 1, horizontal sep=14pt, yticklabels at=edge left}, paper, width=103pt, height=104pt, ymin=0.88, ymax=1.36, ytick={0.9,1,1.1,1.2,1.3}, xmode=log, log basis x=2, xtick={4,8,12,16,20}, xticklabels={4k,8k,12k,16k,20k}, xmin=3.7, xmax=22, xlabel={$n$}]
\nextgroupplot[title={FP64}, ylabel={Time relative to conventional}]
\draw[black!75, line width=0.6pt] (axis cs:3.7,1) -- (axis cs:22,1);
\node[font=\scriptsize, black!75, anchor=south west, inner sep=1.5pt] at (axis cs:3.7,1) {no Strassen};
\addplot[cGram, line width=1pt, solid, mark=*, mark size=1.5pt, mark options={solid, fill=cGram}] coordinates {(4,0.9810) (8,0.9561) (12,0.9414) (16,0.9325) (20,0.9174)};
\addplot[cGram, line width=1pt, densely dashed, mark=*, mark size=1.5pt, mark options={solid, fill=cGram}] coordinates {(4,1.1725) (8,1.0578) (12,1.0257) (16,0.9964) (20,0.9687)};
\addplot[cGram, line width=1pt, densely dotted, mark=*, mark size=1.5pt, mark options={solid, fill=cGram}] coordinates {(4,1.3243) (8,1.2319) (12,1.1324) (16,1.1179) (20,1.0914)};
\nextgroupplot[title={FP32}]
\draw[black!75, line width=0.6pt] (axis cs:3.7,1) -- (axis cs:22,1);
\node[font=\scriptsize, black!75, anchor=south west, inner sep=1.5pt] at (axis cs:3.7,1) {no Strassen};
\addplot[cGram, line width=1pt, solid, mark=*, mark size=1.5pt, mark options={solid, fill=cGram}] coordinates {(4,0.9740) (8,0.9400) (12,0.9428) (16,0.9326) (20,0.9217)};
\addplot[cGram, line width=1pt, densely dashed, mark=*, mark size=1.5pt, mark options={solid, fill=cGram}] coordinates {(4,1.0829) (8,1.0528) (12,1.0075) (16,0.9765) (20,0.9587)};
\addplot[cGram, line width=1pt, densely dotted, mark=*, mark size=1.5pt, mark options={solid, fill=cGram}] coordinates {(4,1.1697) (8,1.2213) (12,1.1156) (16,1.1076) (20,1.0811)};
\draw[cGram, line width=1pt, densely dotted] ([xshift=20pt, yshift=14pt]rel axis cs:1,0.5) -- ([xshift=12pt, yshift=14pt]rel axis cs:1,0.5) ([xshift=20pt, yshift=14pt]rel axis cs:1,0.5) -- ([xshift=28pt, yshift=14pt]rel axis cs:1,0.5); \fill[cGram] ([xshift=20pt, yshift=14pt]rel axis cs:1,0.5) circle[radius=2pt]; \node[font=\footnotesize, anchor=mid west, inner sep=0] at ([xshift=32pt, yshift=14pt]rel axis cs:1,0.5) {16 threads};
\draw[cGram, line width=1pt, densely dashed] ([xshift=20pt, yshift=0pt]rel axis cs:1,0.5) -- ([xshift=12pt, yshift=0pt]rel axis cs:1,0.5) ([xshift=20pt, yshift=0pt]rel axis cs:1,0.5) -- ([xshift=28pt, yshift=0pt]rel axis cs:1,0.5); \fill[cGram] ([xshift=20pt, yshift=0pt]rel axis cs:1,0.5) circle[radius=2pt]; \node[font=\footnotesize, anchor=mid west, inner sep=0] at ([xshift=32pt, yshift=0pt]rel axis cs:1,0.5) {8 threads};
\draw[cGram, line width=1pt, solid] ([xshift=20pt, yshift=-14pt]rel axis cs:1,0.5) -- ([xshift=12pt, yshift=-14pt]rel axis cs:1,0.5) ([xshift=20pt, yshift=-14pt]rel axis cs:1,0.5) -- ([xshift=28pt, yshift=-14pt]rel axis cs:1,0.5); \fill[cGram] ([xshift=20pt, yshift=-14pt]rel axis cs:1,0.5) circle[radius=2pt]; \node[font=\footnotesize, anchor=mid west, inner sep=0] at ([xshift=32pt, yshift=-14pt]rel axis cs:1,0.5) {1 thread};
\end{groupplot}
\end{tikzpicture}
  \caption{Time of Gram-18 on the CPU with Strassen's algorithm in its general products, relative to its time with conventional general products (below $1$, Strassen's algorithm helps). Each time is that of the fastest configuration of its kind.}
  \label{fig:strassen}
\end{figure*}

\paragraph{Strassen's algorithm in the general products.}
We also measured the CPU kernels with the general products computed by one
or two levels of the Strassen--Winograd algorithm, with \gemm\ below.
\Cref{fig:strassen} compares this with conventional products, in a separate
series of runs. On one thread Strassen's algorithm helps at every size that
we measured, by $2\%$ to $8\%$ for the accurate variant of Gram-18 and by up
to $11\%$ for the scheme of \citet{khoruzhii2025faster}, and the gain is
largest at the largest size. On eight threads it starts to help at $n = 16\mathrm{k}$, and at
$n = 20\mathrm{k}$ it saves $3\%$ in FP64 and $4\%$ in FP32. On $16$ threads it does
not help up to $n = 20\mathrm{k}$. The general products inside the kernels have dimension $n/4$ or
less, so they reach the size at which Strassen's algorithm pays off much
later than a product of dimension $n$. If each scheme uses whichever kind of product is faster for it, the accurate
variant of Gram-18 is faster than the scheme of \citet{khoruzhii2025faster} in
the same cases as with conventional products, namely in all except FP32 at
$n = 4\mathrm{k}$ on $8$ and $16$ threads. One level of
Strassen's algorithm costs accuracy: in FP32 at $n = 4\mathrm{k}$ it
doubles the error of the accurate variant for Gaussian $A$, from
$6.4 \cdot 10^{-7}$ to $1.3 \cdot 10^{-6}$ at $L = 1$.

\paragraph{Kernels.}
The CPU kernel accepts rectangular $A$ and sizes that are not multiples of four. On the GPU,
the kernels of the first and third phases are generated as CUDA source from
the coefficients of a scheme and compiled at run time, so that every scheme passes through the same
generator. Each kernel reads its
inputs once and writes each output once. Kernels for the 16-bit formats
convert to FP32 on input and round to nearest even on output;
we checked the rounding against the conversion of PyTorch on all $2^{32}$
FP32 values. Every configuration that is timed first passes a
test against the conventional product on integer matrices, where the
results must agree exactly, and on random matrices in FP64,
where the largest relative difference is $4 \cdot 10^{-15}$. The GPU kernels
require that the dimensions of $A$ are divisible by $4^L$.

\paragraph{Memory on the GPU.}
One level of the scheme works on blocks of $1/16$ of the size of $A$. The kernel stores the two factors and
the result of each of the $18$ general products, the factor and the result of each of the $14$ Gram products, and the
$16$ blocks of $C$. With the \emph{full workspace} all of these are held at once: $54 + 28 + 16 = 98$ blocks, or
$6.1$ times the memory of $A$; a second level adds the workspace of one Gram product at a time and brings this to $6.5$ times. This is the fastest setting, since
all general products of a level form one batch. With the \emph{small workspace} the kernel computes the products five at a time,
adds each group to $C$ and reuses the memory, so that it holds at most $15 + 16 = 31$ blocks, or $1.9$ times the memory of $A$.

\begin{figure*}[ht!]
  \centering
\begin{tikzpicture}[x=1pt, y=1pt, baseline, font=\footnotesize]
\draw[cGram, line width=1pt, mark=*, mark size=1.5pt, mark options={solid, fill=cGram}, mark indices={2}] plot coordinates {(0,0) (8,0) (16,0)}; \node[anchor=base west, inner sep=0] at (20,-2.4) {full workspace};
\draw[cGram, line width=1pt, densely dashed, mark=*, mark size=1.5pt, mark options={solid, fill=cGram}, mark indices={2}] plot coordinates {(96,0) (104,0) (112,0)}; \node[anchor=base west, inner sep=0] at (116,-2.4) {small workspace};
\end{tikzpicture}\\[3pt]
\begin{tikzpicture}
\begin{groupplot}[group style={group size=4 by 1, horizontal sep=11pt, yticklabels at=edge left}, paper, width=103pt, height=104pt, ymin=0.35, ymax=1.35, ytick={0.4,0.6,0.8,1,1.2}, xlabel={$n$}]
\nextgroupplot[title={FP64}, xmode=log, log basis x=2, xtick={8,16,32,64}, xticklabels={8k,16k,32k,64k}, xmin=7, xmax=75, ylabel={Time relative to library}]
\draw[black!75, line width=0.6pt] (axis cs:7,1) -- (axis cs:75,1);
\node[font=\scriptsize, black!75, anchor=south east, inner sep=1.5pt] at (axis cs:75,1) {\syrk};
\addplot[cGram, line width=1pt, densely dashed, mark=*, mark size=1.5pt, mark options={solid, fill=cGram}] coordinates {(8,0.8517) (12,0.7364) (16,0.7082) (24,0.6569) (32,0.6074) (48,0.6683) (64,0.7439)};
\addplot[cGram, line width=1pt, mark=*, mark size=1.5pt, mark options={solid, fill=cGram}] coordinates {(8,0.7505) (12,0.6803) (16,0.6626) (24,0.6094) (32,0.5670) (48,0.6380) (64,0.7344)};
\nextgroupplot[title={FP32}, xmode=log, log basis x=2, xtick={8,16,32,64}, xticklabels={8k,16k,32k,64k}, xmin=7, xmax=75]
\draw[black!75, line width=0.6pt] (axis cs:7,1) -- (axis cs:75,1);
\node[font=\scriptsize, black!75, anchor=south east, inner sep=1.5pt] at (axis cs:75,1) {\syrk};
\addplot[cGram, line width=1pt, densely dashed, mark=*, mark size=1.5pt, mark options={solid, fill=cGram}] coordinates {(8,1.0100) (12,0.9533) (16,0.9247) (24,0.8889) (32,0.8126) (48,0.7861) (64,0.7674)};
\addplot[cGram, line width=1pt, mark=*, mark size=1.5pt, mark options={solid, fill=cGram}] coordinates {(8,0.9261) (12,0.8868) (16,0.8694) (24,0.8207) (32,0.7769) (48,0.7582) (64,0.7469)};
\nextgroupplot[title={BF16}, xmode=log, log basis x=2, xtick={8,16,32,64}, xticklabels={8k,16k,32k,64k}, xmin=7, xmax=75]
\draw[black!75, line width=0.6pt] (axis cs:7,1) -- (axis cs:75,1);
\node[font=\scriptsize, black!75, anchor=south east, inner sep=1.5pt] at (axis cs:75,1) {\gemm};
\draw[black!75, line width=0.6pt, densely dashed] (axis cs:7,0.5) -- (axis cs:75,0.5);
\node[font=\scriptsize, black!75, anchor=north west, inner sep=1.5pt] at (axis cs:7,0.5) {half of \gemm};
\addplot[cGram, line width=1pt, densely dashed, mark=*, mark size=1.5pt, mark options={solid, fill=cGram}] coordinates {(8,1.2635) (12,0.9915) (16,0.8416) (24,0.7167) (32,0.6597) (48,0.5718) (64,0.5500)};
\addplot[cGram, line width=1pt, mark=*, mark size=1.5pt, mark options={solid, fill=cGram}] coordinates {(8,0.7785) (12,0.6686) (16,0.6169) (24,0.5531) (32,0.5173) (48,0.4365) (64,0.4308)};
\nextgroupplot[title={FP16}, xmode=log, log basis x=2, xtick={8,16,32,64}, xticklabels={8k,16k,32k,64k}, xmin=7, xmax=75]
\draw[black!75, line width=0.6pt] (axis cs:7,1) -- (axis cs:75,1);
\node[font=\scriptsize, black!75, anchor=south east, inner sep=1.5pt] at (axis cs:75,1) {\gemm};
\draw[black!75, line width=0.6pt, densely dashed] (axis cs:7,0.5) -- (axis cs:75,0.5);
\node[font=\scriptsize, black!75, anchor=north west, inner sep=1.5pt] at (axis cs:7,0.5) {half of \gemm};
\addplot[cGram, line width=1pt, densely dashed, mark=*, mark size=1.5pt, mark options={solid, fill=cGram}] coordinates {(8,1.2039) (12,0.9412) (16,0.8069) (24,0.7115) (32,0.6560) (48,0.5992) (64,0.5763)};
\addplot[cGram, line width=1pt, mark=*, mark size=1.5pt, mark options={solid, fill=cGram}] coordinates {(8,0.7315) (12,0.6362) (16,0.5941) (24,0.5492) (32,0.5086) (48,0.4654) (64,0.4538)};
\end{groupplot}
\end{tikzpicture}
  \caption{Time of Gram-18 on the GPU with the full and with the small workspace, relative to the library routine. The full workspace takes $6.1$--$6.5$ times the memory of $A$ and the small one $1.9$ times; in FP64 at $n = 64\mathrm{k}$ the full workspace is reduced to $2.5$ times to fit into the memory. Here and in \cref{fig:gpu-speed} the markers do not show the number of levels.}
  \label{fig:gpu-workspace}
\end{figure*}
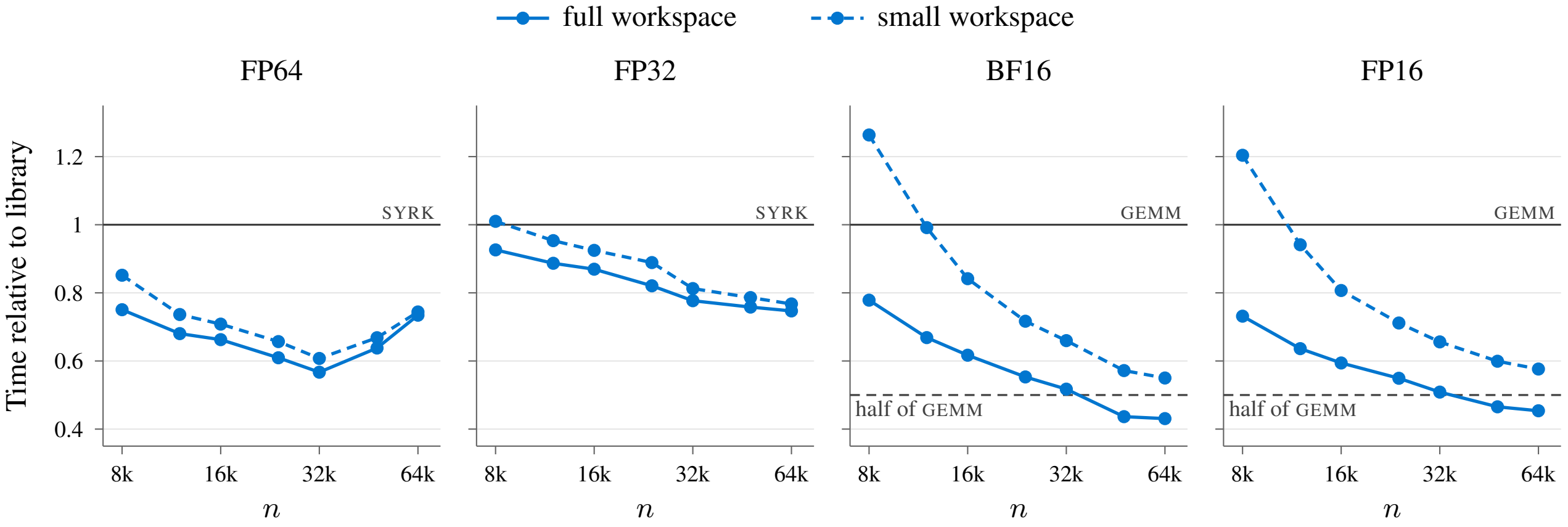

\Cref{fig:gpu-workspace} compares the two settings. For $n \ge 16\mathrm{k}$ the small workspace keeps most of the
gain in FP64 and FP32. In the 16-bit formats it is faster than \gemm\ from $n = 12\mathrm{k}$, but it
does not fall below half the time of \gemm. In FP64 at $n = 64\mathrm{k}$ the full
workspace does not fit into the $151$\,GB of the device; there the general
products are computed eight at a time, with $2.5$ times the memory of $A$. In FP16 the ratios to \gemm\ differ from those in BF16 (\cref{fig:time}) by at most
$0.05$ for all three schemes.

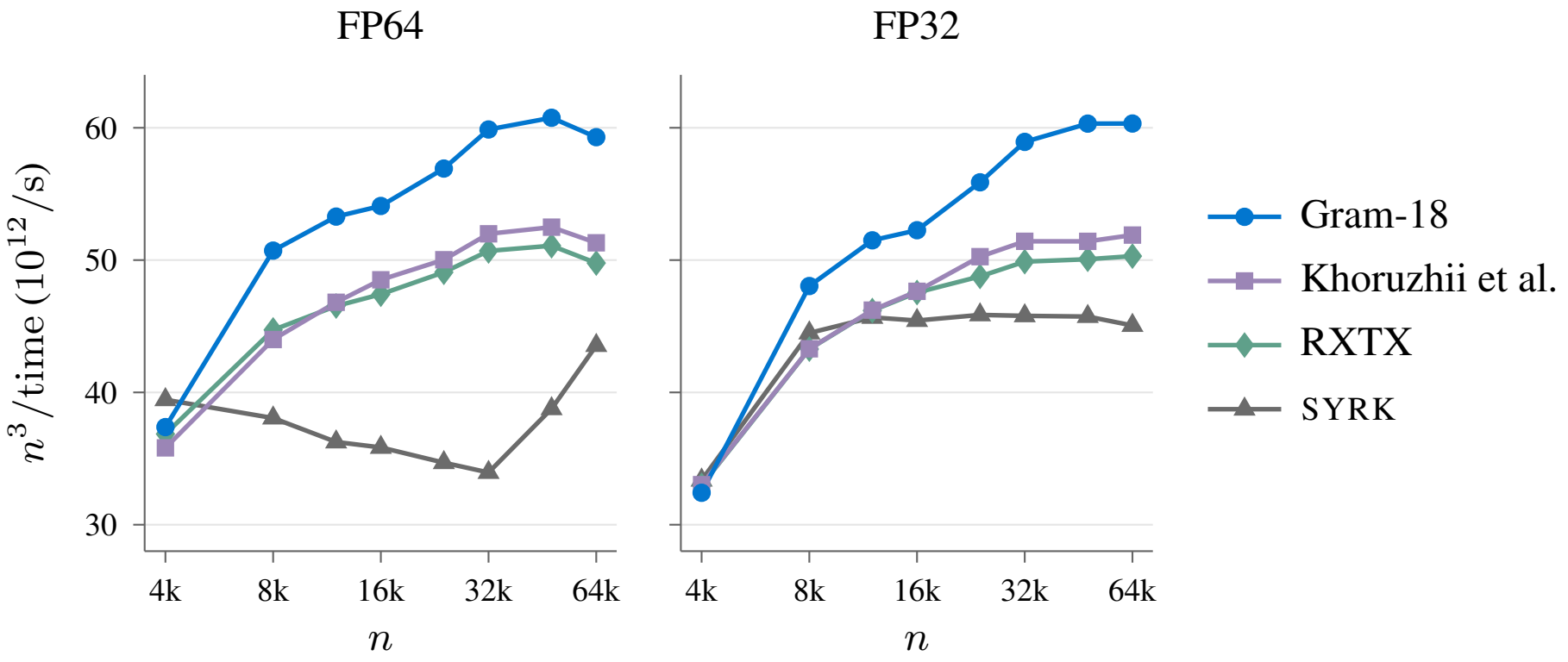
\begin{figure*}[ht!]
  \centering
\begin{tikzpicture}
\begin{groupplot}[group style={group size=2 by 1, horizontal sep=14pt, yticklabels at=edge left}, paper, width=103pt, height=104pt, ymin=28, ymax=64, ytick={30,40,50,60}, xmode=log, log basis x=2, xtick={4,8,16,32,64}, xticklabels={4k,8k,16k,32k,64k}, xmin=3.5, xmax=73, xlabel={$n$}]
\nextgroupplot[title={FP64}, ylabel={$n^3/\mathrm{time}$ ($10^{12}/\mathrm{s}$)}]
\addplot[cLib, line width=1pt, mark=triangle*, mark size=1.8pt, mark options={solid, fill=cLib}] coordinates {(4,39.4447) (8,38.0601) (12,36.2514) (16,35.8401) (24,34.6881) (32,33.9468) (48,38.7629) (64,43.5404)};
\addplot[cRxtx, line width=1pt, mark=diamond*, mark size=2pt, mark options={solid, fill=cRxtx}] coordinates {(4,36.8568) (8,44.7205) (12,46.5271) (16,47.4184) (24,49.0788) (32,50.6926) (48,51.0870) (64,49.7752)};
\addplot[cKhor, line width=1pt, mark=square*, mark size=1.4pt, mark options={solid, fill=cKhor}] coordinates {(4,35.8077) (8,43.9972) (12,46.8105) (16,48.5102) (24,50.0273) (32,51.9865) (48,52.4888) (64,51.3058)};
\addplot[cGram, line width=1pt, mark=*, mark size=1.5pt, mark options={solid, fill=cGram}] coordinates {(4,37.3782) (8,50.7162) (12,53.2864) (16,54.0906) (24,56.9180) (32,59.8704) (48,60.7573) (64,59.2899)};
\nextgroupplot[title={FP32}]
\addplot[cLib, line width=1pt, mark=triangle*, mark size=1.8pt, mark options={solid, fill=cLib}] coordinates {(4,33.3654) (8,44.4892) (12,45.6667) (16,45.4315) (24,45.8574) (32,45.7860) (48,45.7321) (64,45.0566)};
\addplot[cRxtx, line width=1pt, mark=diamond*, mark size=2pt, mark options={solid, fill=cRxtx}] coordinates {(4,32.9722) (8,43.2737) (12,46.1838) (16,47.5488) (24,48.7657) (32,49.8829) (48,50.0640) (64,50.2996)};
\addplot[cKhor, line width=1pt, mark=square*, mark size=1.4pt, mark options={solid, fill=cKhor}] coordinates {(4,33.0270) (8,43.2959) (12,46.2184) (16,47.6402) (24,50.2582) (32,51.4203) (48,51.4170) (64,51.8905)};
\addplot[cGram, line width=1pt, mark=*, mark size=1.5pt, mark options={solid, fill=cGram}] coordinates {(4,32.4130) (8,48.0392) (12,51.4940) (16,52.2578) (24,55.8788) (32,58.9338) (48,60.3141) (64,60.3213)};
\draw[cGram, line width=1pt, mark=*, mark size=1.5pt, mark options={solid, fill=cGram}, mark indices={2}] plot coordinates {([xshift=12pt, yshift=21pt]rel axis cs:1,0.5) ([xshift=20pt, yshift=21pt]rel axis cs:1,0.5) ([xshift=28pt, yshift=21pt]rel axis cs:1,0.5)}; \node[font=\footnotesize, anchor=mid west, inner sep=0] at ([xshift=32pt, yshift=21pt]rel axis cs:1,0.5) {Gram-18};
\draw[cKhor, line width=1pt, mark=square*, mark size=1.4pt, mark options={solid, fill=cKhor}, mark indices={2}] plot coordinates {([xshift=12pt, yshift=7pt]rel axis cs:1,0.5) ([xshift=20pt, yshift=7pt]rel axis cs:1,0.5) ([xshift=28pt, yshift=7pt]rel axis cs:1,0.5)}; \node[font=\footnotesize, anchor=mid west, inner sep=0] at ([xshift=32pt, yshift=7pt]rel axis cs:1,0.5) {Khoruzhii et al.};
\draw[cRxtx, line width=1pt, mark=diamond*, mark size=2pt, mark options={solid, fill=cRxtx}, mark indices={2}] plot coordinates {([xshift=12pt, yshift=-7pt]rel axis cs:1,0.5) ([xshift=20pt, yshift=-7pt]rel axis cs:1,0.5) ([xshift=28pt, yshift=-7pt]rel axis cs:1,0.5)}; \node[font=\footnotesize, anchor=mid west, inner sep=0] at ([xshift=32pt, yshift=-7pt]rel axis cs:1,0.5) {RXTX};
\draw[cLib, line width=1pt, mark=triangle*, mark size=1.8pt, mark options={solid, fill=cLib}, mark indices={2}] plot coordinates {([xshift=12pt, yshift=-21pt]rel axis cs:1,0.5) ([xshift=20pt, yshift=-21pt]rel axis cs:1,0.5) ([xshift=28pt, yshift=-21pt]rel axis cs:1,0.5)}; \node[font=\footnotesize, anchor=mid west, inner sep=0] at ([xshift=32pt, yshift=-21pt]rel axis cs:1,0.5) {\syrk};
\end{groupplot}
\end{tikzpicture}
  \caption{Speed on the GPU, as $n^3$ divided by the time (higher is faster). The schemes become faster up to $n = 32\mathrm{k}$ and then stay level; \syrk\ does not follow this pattern, which causes the uneven ratios in \cref{fig:time}. The vertical axis does not start at zero.}
  \label{fig:gpu-speed}
\end{figure*}

\paragraph{Speed on the GPU.}
\Cref{fig:gpu-speed} shows the absolute speed. The speed of all three schemes
rises up to $n = 32\mathrm{k}$ and is then constant to within $3\%$. The speed of \syrk\ is
less regular: in FP32 it rises by a third between $n = 4\mathrm{k}$ and $8\mathrm{k}$, and in
FP64 it falls up to $n = 32\mathrm{k}$ and rises again after it. This is the origin of
the uneven ratios in \cref{fig:time}: in FP64 the speed of \syrk\ rises by $28\%$ between $n = 32\mathrm{k}$ and $64\mathrm{k}$, while
that of Gram-18 changes by $1\%$. In FP32 the \syrk\ of cuBLAS takes about half the time of
\gemm\ from $n = 8\mathrm{k}$ on. In FP64 it takes $0.57$--$0.75$, more than the half that its arithmetic
suggests, and this is why Gram-18 falls below the arithmetic count of $0.73$. At $n = 4\mathrm{k}$ the baseline takes about two
milliseconds or less, and Gram-18 is slower in every format. For $n \ge 8\mathrm{k}$ Gram-18 takes $0.84$--$0.88$ of the time of RXTX in FP64 and
$0.83$--$0.91$ in FP32. In the 16-bit formats it is $3$--$4\%$ faster than the scheme of \citet{khoruzhii2025faster} at $n = 32\mathrm{k}$; the published schemes
have fewer additions, which offsets their larger
number of products until the matrices are large. The first and third phases take $6\%$, $4\%$
and $4\%$ of the time of the accurate variant in FP32 at
$n = 8\mathrm{k}$, $16\mathrm{k}$ and $32\mathrm{k}$, and $25\%$, $20\%$ and $22\%$ in BF16.

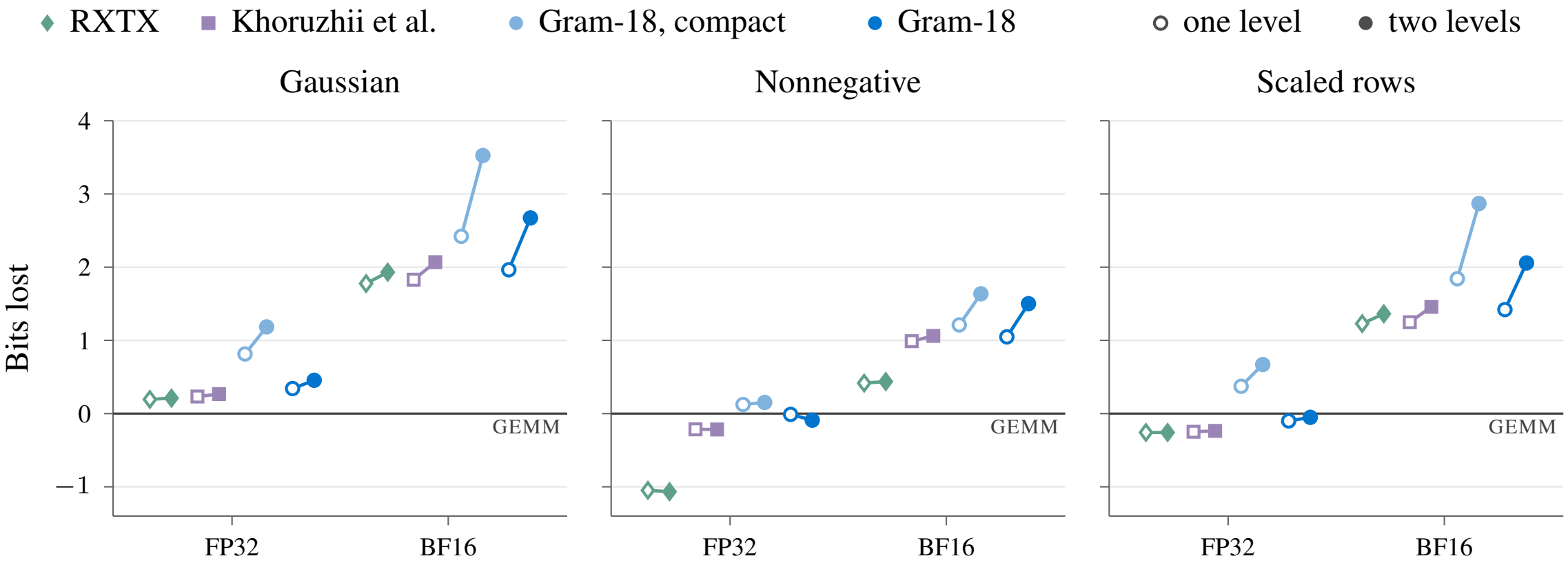
\begin{figure*}[ht!]
  \centering
\begin{tikzpicture}[x=1pt, y=1pt, baseline, font=\footnotesize]
\node[cRxtx, mark options={fill=cRxtx, line width=0.8pt}, mark size=2.1pt, inner sep=0] at (7,0) {\pgfuseplotmark{diamond*}}; \node[anchor=base west, inner sep=0] at (13,-2.4) {RXTX};
\node[cKhor, mark options={fill=cKhor, line width=0.8pt}, mark size=1.7pt, inner sep=0] at (51,0) {\pgfuseplotmark{square*}}; \node[anchor=base west, inner sep=0] at (57,-2.4) {Khoruzhii et al.};
\node[cCompact, mark options={fill=cCompact, line width=0.8pt}, mark size=1.7pt, inner sep=0] at (135,0) {\pgfuseplotmark{*}}; \node[anchor=base west, inner sep=0] at (141,-2.4) {Gram-18, compact};
\node[cGram, mark options={fill=cGram, line width=0.8pt}, mark size=1.7pt, inner sep=0] at (233,0) {\pgfuseplotmark{*}}; \node[anchor=base west, inner sep=0] at (239,-2.4) {Gram-18};
\draw[black!70, line width=0.8pt, fill=white] (311,0) circle[radius=1.7]; \node[anchor=base west, inner sep=0] at (317,-2.4) {one level};
\node[black!70, mark options={fill=black!70, line width=0.8pt}, mark size=1.7pt, inner sep=0] at (367,0) {\pgfuseplotmark{*}}; \node[anchor=base west, inner sep=0] at (373,-2.4) {two levels};
\end{tikzpicture}\\[3pt]
\begin{tikzpicture}
\begin{groupplot}[group style={group size=3 by 1, horizontal sep=12pt, yticklabels at=edge left}, paper, width=124pt, height=108pt, ymin=-1.4, ymax=4, ytick={-1,0,1,2,3,4}, yticklabels={$-1$,0,1,2,3,4}, xmin=0.45, xmax=2.55, xtick={1,2}, xticklabels={FP32,BF16}]
\nextgroupplot[title={Gaussian}, ylabel={Bits lost}]
\draw[black!75, line width=0.6pt] (axis cs:0.45,0) -- (axis cs:2.55,0);
\node[font=\scriptsize, black!75, anchor=north east, inner sep=1.5pt] at (axis cs:2.55,0) {\gemm};
\draw[cRxtx, line width=0.9pt] (axis cs:0.62,0.194) -- (axis cs:0.72,0.211);
\draw[cRxtx, line width=0.9pt] (axis cs:1.62,1.776) -- (axis cs:1.72,1.931);
\addplot[only marks, mark=diamond*, mark size=2.1pt, cRxtx, mark options={fill=white, line width=0.8pt}] coordinates {(0.62,0.194) (1.62,1.776)};
\addplot[only marks, mark=diamond*, mark size=2.1pt, cRxtx, mark options={fill=cRxtx, line width=0.8pt}] coordinates {(0.72,0.211) (1.72,1.931)};
\draw[cKhor, line width=0.9pt] (axis cs:0.84,0.233) -- (axis cs:0.94,0.267);
\draw[cKhor, line width=0.9pt] (axis cs:1.84,1.829) -- (axis cs:1.94,2.068);
\addplot[only marks, mark=square*, mark size=1.5pt, cKhor, mark options={fill=white, line width=0.8pt}] coordinates {(0.84,0.233) (1.84,1.829)};
\addplot[only marks, mark=square*, mark size=1.5pt, cKhor, mark options={fill=cKhor, line width=0.8pt}] coordinates {(0.94,0.267) (1.94,2.068)};
\draw[cCompact, line width=0.9pt] (axis cs:1.06,0.814) -- (axis cs:1.16,1.184);
\draw[cCompact, line width=0.9pt] (axis cs:2.06,2.421) -- (axis cs:2.16,3.525);
\addplot[only marks, mark=*, mark size=1.7pt, cCompact, mark options={fill=white, line width=0.8pt}] coordinates {(1.06,0.814) (2.06,2.421)};
\addplot[only marks, mark=*, mark size=1.7pt, cCompact, mark options={fill=cCompact, line width=0.8pt}] coordinates {(1.16,1.184) (2.16,3.525)};
\draw[cGram, line width=0.9pt] (axis cs:1.28,0.342) -- (axis cs:1.38,0.455);
\draw[cGram, line width=0.9pt] (axis cs:2.28,1.964) -- (axis cs:2.38,2.672);
\addplot[only marks, mark=*, mark size=1.7pt, cGram, mark options={fill=white, line width=0.8pt}] coordinates {(1.28,0.342) (2.28,1.964)};
\addplot[only marks, mark=*, mark size=1.7pt, cGram, mark options={fill=cGram, line width=0.8pt}] coordinates {(1.38,0.455) (2.38,2.672)};
\nextgroupplot[title={Nonnegative}]
\draw[black!75, line width=0.6pt] (axis cs:0.45,0) -- (axis cs:2.55,0);
\node[font=\scriptsize, black!75, anchor=north east, inner sep=1.5pt] at (axis cs:2.55,0) {\gemm};
\draw[cRxtx, line width=0.9pt] (axis cs:0.62,-1.048) -- (axis cs:0.72,-1.067);
\draw[cRxtx, line width=0.9pt] (axis cs:1.62,0.416) -- (axis cs:1.72,0.437);
\addplot[only marks, mark=diamond*, mark size=2.1pt, cRxtx, mark options={fill=white, line width=0.8pt}] coordinates {(0.62,-1.048) (1.62,0.416)};
\addplot[only marks, mark=diamond*, mark size=2.1pt, cRxtx, mark options={fill=cRxtx, line width=0.8pt}] coordinates {(0.72,-1.067) (1.72,0.437)};
\draw[cKhor, line width=0.9pt] (axis cs:0.84,-0.215) -- (axis cs:0.94,-0.217);
\draw[cKhor, line width=0.9pt] (axis cs:1.84,0.989) -- (axis cs:1.94,1.061);
\addplot[only marks, mark=square*, mark size=1.5pt, cKhor, mark options={fill=white, line width=0.8pt}] coordinates {(0.84,-0.215) (1.84,0.989)};
\addplot[only marks, mark=square*, mark size=1.5pt, cKhor, mark options={fill=cKhor, line width=0.8pt}] coordinates {(0.94,-0.217) (1.94,1.061)};
\draw[cCompact, line width=0.9pt] (axis cs:1.06,0.124) -- (axis cs:1.16,0.153);
\draw[cCompact, line width=0.9pt] (axis cs:2.06,1.211) -- (axis cs:2.16,1.636);
\addplot[only marks, mark=*, mark size=1.7pt, cCompact, mark options={fill=white, line width=0.8pt}] coordinates {(1.06,0.124) (2.06,1.211)};
\addplot[only marks, mark=*, mark size=1.7pt, cCompact, mark options={fill=cCompact, line width=0.8pt}] coordinates {(1.16,0.153) (2.16,1.636)};
\draw[cGram, line width=0.9pt] (axis cs:1.28,-0.011) -- (axis cs:1.38,-0.090);
\draw[cGram, line width=0.9pt] (axis cs:2.28,1.048) -- (axis cs:2.38,1.501);
\addplot[only marks, mark=*, mark size=1.7pt, cGram, mark options={fill=white, line width=0.8pt}] coordinates {(1.28,-0.011) (2.28,1.048)};
\addplot[only marks, mark=*, mark size=1.7pt, cGram, mark options={fill=cGram, line width=0.8pt}] coordinates {(1.38,-0.090) (2.38,1.501)};
\nextgroupplot[title={Scaled rows}]
\draw[black!75, line width=0.6pt] (axis cs:0.45,0) -- (axis cs:2.55,0);
\node[font=\scriptsize, black!75, anchor=north east, inner sep=1.5pt] at (axis cs:2.55,0) {\gemm};
\draw[cRxtx, line width=0.9pt] (axis cs:0.62,-0.258) -- (axis cs:0.72,-0.258);
\draw[cRxtx, line width=0.9pt] (axis cs:1.62,1.229) -- (axis cs:1.72,1.363);
\addplot[only marks, mark=diamond*, mark size=2.1pt, cRxtx, mark options={fill=white, line width=0.8pt}] coordinates {(0.62,-0.258) (1.62,1.229)};
\addplot[only marks, mark=diamond*, mark size=2.1pt, cRxtx, mark options={fill=cRxtx, line width=0.8pt}] coordinates {(0.72,-0.258) (1.72,1.363)};
\draw[cKhor, line width=0.9pt] (axis cs:0.84,-0.248) -- (axis cs:0.94,-0.236);
\draw[cKhor, line width=0.9pt] (axis cs:1.84,1.248) -- (axis cs:1.94,1.458);
\addplot[only marks, mark=square*, mark size=1.5pt, cKhor, mark options={fill=white, line width=0.8pt}] coordinates {(0.84,-0.248) (1.84,1.248)};
\addplot[only marks, mark=square*, mark size=1.5pt, cKhor, mark options={fill=cKhor, line width=0.8pt}] coordinates {(0.94,-0.236) (1.94,1.458)};
\draw[cCompact, line width=0.9pt] (axis cs:1.06,0.373) -- (axis cs:1.16,0.670);
\draw[cCompact, line width=0.9pt] (axis cs:2.06,1.842) -- (axis cs:2.16,2.869);
\addplot[only marks, mark=*, mark size=1.7pt, cCompact, mark options={fill=white, line width=0.8pt}] coordinates {(1.06,0.373) (2.06,1.842)};
\addplot[only marks, mark=*, mark size=1.7pt, cCompact, mark options={fill=cCompact, line width=0.8pt}] coordinates {(1.16,0.670) (2.16,2.869)};
\draw[cGram, line width=0.9pt] (axis cs:1.28,-0.100) -- (axis cs:1.38,-0.051);
\draw[cGram, line width=0.9pt] (axis cs:2.28,1.420) -- (axis cs:2.38,2.057);
\addplot[only marks, mark=*, mark size=1.7pt, cGram, mark options={fill=white, line width=0.8pt}] coordinates {(1.28,-0.100) (2.28,1.420)};
\addplot[only marks, mark=*, mark size=1.7pt, cGram, mark options={fill=cGram, line width=0.8pt}] coordinates {(1.38,-0.051) (2.38,2.057)};
\end{groupplot}
\end{tikzpicture}
  \caption{Bits of accuracy lost on the GPU relative to \gemm\ of cuBLAS at $n = 16\mathrm{k}$, for the inputs of \cref{tab:error} (below $0$ the scheme is more accurate than \gemm). \gemm\ itself has a relative error of about $2 \cdot 10^{-6}$ in FP32 and $2 \cdot 10^{-3}$ in BF16 for all three inputs. FP64 behaves like FP32, and FP16 like BF16, to within $0.15$ bits.}
  \label{fig:gpu-acc}
\end{figure*}

\paragraph{Accuracy on the GPU.}
\Cref{fig:gpu-acc} shows the accuracy. In FP64 and FP32 one and
two levels of the accurate variant are within $0.6$ bits of \gemm, and the compact variant loses up to
$1.3$ bits. The loss is smaller than on the CPU
because the baseline is less accurate: for Gaussian $A$ at $n = 4\mathrm{k}$ the
relative error of the product of cuBLAS is $1.0 \cdot 10^{-6}$ in FP32, against $2.3 \cdot 10^{-7}$ for the \syrk\ of OpenBLAS. In the 16-bit
formats, where every stored result is rounded to
$8$ or $11$ bits, every scheme loses accuracy: at two levels the accurate variant has a
relative error of about $1\%$ for Gaussian $A$ in BF16, where that of
\gemm\ is $0.17\%$. The scheme of \citet{khoruzhii2025faster} loses $0.9$--$2.1$ bits in these formats and RXTX $0.3$--$1.9$. At the same number of levels, the published schemes, which have fewer additions, are the
most accurate in every format, and the compact variant is the least accurate.

\paragraph{Shapes of current weight matrices.}
In the Newton--Schulz iteration that orthogonalizes a weight matrix $W$ \citep{jordan2024muon}, the Gram matrix
has the dimension of the shorter side of $W$. In the four models cited in \cref{sec:gpu}
this side is the hidden dimension, $5\mathrm{k}$ to $8\mathrm{k}$, and the dense feed-forward layers have a longer side of four to five times.
\Cref{tab:weights} gives the times for square matrices
of these dimensions and for the shapes of the dense feed-forward layers of the four cited models, measured like those of \cref{fig:time}. The square sizes lie between $n = 4\mathrm{k}$, where Gram-18 is slower than the library in every format, and $n = 8\mathrm{k}$.
Three remarks qualify the numbers of \cref{sec:gpu}.
In the 16-bit formats the baseline is a general product, and Gram-18 stays above half its time. For the square shapes in these formats
the scheme of \citet{khoruzhii2025faster} is as fast as Gram-18 or up to $5\%$ faster. And the expert layers of
mixture-of-experts models are smaller, mostly with a shorter side of at most $4\mathrm{k}$, and at $n = 4\mathrm{k}$ Gram-18 is slower than the library.

\begin{table*}[ht!]
  \caption{Time on the GPU for $AA^\T$ relative to the library routine (\syrk\ in FP64 and FP32, \gemm\ in BF16 and FP16), for square $A$ of the hidden dimensions of current language models and for the shapes of the dense feed-forward layers of Beam~1.0, Mistral Large~4, Kimi~K3.1~Pro and Ergo, in this order.}
  \label{tab:weights}
  \centering
  \small
  \setlength{\tabcolsep}{4.5pt}
  \begin{tabular}{@{}c*{8}{S[table-format=1.2]}@{}}
    \toprule
    & \multicolumn{2}{c}{FP64} & \multicolumn{2}{c}{FP32} & \multicolumn{2}{c}{BF16} & \multicolumn{2}{c}{FP16} \\
    \cmidrule(lr){2-3}\cmidrule(lr){4-5}\cmidrule(lr){6-7}\cmidrule(l){8-9}
    Shape of $A$ & {Khoruzhii et al.} & {Gram-18} & {Khoruzhii et al.} & {Gram-18} & {Khoruzhii et al.} & {Gram-18} & {Khoruzhii et al.} & {Gram-18} \\
    \midrule
    $5\mathrm{k} \times 5\mathrm{k}$ & 0.99 & 0.89 & 0.93 & 0.96 & 0.98 & 1.02 & 0.96 & 1.01 \\
    $6\mathrm{k} \times 6\mathrm{k}$ & 0.98 & 0.87 & 0.89 & 0.87 & 0.88 & 0.90 & 0.86 & 0.87 \\
    $7\mathrm{k} \times 7\mathrm{k}$ & 0.90 & 0.80 & 0.84 & 0.79 & 0.85 & 0.89 & 0.83 & 0.87 \\
    $8\mathrm{k} \times 8\mathrm{k}$ & 0.87 & 0.75 & 1.03 & 0.93 & 0.76 & 0.78 & 0.73 & 0.73 \\
    \addlinespace[4pt]
    $5\mathrm{k} \times 20\mathrm{k}$ & {--} & {--} & 0.85 & 0.82 & 0.80 & 0.78 & {--} & {--} \\
    $6\mathrm{k} \times 24\mathrm{k}$ & {--} & {--} & 0.81 & 0.77 & 0.75 & 0.73 & {--} & {--} \\
    $7\mathrm{k} \times 33\mathrm{k}$ & {--} & {--} & 0.79 & 0.73 & 0.74 & 0.71 & {--} & {--} \\
    $8\mathrm{k} \times 32\mathrm{k}$ & {--} & {--} & 1.02 & 0.90 & 0.65 & 0.63 & {--} & {--} \\
    \bottomrule
  \end{tabular}
\end{table*}

\paragraph{Pipelines.}
The text data are eight public-domain books, concatenated and cut into $n$
consecutive windows of equal length. The features of a window are
$\log(1 + c)$ for the counts $c$ of the $d$ most frequent words, centered;
the regression target is whether the window belongs to one of the books.
The regression and the smaller principal component
problems use these features; the others use
synthetic data with decaying spectra. Kernel ridge regression solves
$(K + \lambda I)\alpha = y$ by a Cholesky factorization with
$K = XX^\T$ or a Gaussian kernel computed from it. It uses $\lambda = 10^{-2}$ and least squares
$\lambda = 10^{-3}$. The synthetic least-squares and principal component
problems have a covariance spectrum proportional to $1/j$. The K-FAC
pipeline performs updates $F \leftarrow 0.95\,F + a^\T a$ with a batch of
$16\mathrm{k}$ activations and then solves $(F + 10^{-3} I) S = V$ for $256$
right-hand sides by a Cholesky factorization. The Shampoo pipeline performs
ten accumulations $L \leftarrow 0.95\,L + GG^\T$ and one symmetric
eigendecomposition of $L$. Pipeline times are medians of five
repetitions. Gram-18 uses two levels
when the Gram matrix has dimension at least $8\mathrm{k}$ and $A$ has at least as
many columns as the Gram matrix has rows, and one level otherwise; the
scheme of \citet{khoruzhii2025faster} uses two levels from dimension
$12\mathrm{k}$.

\Cref{tab:pipelines} gives the times of all pipelines. With the compact variant
they are within $2\%$ of those with the accurate one.

\begin{table*}[ht!]
  \caption{Time of all pipelines on the CPU (FP32, $8$ threads) with the Gram matrix computed by \syrk, by the scheme of \citet{khoruzhii2025faster} and by Gram-18. The Gram share is the part of the time of the pipeline with \syrk\ that is spent in the Gram matrix. $^\dagger$The saving is overstated: the time of the eigendecomposition varies by several percent between repetitions.}
  \label{tab:pipelines}
  \centering
  \small
  \begin{tabular}{@{}lcS[table-format=2.0]*{3}{S[table-format=2.3]}S[table-format=1.2]S[table-format=1.2{$^\dagger$}]@{}}
    \toprule
    & & {Gram} & \multicolumn{3}{c}{Time (s)} & \multicolumn{2}{c}{Time relative to \syrk} \\
    \cmidrule(lr){4-6}\cmidrule(l){7-8}
    Pipeline & Size of $A$ & {share (\%)} & {\syrk} & {Khoruzhii et al.} & {Gram-18} & {Khoruzhii et al.} & {Gram-18} \\
    \midrule
    Least squares & $16\mathrm{k} \times \phantom{0}4\mathrm{k}$ & 85 & 0.441 & 0.381 & 0.368 & 0.86 & 0.83 \\
     & $16\mathrm{k} \times \phantom{0}8\mathrm{k}$ & 80 & 1.660 & 1.508 & 1.391 & 0.91 & 0.84 \\
     & $32\mathrm{k} \times \phantom{0}8\mathrm{k}$ & 89 & 2.998 & 2.670 & 2.411 & 0.89 & 0.80 \\
    \addlinespace[4pt]
    K-FAC update & $16\mathrm{k} \times \phantom{0}4\mathrm{k}$ & 83 & 0.456 & 0.395 & 0.383 & 0.87 & 0.84 \\
     & $16\mathrm{k} \times \phantom{0}8\mathrm{k}$ & 77 & 1.719 & 1.569 & 1.451 & 0.91 & 0.84 \\
    \addlinespace[4pt]
    Ridge, linear & $\phantom{0}8\mathrm{k} \times \phantom{0}8\mathrm{k}$ & 68 & 0.979 & 0.923 & 0.891 & 0.94 & 0.91 \\
     & $16\mathrm{k} \times 16\mathrm{k}$ & 72 & 6.962 & 6.577 & 6.056 & 0.94 & 0.87 \\
    \addlinespace[4pt]
    Ridge, Gaussian & $\phantom{0}8\mathrm{k} \times \phantom{0}8\mathrm{k}$ & 66 & 1.010 & 0.959 & 0.928 & 0.95 & 0.92 \\
    \addlinespace[4pt]
    Shampoo & $\phantom{0}4\mathrm{k} \times \phantom{0}4\mathrm{k}$ & 42 & 2.283 & 2.261 & 2.246 & 0.99 & 0.98 \\
     & $\phantom{0}8\mathrm{k} \times \phantom{0}8\mathrm{k}$ & 35 & 18.960 & 18.497 & 18.053 & 0.98 & 0.95 \\
    \addlinespace[4pt]
    PCA & $16\mathrm{k} \times \phantom{0}4\mathrm{k}$ & 18 & 2.028 & 1.995 & 1.851 & 0.98 & 0.91$^\dagger$ \\
     & $32\mathrm{k} \times \phantom{0}8\mathrm{k}$ & 18 & 15.012 & 14.781 & 14.465 & 0.98 & 0.96 \\
    \bottomrule
  \end{tabular}
\end{table*}

\paragraph{Accuracy of the pipeline results.}
In FP64 the results of all pipelines agree with those of the
\syrk\ pipeline to $5 \cdot 10^{-11}$ or better. In FP32 we compare each result with that of the FP64 pipeline. For all
pipelines but one, every error that we recorded with the accurate variant
is at most $3$ times the error with \syrk, and in several cases it is
smaller. The exception is the synthetic least-squares problem,
where the solution has a relative error of $2.1 \cdot 10^{-5}$ with Gram-18
against $3 \cdot 10^{-6}$ with \syrk.

The problem with the largest errors is linear kernel ridge regression with
$\lambda = 10^{-2}$, which is ill-conditioned in FP32. At $n = 16\mathrm{k}$ the
relative error of the predictions is $7.7 \cdot 10^{-3}$ with \syrk,
$9.2 \cdot 10^{-3}$ and $9.3 \cdot 10^{-3}$ with the accurate and the compact
variant and $1.1 \cdot 10^{-2}$ with the scheme of
\citet{khoruzhii2025faster}. All four errors lie within a factor of $1.5$.

\end{document}